\documentclass[12pt,a4paper]{article}

\usepackage[T1]{fontenc}
\usepackage{lmodern}
\usepackage{amsmath,amssymb,mathtools,booktabs}
\usepackage{float}
\usepackage{jheppub}
\usepackage{tikz}

\title{Tails from the loges and the mezzanine:\\{\large 4d $A_k$ dualities from Higgsing and deconfinement}}

\author[a]{Antonio Amariti}
\author[a,b]{Chiara Mascherpa}
\affiliation[a]{INFN, Sezione di Milano, Via Celoria 16, I-20133 Milano, Italy}
\affiliation[b]{Dipartimento di Fisica, Universit\`a degli Studi di Milano,
Via Celoria 16, I-20133 Milano, Italy}
\emailAdd{antonio.amariti@mi.infn.it}
\emailAdd{chiara.mascherpa@mi.infn.it}

\abstract{We study four-dimensional $\mathcal N=1$ dualities with $A_k$-type superpotentials involving symplectic gauge groups and/or antisymmetric matter. Borrowing the terminology introduced in the literature, we refer to these models as loges and a mezzanine. We revisit their relation to the duality for symplectic SQCD with an antisymmetric tensor and a polynomial superpotential. Using Higgsing and confinement, we derive the corresponding superconformal index identities and show how to recover the dual superpotentials in the confining limits. We also extend the tensor deconfinement construction to the first loge, recovering the magnetic theory along the conformal manifold. The other three dualities follow by Seiberg duality and confinement.}

\begin{document}
\maketitle

\section{Introduction}\label{sec:AkIntro}

The discovery of Seiberg duality for four-dimensional $\mathcal N=1$ SQCD~\cite{Seiberg:1994pq} led to several generalizations involving different gauge groups and matter representations (see~\cite{Intriligator:1995au} for a review). These include dualities for orthogonal and symplectic SQCD~\cite{Intriligator:1995id,Intriligator:1995ne}, the KSS duality for special unitary gauge theories with adjoint matter~\cite{Kutasov:1995ve,Kutasov:1995np,Kutasov:1995ss} and its symplectic analogue with an antisymmetric tensor (IKS)~\cite{Intriligator:1995ff,Benvenuti:2024glr}. Further generalizations involve orthogonal and symplectic groups with adjoint matter~\cite{Leigh:1995qp} and theories with multiple gauge groups~\cite{Intriligator:1995ax}.

In KSS-like dualities, polynomial superpotentials truncate the chiral ring and determine the spectrum of dressed mesons. Deformations of these superpotentials allow one to recover SQCD dualities in vacua where the gauge symmetry is partially broken. The polynomial superpotentials also relate these dualities to the ADE classification of singularities~\cite{Kutasov:1995ss,Brodie:1996vx,Intriligator:2003mi,Intriligator:2016sgx}.

The $A$- and $D$-type dualities were classified in~\cite{Brodie:1996xm} according to their gauge groups and matter representations, using the terminology of a theatre. In this classification IKS belongs to the orchestra, while the dualities of~\cite{Intriligator:1995ax} (ILS) include loges with two or three gauge groups and mezzanines with a single gauge group and two-index tensors.

Starting from the loge with three gauge groups in Figure~\ref{fig:AkFamily}, we can study its relations to the other models by considering its confining limits. In a quiver, the mesons generated by SQCD confinement~\cite{Seiberg:1994pq,Intriligator:1995ne,Csaki:1996sm,Csaki:1996zb} can transform in two-index representations of the remaining gauge groups~\cite{Intriligator:1995ax,Poppitz:1996vh}. The inverse procedure, in which a tensor is replaced by a meson of a confining gauge theory, is known as tensor deconfinement~\cite{Berkooz:1995km,Pouliot:1995me,Luty:1996cg,Terning:1997jj}.

Tensor deconfinement has been further developed in~\cite{Pasquetti:2019uop,Pasquetti:2019tix,Benvenuti:2020gvy,Bottini:2022vpy,Bajeot:2022lah,Amariti:2023wts}. In the presence of polynomial superpotentials, the deconfinement of a tensor requires a confining tail that reproduces its superpotential. This construction was developed for cubic superpotentials in~\cite{Bajeot:2023gyl} and generalized to arbitrary polynomial degree in~\cite{Benvenuti:2024glr} (BCPS), where IKS duality was derived from Intriligator--Pouliot (IP) duality using deformations of four-dimensional mirror pairs~\cite{Hwang:2020wpd}.

In three dimensions, tensor deconfinement was used to derive the Kim--Park duality~\cite{Kim:2013cma} in~\cite{Benvenuti:2024glr,Hwang:2024hhy} and to study theories with monopole superpotentials~\cite{Hwang:2022jjs,Jia:2025koz,Kim:2026zun}. In~\cite{Amariti:2026pqh,Amariti:2026zpu} we extended these methods to quiver gauge theories with tensor and bifundamental matter and polynomial superpotentials.

In this paper we study the four-dimensional $A_k$ dualities of~\cite{Intriligator:1995ax} involving symplectic gauge groups and/or antisymmetric tensors. The gauge groups, the two-index fields and the polynomial superpotentials are summarized in Figure~\ref{fig:AkFamily}.

The relation between the first loge and IKS duality was already established in~\cite{Intriligator:1995ax} using IP duality and Higgsing. The confining limits relating the second loge to the third and the third loge to the mezzanine were also discussed in~\cite{Intriligator:1995ax}. More recently, a similar Higgsing construction was used in~\cite{Fang:2026ddf} to derive the ILS duality with two special unitary gauge groups.

We revisit these arguments to derive the four dualities from IKS duality. In the confining limits leading to the third loge and the mezzanine, we show how to recover the ILS superpotentials without Pfaffian terms and without imposing additional constraints on the abelian global symmetries.

We also use the superconformal index~\cite{Kinney:2005ej,Romelsberger:2005eg,Romelsberger:2007ec,Dolan:2008qi,Spiridonov:2009za,Rastelli:2016tbz} to derive the integral identities associated with the four dualities. At the level of the index, Higgsing corresponds to a specialization of the fugacities for which poles pinch the integration contours~\cite{Amariti:2023wts,Bajeot:2023gyl,Gaiotto:2012xa,Hwang:2021ulb,Comi:2022aqo,Amariti:2024sde}. Starting from the IKS integral identity, derived in~\cite{Benvenuti:2024glr} in the range of ranks where the confining tails are defined, we derive the four identities for any choice of ranks compatible with the dualities for which the IKS identity holds.

Finally, we extend the BCPS construction to the first loge. For $k=2$ the derivation involves only IP duality and confinement, while for higher $k$ we also use IKS duality and Higgsing. The construction applies in the range of gauge and flavor ranks for which the confining tails are defined and, as in~\cite{Benvenuti:2024glr}, relates the electric and magnetic theories along the conformal manifold~\cite{Leigh:1995ep,Green:2010da}. The other two loges and the mezzanine follow from the relations discussed above.

The paper is organized as follows. In section~\ref{sec:AkReview} we review the dualities in Figure~\ref{fig:AkFamily}. In sections~\ref{sec:AkHiggs} and~\ref{sec:AkIndices} we study their relations through Higgsing and confinement and derive the corresponding index identities. Section~\ref{sec:AkDeconf} is devoted to tensor deconfinement. The appendices contain details of the derivations and a review of the BCPS construction.
\section{The \texorpdfstring{$A_k$}{Ak} dualities}
\label{sec:AkReview}
\begingroup
\setlength{\intextsep}{5pt}
\setlength{\abovecaptionskip}{4pt}
\setlength{\belowcaptionskip}{2pt}
\newcommand{\antisymRep}{\mathord{\tikz[baseline=-.45ex,line width=.35pt]{\draw (0,0) rectangle (.15,.30);\draw (0,.15)--(.15,.15);}}}

In this section we review the five $A_k$ dualities shown in Figure~\ref{fig:AkFamily}. The electric and the magnetic quiver have the same structure but different gauge ranks. Here and throughout the paper, white circles labelled by $N$ denote $\mathrm{USp}(2N)$ gauge groups and grey circles labelled by $M$ denote $\mathrm{SU}(M)$ gauge groups. Lines connecting gauge nodes denote bifundamental fields, while antisymmetric tensors are represented by vertical two-box Young diagrams. The flavor nodes are omitted.\footnote{We include the flavor nodes in the figures below whenever they are relevant to the discussion.}

Adopting the classification of~\cite{Brodie:1996xm}, we refer to the five models as the orchestra (IKS duality), the three loges and the mezzanine. The relation between the first loge and IKS duality and the confining limits relating the second loge to the third and the mezzanine were discussed in~\cite{Intriligator:1995ax}.

\begin{figure}[htbp]
\centering
\resizebox{.98\linewidth}{!}{%
\begin{tikzpicture}[x=1cm,y=1cm,line width=.65pt,>=stealth,
gauge/.style={circle,draw,fill=white,minimum size=7.6mm,inner sep=0pt,font=\small},
unitary/.style={gauge,fill=black!18},
every node/.style={font=\small}]
\begin{scope}[shift={(0,0)}]
\node[gauge] (a) at (0,0) {$N_c$};
\draw (a.north)--(0,.64);
\draw (-.105,.64) rectangle (.105,1.06) (-.105,.85)--(.105,.85);
\node[right] at (.11,.85) {$A$};
\node at (0,-.72) {Orchestra};
\node at (0,-1.15) {$\mathrm{Tr}A^{k+1}$};
\end{scope}
\begin{scope}[shift={(2.70,0)}]
\node[gauge] (a) at (-.60,0) {$N_c$};
\node[gauge] (b) at (.60,0) {$N'_c$};
\draw (a)--node[above,inner sep=5.5pt]{$\Phi$}(b);
\node at (0,-.72) {First loge};
\node at (0,-1.15) {$\mathrm{Tr}(\Phi\Phi^\tau)^{k+1}$};
\end{scope}
\begin{scope}[shift={(6.10,0)}]
\node[gauge] (a) at (-1.12,0) {$N_c$};
\node[unitary] (b) at (0,0) {$M_c$};
\node[gauge] (c) at (1.12,0) {$N'_c$};
\draw[->](a)--node[above,inner sep=5.5pt]{$X$}(b);
\draw[->](b)--node[above,inner sep=5.5pt]{$\widetilde X$}(c);
\node at (0,-.72) {Second loge};
\node at (0,-1.15) {$\mathrm{Tr}(\Phi\Phi^\tau)^{k+1}$};
\end{scope}
\begin{scope}[shift={(9.50,0)}]
\node[gauge] (a) at (-.60,0) {$N_c$};
\node[unitary] (b) at (.60,0) {$M_c$};
\draw[->](a)--node[above,inner sep=5.5pt]{$X$}(b);
\draw[->](b.north)--(.60,.64);
\draw (.495,.64) rectangle (.705,1.06) (.495,.85)--(.705,.85);
\node[right] at (.71,.85) {$\widetilde T$};
\node at (0,-.72) {Third loge};
\node at (0,-1.15) {$\mathrm{Tr}(T\widetilde T)^{k+1}$};
\end{scope}
\begin{scope}[shift={(12.45,0)}]
\node[unitary] (a) at (0,0) {$M_c$};
\draw[->](-.44,.64)--(a.north west);
\draw[->](a.north east)--(.44,.64);
\draw (-.545,.64) rectangle (-.335,1.06) (-.545,.85)--(-.335,.85);
\draw (.335,.64) rectangle (.545,1.06) (.335,.85)--(.545,.85);
\node[left] at (-.55,.85) {$T$};\node[right] at (.55,.85) {$\widetilde T$};
\node at (0,-.72) {Mezzanine};
\node at (0,-1.15) {$\mathrm{Tr}(T\widetilde T)^{k+1}$};
\end{scope}
\end{tikzpicture}}
\caption{Electric quivers and polynomial superpotentials of the five $A_k$ models.}
\label{fig:AkFamily}
\end{figure}
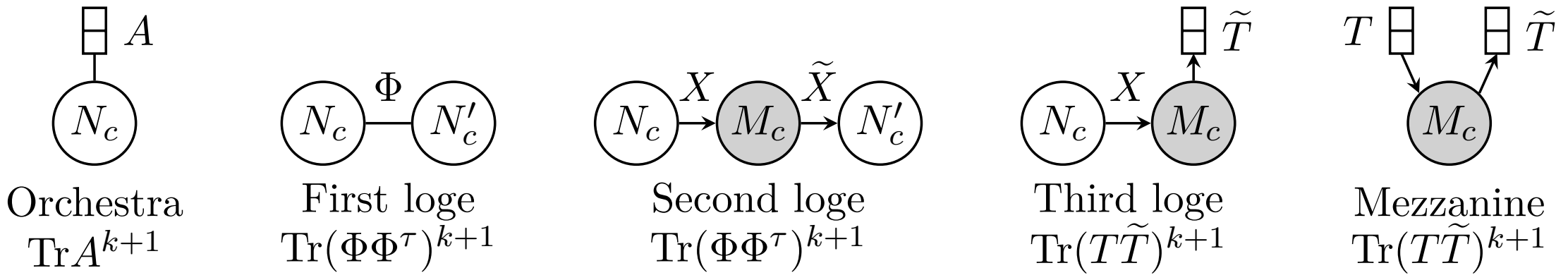

For each duality we give the matter content, the superpotentials, the meson map and the corresponding superconformal index identity. We also provide the explicit expressions for the full magnetic superpotentials of the second and third loges, which were left implicit in~\cite{Intriligator:1995ax}. Rather than writing the integrands explicitly, we list the matter representations and fugacities in the corresponding tables and use the conventions of~\cite{Romelsberger:2007ec,Dolan:2008qi,Rastelli:2016tbz}.

A chiral field with $R$-charge $R$ and Abelian charges $F_a$ has fugacity
\[
 t=(pq)^{R/2}\prod_a v_a^{F_a},
\]
where $v_a$ are the corresponding flavor fugacities. The balancing conditions follow from anomaly cancellation and the constraints imposed by the superpotential. In particular, each superpotential term has fugacity $pq$. We define
\begin{equation}\label{eq:AkDelta}
\Delta\equiv\frac{1}{k+1},\qquad \alpha\equiv(pq)^\Delta .
\end{equation}

We denote by $I_G$ the contribution to the index from the gauge and gauge-charged fields. For a gauge group $G$ of rank $N$ the vector multiplet contribution is included in the integration measure
\begin{equation}\label{eq:Imeasure}
 \mathrm d\mu_G(z)\equiv
 \frac{[(p;p)_\infty(q;q)_\infty]^N}{|W_G|}
 \prod_{i=1}^{N}\frac{\mathrm dz_i}{2\pi\mathrm i z_i}
 \prod_{\lambda\in\Delta_G}\frac{1}{\Gamma_e(z^\lambda)} ,
\end{equation}
where $\Delta_G$ is the set of roots, $W_G$ is the Weyl group, $\Gamma_e$ is the elliptic gamma function and $(x;q)_\infty=\prod_{n=0}^{\infty}(1-xq^n)$. For $\mathrm{SU}(M_c)$ we set $z_{M_c}=(\prod_{i=1}^{M_c-1}z_i)^{-1}$.
A chiral field of fugacity $t$ contributes $\Gamma_e(tz)$ for each weight with gauge fugacity $z$, where $\Gamma_e(z)\equiv\Gamma_e(z;p,q)$. The signs in $\Gamma_e(tz_i^{\pm1}z_j^{\pm1})$ are independent.

In the arguments of $I_G$ we list the fugacities of the tensors and bifundamentals before the semicolon and those of the quarks after it, in the order of the corresponding table. We write $\mathbf u=(u_i)$ and $t/\mathbf u=(t/u_i)$, and similarly for the other sets of flavor fugacities. For a magnetic singlet $M$, $\Gamma_e(M)$ denotes the product over its flavor components with the fugacities that can be read from the tables below.

Throughout this paper we use anomaly-free $R$-charges compatible with the superpotential. We do not determine the conformal windows of these theories, which would require a separate analysis of the relevance of the polynomial superpotentials and of accidental symmetries along the lines of~\cite{Intriligator:2003mi}.

\subsection{IKS duality}
\label{sec:AkIKS}

The electric theory of the IKS duality~\cite{Intriligator:1995ff} has gauge group $\mathrm{USp}(2N_c)$, a traceless antisymmetric tensor $A$ and $2N_f$ fundamentals $Q_i$. The magnetic theory has the same charged matter content, with tensor $\mathcal Y$, dual quarks $q^i$ and gauge group $\mathrm{USp}(2\widetilde N_c)$, where
\begin{equation}\label{eq:AkIKSRank}
\widetilde N_c=k(N_f-2)-N_c .
\end{equation}
The flavor group is $\mathrm{SU}(2N_f)$. The matter content and the corresponding fugacities are given in Table~\ref{tab:IKSCharges}.
\begin{table}[H]
\centering
\small
\setlength{\tabcolsep}{7pt}
\renewcommand{\arraystretch}{1.13}
\begin{tabular}{@{}cccc@{}}
\toprule
\multicolumn{4}{c}{Electric}\\
\midrule
Field & $\mathrm{USp}(2N_c)$ & $\mathrm{SU}(2N_f)$ & Fugacity\\
\midrule
$A$ & ${\antisymRep}_0$ & $1$ & $\alpha$\\
$Q_i$ & $\square$ & $\square$ & $u_i$\\
\midrule
\multicolumn{4}{c}{Magnetic}\\
\midrule
Field & $\mathrm{USp}(2\widetilde N_c)$ & $\mathrm{SU}(2N_f)$ & Fugacity\\
\midrule
$\mathcal Y$ & ${\antisymRep}_0$ & $1$ & $\alpha$\\
$q^i$ & $\square$ & $\overline\square$ & $\alpha/u_i$\\
\bottomrule
\end{tabular}
\caption{Charged matter in the IKS duality.}
\label{tab:IKSCharges}
\end{table}
The subscript zero denotes the traceless tensor. Using the invariant symplectic tensors $J,\widetilde J$, we write $A^TJ=JA$ and $\mathcal Y^T\widetilde J=\widetilde J\mathcal Y$.
The superpotentials and the meson map are
\begin{equation}\label{eq:AkIKSW}
\begin{gathered}
W_{\mathrm{el}}=\operatorname{Tr}A^{k+1},\qquad (\mathcal M_j)_{il}\longleftrightarrow Q_i^TJA^jQ_l,\\
W_{\mathrm{mag}}=\operatorname{Tr}\mathcal Y^{k+1}
+\sum_{j=0}^{k-1}\mathcal M_j\widehat{\mathcal M}_{k-1-j}.
\end{gathered}
\end{equation}
Here $\mathcal M_j$ are elementary singlets in the magnetic theory, whereas
\begin{equation}
 (\widehat{\mathcal M}_j)^{il}\equiv (q^i)^T\widetilde J\mathcal Y^j q^l .
\end{equation}
In order to simplify the notation of the magnetic superpotentials, we use the same symbols for the electric mesons and the corresponding elementary singlets in the magnetic theory. A hat denotes the analogous meson built from elementary magnetic fields. Flavor indices are contracted with the invariant tensors of the corresponding flavor groups.
For $0\leq j\leq k-1$ the mesons $\mathcal M_j$ transform in the antisymmetric representation of the flavor group and have fugacities $\alpha^ju_iu_l$.

The $R$-charges are $R(A)=R(\mathcal Y)=2\Delta$ and
\begin{equation}
R(Q)=1-\frac{2\Delta(N_c+k)}{N_f},\qquad R(q)=2\Delta-R(Q).
\end{equation}
The electric balancing condition is
\begin{equation}\label{eq:AkIKSBC}
\alpha^{2(N_c-1)}\prod_{i=1}^{2N_f}u_i=(pq)^{N_f-2}.
\end{equation}
The corresponding index identity was conjectured in~\cite{Spiridonov:2009za}. The sequence of IP dualities used in~\cite{Benvenuti:2024glr} to derive the IKS duality provides a derivation for $N_c,\widetilde N_c>k$, where the confining quivers are defined. In the following we assume its validity for the ranks involved. In section~\ref{sec:AkIndices} we use this identity to derive those of the three loges and the mezzanine. The IKS identity reads
\begin{equation}\label{eq:AkIKSIndex}
I_{\mathrm{USp}(2N_c)}\big(\alpha;\mathbf u\big)=
\prod_{j=0}^{k-1}\prod_{i<l}\Gamma_e(\alpha^ju_iu_l)\,I_{\mathrm{USp}(2\widetilde N_c)}\big(\alpha;\alpha/\mathbf u\big) .
\end{equation}
IP duality generates antisymmetric tensors including their trace. We therefore use IKS duality with the trace included on both sides, as in footnote~20 of~\cite{Bajeot:2023gyl}. The trace contributes a factor $\Gamma_e(\alpha)$ to both sides of~\eqref{eq:AkIKSIndex}.

\subsection{First loge: \texorpdfstring{$\mathrm{USp}\times\mathrm{USp}$}{USp x USp}}
\label{sec:Akmodel}

The electric theory of the first loge duality~\cite{Intriligator:1995ax} has gauge group $\mathrm{USp}(2N_c)\times\mathrm{USp}(2N'_c)$ and the two nodes have $2N_f$ and $2N'_f$ flavors, respectively. Their invariant tensors are $J_1,J_2$. We write the bifundamental $\Phi$ as a matrix with one raised index and define
\begin{equation}\label{eq:PhiTau}
\Phi^\tau\equiv J_2^{-1}\Phi^TJ_1 .
\end{equation}
The magnetic group is $\mathrm{USp}(2\widetilde N_c)\times\mathrm{USp}(2\widetilde N'_c)$, where
\begin{equation}\label{eq:AkMagRanks}
\widetilde N_c=(k+1)N_f+kN'_f-2(k+1)-N_c,\qquad
\widetilde N'_c=kN_f+(k+1)N'_f-2(k+1)-N'_c .
\end{equation}
The flavor group is $\mathrm{SU}(2N_f)\times\mathrm{SU}(2N'_f)$. Tables~\ref{tab:FirstLogeCharges} and~\ref{tab:FirstLogeMesons} list the charged matter and the mesons, respectively.
\begin{table}[H]
\centering
\small
\setlength{\tabcolsep}{5pt}
\renewcommand{\arraystretch}{1.13}
\begin{tabular}{@{}cccccc@{}}
\toprule
\multicolumn{6}{c}{Electric}\\
\midrule
Field & $\mathrm{USp}(2N_c)$ & $\mathrm{USp}(2N'_c)$ & $\mathrm{SU}(2N_f)$ & $\mathrm{SU}(2N'_f)$ & Fugacity\\
\midrule
$\Phi$ & $\square$ & $\square$ & $1$ & $1$ & $\alpha^{1/2}$\\
$S_a$ & $\square$ & $1$ & $\square$ & $1$ & $u_a$\\
$S'_{a'}$ & $1$ & $\square$ & $1$ & $\square$ & $v_{a'}$\\
\midrule
\multicolumn{6}{c}{Magnetic}\\
\midrule
Field & $\mathrm{USp}(2\widetilde N_c)$ & $\mathrm{USp}(2\widetilde N'_c)$ & $\mathrm{SU}(2N_f)$ & $\mathrm{SU}(2N'_f)$ & Fugacity\\
\midrule
$Y$ & $\square$ & $\square$ & $1$ & $1$ & $\alpha^{1/2}$\\
$s_a$ & $\square$ & $1$ & $\overline\square$ & $1$ & $\alpha^{1/2}/u_a$\\
$s'_{a'}$ & $1$ & $\square$ & $1$ & $\overline\square$ & $\alpha^{1/2}/v_{a'}$\\
\bottomrule
\end{tabular}
\caption{Charged matter in the first loge duality.}
\label{tab:FirstLogeCharges}
\end{table}

The singlets of the magnetic theory correspond to the electric mesons.
\begin{table}[H]
\centering
\renewcommand{\arraystretch}{1.2}
\begin{tabular}{clc}
\toprule
Meson & Electric expression & Fugacity\\
\midrule
$(M_j)_{ab}$ & $S_a^TJ_1(\Phi\Phi^\tau)^jS_b$ & $\alpha^ju_au_b$\\
$(M'_j)_{a'b'}$ & $(S'_{a'})^TJ_2(\Phi^\tau\Phi)^jS'_{b'}$ & $\alpha^jv_{a'}v_{b'}$\\
$(P_r)_{aa'}$ & $S_a^TJ_1(\Phi\Phi^\tau)^r\Phi S'_{a'}$ & $\alpha^{r+1/2}u_av_{a'}$\\
\bottomrule
\end{tabular}
\caption{Mesons of the first loge. The indices range over $0\leq j\leq k$ and $0\leq r<k$.}
\label{tab:FirstLogeMesons}
\end{table}
The $M_j$ and $M'_j$ are antisymmetric tensors of the first and second flavor group, respectively, and $P_r$ is a bifundamental of the flavor groups.
The superpotentials are
\begin{equation}\label{eq:WAkElectric}
W_{\mathrm{el}}=\operatorname{Tr}(\Phi\Phi^\tau)^{k+1},
\end{equation}
\begin{equation}\label{eq:WAkMagnetic}
\begin{aligned}
W_{\mathrm{mag}}={}&\operatorname{Tr}(YY^\tau)^{k+1}
+\sum_{j=0}^{k}\left(M_j\widehat M_{k-j}+M'_j\widehat M'_{k-j}\right)
+\sum_{r=0}^{k-1}P_r\widehat P_{k-1-r},
\end{aligned}
\end{equation}
where $Y^\tau=\widetilde J_2^{-1}Y^T\widetilde J_1$. The $R$-charges are
\begin{equation}\label{eq:AkElectricR}
\begin{aligned}
R(\Phi)&=R(Y)=\Delta, & &\\
R(S)&=1-\frac{N_c+1-k\Delta N'_c}{N_f},
& R(s)&=\Delta-R(S),\\
R(S')&=1-\frac{N'_c+1-k\Delta N_c}{N'_f},
& R(s')&=\Delta-R(S').
\end{aligned}
\end{equation}

The balancing conditions at the two symplectic nodes are
\begin{equation}\label{eq:AkBalancing}
\alpha^{N'_c}\prod_{a=1}^{2N_f}u_a=(pq)^{N_f+N'_c-N_c-1},\qquad
\alpha^{N_c}\prod_{a'=1}^{2N'_f}v_{a'}=(pq)^{N'_f+N_c-N'_c-1}.
\end{equation}
The index relation that we will derive is
\begin{equation}\label{eq:AkIndexIdentity}
\begin{aligned}
&I_{\mathrm{USp}(2N_c)\times\mathrm{USp}(2N'_c)}\big(\alpha^{1/2};\mathbf u,\mathbf v\big)
=\prod_{j=0}^k\left[\Gamma_e(M_j)\Gamma_e(M'_j)\right]
\prod_{r=0}^{k-1}\Gamma_e(P_r)\\
&\quad\times I_{\mathrm{USp}(2\widetilde N_c)\times\mathrm{USp}(2\widetilde N'_c)}\big(\alpha^{1/2};\alpha^{1/2}/\mathbf u,\alpha^{1/2}/\mathbf v\big) .
\end{aligned}
\end{equation}

\subsection{Second loge: \texorpdfstring{$\mathrm{USp}\times\mathrm{SU}\times\mathrm{USp}$}{USp x SU x USp}}
\label{sec:ThreeNodeAkModel}

The electric theory of the second loge duality~\cite{Intriligator:1995ax} has gauge group $\mathrm{USp}(2N_c)\times\mathrm{SU}(M_c)\times\mathrm{USp}(2N'_c)$.
The outer nodes carry $2N_f$ and $2N'_f$ fundamentals $S,S'$; the unitary node has $M_f$ fundamentals $Q$ and $M'_f$ antifundamentals $\widetilde Q$.
The bifundamentals are $X$ and $\widetilde X$, respectively in the fundamental and antifundamental of the unitary group.
We arrange their symplectic indices in columns and define
\begin{equation}\label{eq:ThreeNodeAkCompositePhi}
\Phi\equiv X^T\widetilde X J_2,\qquad
T\equiv XJ_1X^T,\qquad \widetilde T\equiv-\widetilde XJ_2\widetilde X^T .
\end{equation}
With this choice of sign, $\Phi\Phi^\tau=X^T\widetilde T XJ_1$. By cyclicity of the trace the electric superpotential is
\begin{equation}\label{eq:ThreeNodeAkWelectric}
W_{\mathrm{el}}=\operatorname{Tr}(\Phi\Phi^\tau)^{k+1}
=\operatorname{Tr}(T\widetilde T)^{k+1}.
\end{equation}
We allow $N_f$ and $N'_f$ to be half-integers, so that the numbers of symplectic fundamentals $2N_f$ and $2N'_f$ can be odd. The cubic and Witten gauge anomalies cancel for
\begin{equation}\label{eq:ThreeNodeAkAnomalies}
M_f+2N_c=M'_f+2N'_c,\qquad M_c+2N_f,\ M_c+2N'_f\in2\mathbb Z .
\end{equation}
The magnetic group is $\mathrm{USp}(2\widetilde N_c)\times\mathrm{SU}(\widetilde M_c)\times\mathrm{USp}(2\widetilde N'_c)$. Defining $L\equiv M_f+M'_f+2N_f+2N'_f-4$, the ranks are
\begin{equation}\label{eq:ThreeNodeAkMagneticRanks}
\begin{aligned}
\widetilde M_c&=(k+1)L-M_f-2N_c,\\
2\widetilde N_c&=(k+1)L-2N_f-M_c,\qquad
2\widetilde N'_c=(k+1)L-2N'_f-M_c .
\end{aligned}
\end{equation}
The flavor group is
$\mathrm{SU}(M_f)\times\mathrm{SU}(M'_f)\times\mathrm{SU}(2N_f)\times\mathrm{SU}(2N'_f)$.
In the magnetic theory the flavors of the unitary and symplectic nodes are exchanged. Tables~\ref{tab:SecondLogeCharges} and~\ref{tab:SecondLogeMesons} list the charged matter and the mesons, respectively.
\begin{table}[H]
\centering
\footnotesize
\setlength{\tabcolsep}{2.3pt}
\renewcommand{\arraystretch}{1.13}
\begin{tabular}{@{}ccccccccc@{}}
\toprule
\multicolumn{9}{c}{Electric}\\
\midrule
Field & $\mathrm{USp}(2N_c)$ & $\mathrm{SU}(M_c)$ & $\mathrm{USp}(2N'_c)$ & $\mathrm{SU}(M_f)$ & $\mathrm{SU}(M'_f)$ & $\mathrm{SU}(2N_f)$ & $\mathrm{SU}(2N'_f)$ & Fugacity\\
\midrule
$X$ & $\square$ & $\square$ & $1$ & $1$ & $1$ & $1$ & $1$ & $z_X$\\
$\widetilde X$ & $1$ & $\overline\square$ & $\square$ & $1$ & $1$ & $1$ & $1$ & $z_{\widetilde X}$\\
$Q_i$ & $1$ & $\square$ & $1$ & $\square$ & $1$ & $1$ & $1$ & $c_i$\\
$\widetilde Q_t$ & $1$ & $\overline\square$ & $1$ & $1$ & $\square$ & $1$ & $1$ & $d_t$\\
$S_a$ & $\square$ & $1$ & $1$ & $1$ & $1$ & $\square$ & $1$ & $u_a$\\
$S'_{a'}$ & $1$ & $1$ & $\square$ & $1$ & $1$ & $1$ & $\square$ & $v_{a'}$\\
\midrule
\multicolumn{9}{c}{Magnetic}\\
\midrule
Field & $\mathrm{USp}(2\widetilde N_c)$ & $\mathrm{SU}(\widetilde M_c)$ & $\mathrm{USp}(2\widetilde N'_c)$ & $\mathrm{SU}(M_f)$ & $\mathrm{SU}(M'_f)$ & $\mathrm{SU}(2N_f)$ & $\mathrm{SU}(2N'_f)$ & Fugacity\\
\midrule
$Y$ & $\square$ & $\square$ & $1$ & $1$ & $1$ & $1$ & $1$ & $z_Y$\\
$\widetilde Y$ & $1$ & $\overline\square$ & $\square$ & $1$ & $1$ & $1$ & $1$ & $z_{\widetilde Y}$\\
$q_a$ & $1$ & $\square$ & $1$ & $1$ & $1$ & $\overline\square$ & $1$ & $z_Y/u_a$\\
$\widetilde q_{a'}$ & $1$ & $\overline\square$ & $1$ & $1$ & $1$ & $1$ & $\overline\square$ & $z_{\widetilde Y}/v_{a'}$\\
$s_i$ & $\square$ & $1$ & $1$ & $\overline\square$ & $1$ & $1$ & $1$ & $z_X/c_i$\\
$s'_t$ & $1$ & $1$ & $\square$ & $1$ & $\overline\square$ & $1$ & $1$ & $z_{\widetilde X}/d_t$\\
\bottomrule
\end{tabular}
\caption{Charged matter in the second loge duality.}
\label{tab:SecondLogeCharges}
\end{table}

\begin{table}[H]
\centering
\renewcommand{\arraystretch}{1.22}
\begin{tabular}{cll}
\toprule
Meson & Electric expression & Fugacity\\
\midrule
$(\mathcal M_j)_{it}$ & $\widetilde Q(T\widetilde T)^jQ$ & $\alpha^jc_id_t$\\
$(P_j)_{il}$ & $Q^T\widetilde T(T\widetilde T)^jQ$ & $\alpha^jz_{\widetilde X}^2c_ic_l$\\
$(\widetilde P_j)_{tt'}$ & $\widetilde Q(T\widetilde T)^jT\widetilde Q^T$ & $\alpha^jz_X^2d_td_{t'}$\\
$(N_j)_{ab}$ & $S^TJ_1(\Phi\Phi^\tau)^jS$ & $\alpha^ju_au_b$\\
$(N'_j)_{a'b'}$ & $(S')^TJ_2(\Phi^\tau\Phi)^jS'$ & $\alpha^jv_{a'}v_{b'}$\\
$(L_j)_{aa'}$ & $S^TJ_1(\Phi\Phi^\tau)^j\Phi S'$ & $\alpha^{j+1/2}u_av_{a'}$\\
$(\widetilde R_j)_{ta}$ & $\widetilde Q(T\widetilde T)^jXJ_1S$ & $\alpha^jz_Xd_tu_a$\\
$(R'_j)_{ia'}$ & $Q^T(\widetilde TT)^j\widetilde XJ_2S'$ & $\alpha^jz_{\widetilde X}c_iv_{a'}$\\
$(R_r)_{ia}$ & $Q^T(\widetilde TT)^r\widetilde TXJ_1S$ & $\alpha^rz_Xz_{\widetilde X}^{2}c_iu_a$\\
$(\widetilde R'_r)_{ta'}$ & $\widetilde Q(T\widetilde T)^rT\widetilde XJ_2S'$ & $\alpha^rz_X^2z_{\widetilde X}d_tv_{a'}$\\
\bottomrule
\end{tabular}
\caption{Mesons of the second loge. The indices range over $0\leq j\leq k$ and $0\leq r<k$.}
\label{tab:SecondLogeMesons}
\end{table}
For the fields on the electric side one can choose $R(X)=R(\widetilde X)=\Delta/2$ and
\begin{equation}\label{eq:ThreeNodeAkR}
\begin{aligned}
R(Q)&=1-\frac{M_c-2N_c+\tfrac12(M_f+2N_f-M'_f-2N'_f)+\Delta N_c}{M_f},\\
R(S)&=1-\frac{2N_c-M_c+2+\Delta M_c/2}{2N_f}.
\end{aligned}
\end{equation}
The charges of $\widetilde Q$ and $S'$ follow by exchanging primed and unprimed quantities. The same choice gives $R(Y)=R(\widetilde Y)=\Delta/2$, and the magnetic quark charges are read from the table.

The $P_j,\widetilde P_j,N_j,N'_j$ transform in antisymmetric flavor representations and all other mesons in bifundamental representations.
We define the hatted meson polynomials by replacing $(Q,\widetilde Q,S,S',X,\widetilde X)$ by $(q,\widetilde q,s,s',Y,\widetilde Y)$ and the electric invariant tensors by the magnetic ones. $\Phi_{\mathrm m}=Y^T\widetilde Y\widetilde J_2$, $\widehat T=Y\widetilde J_1Y^T$ and $\widehat{\widetilde T}=-\widetilde Y\widetilde J_2\widetilde Y^T$.
The magnetic superpotential is
\begin{equation}\label{eq:ThreeNodeAkWmagnetic}
\begin{aligned}
W_{\mathrm{mag}}={}&\operatorname{Tr}(\Phi_{\mathrm m}\Phi_{\mathrm m}^\tau)^{k+1}
+\sum_{j=0}^k\big[\mathcal M_j\widehat L_{k-j}+L_j\widehat{\mathcal M}_{k-j}
+P_j\widehat N_{k-j}+N_j\widehat P_{k-j}\\
&+\widetilde P_j\widehat N'_{k-j}+N'_j\widehat{\widetilde P}_{k-j}
+R'_j\widehat{\widetilde R}_{k-j}+\widetilde R_j\widehat R'_{k-j}\big]\\
&+\sum_{r=0}^{k-1}\big[R_r\widehat R_{k-1-r}
+\widetilde R'_r\widehat{\widetilde R}'_{k-1-r}\big].
\end{aligned}
\end{equation}

The electric fugacities satisfy
\begin{equation}\label{eq:ThreeNodeAkIndexBalancing}
\begin{gathered}
z_Xz_{\widetilde X}=\alpha^{1/2},\qquad z_X^{2N_c}z_{\widetilde X}^{2N'_c}\prod_i c_i\prod_t d_t=(pq)^{M_f+2N_c-M_c},\\
z_X^{M_c}\prod_a u_a=(pq)^{M_c/2+N_f-N_c-1},\qquad z_{\widetilde X}^{M_c}\prod_{a'}v_{a'}=(pq)^{M_c/2+N'_f-N'_c-1}.
\end{gathered}
\end{equation}
The magnetic fugacities $z_Y,z_{\widetilde Y}$ are determined by
\begin{equation}\label{eq:ThreeNodeAkIndexMagneticFugacities}
z_Yz_{\widetilde Y}=\alpha^{1/2},\qquad
z_Y^{\widetilde M_c}=z_X^{M_c-M_f}\prod_i c_i\prod_a u_a,\qquad
z_{\widetilde Y}^{\widetilde M_c}=z_{\widetilde X}^{M_c-M'_f}\prod_t d_t\prod_{a'}v_{a'} .
\end{equation}
The last equation follows from the first two and~\eqref{eq:ThreeNodeAkIndexBalancing}.
Roots in the magnetic fugacities are equivalent up to a change of unitary gauge holonomies by an element of the center.

The index relation is
\begin{equation}\label{eq:ThreeNodeAkIndexIdentity}
\begin{aligned}
&I_{\mathrm{USp}(2N_c)\times\mathrm{SU}(M_c)\times\mathrm{USp}(2N'_c)}\big(z_X,z_{\widetilde X};\mathbf c,\mathbf d,\mathbf u,\mathbf v\big)
=\prod_{r=0}^{k-1}\big[\Gamma_e(R_r)\Gamma_e(\widetilde R'_r)\big]\\
&\quad\times\prod_{j=0}^k\big[
\Gamma_e(\mathcal M_j)\Gamma_e(P_j)\Gamma_e(\widetilde P_j)
\Gamma_e(N_j)\Gamma_e(N'_j)
\Gamma_e(L_j)\Gamma_e(\widetilde R_j)\Gamma_e(R'_j)\big]\\
&\quad\times I_{\mathrm{USp}(2\widetilde N_c)\times\mathrm{SU}(\widetilde M_c)\times\mathrm{USp}(2\widetilde N'_c)}\big(z_Y,z_{\widetilde Y};z_Y/\mathbf u,z_{\widetilde Y}/\mathbf v,z_X/\mathbf c,z_{\widetilde X}/\mathbf d\big) .
\end{aligned}
\end{equation}

\subsection{Third loge: \texorpdfstring{$\mathrm{USp}\times\mathrm{SU}$}{USp x SU} with an antisymmetric tensor}
\label{sec:SUUSpModel}

The electric theory of the third loge duality~\cite{Intriligator:1995ax} has gauge group $\mathrm{USp}(2N_c)\times\mathrm{SU}(M_c)$. The bifundamental $X$ and the flavors $Q,\widetilde Q,S$ are in the same representations as in the previous subsection. Here $\widetilde T$ is an elementary conjugate antisymmetric tensor of $\mathrm{SU}(M_c)$; $T=XJ_1X^T$ is composite. We use the polynomial
\begin{equation}\label{eq:SUUSpElectricW}
W_{\mathrm{el}}=\operatorname{Tr}(T\widetilde T)^{k+1}.
\end{equation}
The anomaly cancellation conditions are
\begin{equation}\label{eq:SUUSpAnomalies}
M_f+2N_c=M'_f+M_c-4,\qquad M_c+2N_f\in 2\mathbb Z .
\end{equation}
Here $M'_f$ counts all antifundamentals. The magnetic group is $\mathrm{USp}(2\widetilde N_c)\times\mathrm{SU}(\widetilde M_c)$, where, using $L\equiv M_f+M'_f+2N_f-4$, the ranks are
\begin{equation}\label{eq:SUUSpRanks}
\widetilde M_c=(k+1)L-M_f-2N_c,\qquad
2\widetilde N_c=(k+1)L-2N_f-M_c.
\end{equation}
The flavor group is $\mathrm{SU}(M_f)\times\mathrm{SU}(M'_f)\times\mathrm{SU}(2N_f)$. Tables~\ref{tab:ThirdLogeCharges} and~\ref{tab:ThirdLogeMesons} list the charged matter and the mesons, respectively.
\begin{table}[H]
\centering
\small
\setlength{\tabcolsep}{3pt}
\renewcommand{\arraystretch}{1.13}
\begin{tabular}{@{}ccccccc@{}}
\toprule
\multicolumn{7}{c}{Electric}\\
\midrule
Field & $\mathrm{USp}(2N_c)$ & $\mathrm{SU}(M_c)$ & $\mathrm{SU}(M_f)$ & $\mathrm{SU}(M'_f)$ & $\mathrm{SU}(2N_f)$ & Fugacity\\
\midrule
$X$ & $\square$ & $\square$ & $1$ & $1$ & $1$ & $z_X$\\
$\widetilde T$ & $1$ & $\overline{\antisymRep}$ & $1$ & $1$ & $1$ & $z_{\widetilde T}$\\
$Q_i$ & $1$ & $\square$ & $\square$ & $1$ & $1$ & $c_i$\\
$\widetilde Q_t$ & $1$ & $\overline\square$ & $1$ & $\square$ & $1$ & $d_t$\\
$S_a$ & $\square$ & $1$ & $1$ & $1$ & $\square$ & $u_a$\\
\midrule
\multicolumn{7}{c}{Magnetic}\\
\midrule
Field & $\mathrm{USp}(2\widetilde N_c)$ & $\mathrm{SU}(\widetilde M_c)$ & $\mathrm{SU}(M_f)$ & $\mathrm{SU}(M'_f)$ & $\mathrm{SU}(2N_f)$ & Fugacity\\
\midrule
$Y$ & $\square$ & $\square$ & $1$ & $1$ & $1$ & $z_Y$\\
$\widehat{\widetilde T}$ & $1$ & $\overline{\antisymRep}$ & $1$ & $1$ & $1$ & $z_{\widehat{\widetilde T}}$\\
$q_a$ & $1$ & $\square$ & $1$ & $1$ & $\overline\square$ & $z_Y/u_a$\\
$\widetilde q_t$ & $1$ & $\overline\square$ & $1$ & $\overline\square$ & $1$ & $\alpha/(z_Xz_Yd_t)$\\
$s_i$ & $\square$ & $1$ & $\overline\square$ & $1$ & $1$ & $z_X/c_i$\\
\bottomrule
\end{tabular}
\caption{Charged matter in the third loge duality.}
\label{tab:ThirdLogeCharges}
\end{table}
A choice of $R$-charges is $R(X)=\Delta/2$ and $R(\widetilde T)=\Delta$. The charge of $S$ is then fixed by~\eqref{eq:ThreeNodeAkR}, while
\begin{equation}
\begin{aligned}
R(Q)&=1-\frac{M_c-2N_c+\tfrac12(M_f+2N_f-M'_f)+\Delta N_c}{M_f},\\
R(\widetilde Q)&=1-\frac{\tfrac12(-M_f-2N_f+M'_f)+\Delta(M_c+2k)}{M'_f}.
\end{aligned}
\end{equation}
The magnetic tensor charges obey $R(Y)=\Delta/2$ and $R(\widehat{\widetilde T})=\Delta$.
\begin{table}[H]
\centering
\renewcommand{\arraystretch}{1.2}
\begin{tabular}{cll}
\toprule
Meson & Electric expression & Fugacity\\
\midrule
$(\mathcal M_j)_{it}$ & $\widetilde Q(T\widetilde T)^jQ$ & $\alpha^jc_id_t$\\
$(P_j)_{il}$ & $Q^T\widetilde T(T\widetilde T)^jQ$ & $\alpha^jz_{\widetilde T}c_ic_l$\\
$(N_j)_{ab}$ & $S^TJ_1(X^T\widetilde T XJ_1)^jS$ & $\alpha^ju_au_b$\\
$(\widetilde R_j)_{ta}$ & $\widetilde Q(T\widetilde T)^jXJ_1S$ & $\alpha^jz_Xd_tu_a$\\
$(\widetilde P_r)_{tt'}$ & $\widetilde Q(T\widetilde T)^rT\widetilde Q^T$ & $\alpha^rz_X^2d_td_{t'}$\\
$(R_r)_{ia}$ & $Q^T(\widetilde TT)^r\widetilde TXJ_1S$ & $\alpha^rz_{\widetilde T}z_Xc_iu_a$\\
\bottomrule
\end{tabular}
\caption{Mesons of the third loge. The indices range over $0\leq j\leq k$ and $0\leq r<k$.}
\label{tab:ThirdLogeMesons}
\end{table}
The $P_j,N_j,\widetilde P_r$ are antisymmetric in flavor indices. The magnetic superpotential, with $\widehat T=Y\widetilde J_1Y^T$, is
\begin{equation}\label{eq:SUUSpMagneticW}
\begin{aligned}
W_{\mathrm{mag}}={}&\operatorname{Tr}(\widehat T\widehat{\widetilde T})^{k+1}
+\sum_{j=0}^{k}\big[\mathcal M_j\widehat{\widetilde R}_{k-j}
+\widetilde R_j\widehat{\mathcal M}_{k-j}
+P_j\widehat N_{k-j}+N_j\widehat P_{k-j}\big]\\
&+\sum_{r=0}^{k-1}\big[\widetilde P_r\widehat{\widetilde P}_{k-1-r}
+R_r\widehat R_{k-1-r}\big].
\end{aligned}
\end{equation}
The balancing conditions are
\begin{equation}\label{eq:SUUSpBalancing}
\begin{gathered}
z_X^2z_{\widetilde T}=\alpha,\qquad z_X^{M_c}\prod_a u_a=(pq)^{M_c/2+N_f-N_c-1},\\
z_X^{2N_c}z_{\widetilde T}^{M_c-2}\prod_i c_i\prod_t d_t
=(pq)^{M_f+2N_c-M_c+1}.
\end{gathered}
\end{equation}
The magnetic fugacities in the table are fixed by the meson couplings and the magnetic symplectic balancing condition:
\begin{equation}\label{eq:SUUSpMagneticFugacities}
z_Y^2z_{\widehat{\widetilde T}}=\alpha,\qquad
z_Y^{\widetilde M_c}=z_X^{M_c-M_f}\prod_i c_i\prod_a u_a .
\end{equation}
The corresponding index identity for the polynomial theories is
\begin{equation}\label{eq:SUUSpIndex}
\begin{aligned}
&I_{\mathrm{USp}(2N_c)\times\mathrm{SU}(M_c)}\big(z_X,z_{\widetilde T};\mathbf c,\mathbf d,\mathbf u\big)
=\prod_{j=0}^{k}\big[\Gamma_e(\mathcal M_j)\Gamma_e(P_j)
\Gamma_e(N_j)\Gamma_e(\widetilde R_j)\big]\\
&\quad\times\prod_{r=0}^{k-1}\big[\Gamma_e(\widetilde P_r)\Gamma_e(R_r)\big]
\times I_{\mathrm{USp}(2\widetilde N_c)\times\mathrm{SU}(\widetilde M_c)}\big(z_Y,z_{\widehat{\widetilde T}};z_Y/\mathbf u,\alpha/(z_Xz_Y\mathbf d),z_X/\mathbf c\big) .
\end{aligned}
\end{equation}

\subsection{Mezzanine: \texorpdfstring{$\mathrm{SU}$}{SU} with an antisymmetric pair}
\label{sec:AkMezzanine}

The electric theory of the mezzanine duality~\cite{Intriligator:1995ax} has gauge group $\mathrm{SU}(M_c)$ with an antisymmetric pair $T,\widetilde T$ and $F$ pairs of fundamental and antifundamental chirals $Q,\widetilde Q$. The magnetic gauge group is $\mathrm{SU}(\widetilde M_c)$ with
\begin{equation}\label{eq:AkMezzanineRank}
\widetilde M_c=(2k+1)F-4k-M_c .
\end{equation}
It has an antisymmetric pair $\widehat T,\widehat{\widetilde T}$, $F$ pairs $q,\widetilde q$ and the mesons listed below. The flavor group is $\mathrm{SU}(F)\times\mathrm{SU}(F)$. Tables~\ref{tab:MezzanineCharges} and~\ref{tab:MezzanineMesons} list the charged matter and the mesons, respectively.
\begin{table}[H]
\centering
\small
\setlength{\tabcolsep}{5pt}
\renewcommand{\arraystretch}{1.13}
\begin{tabular}{@{}ccccc@{}}
\toprule
\multicolumn{5}{c}{Electric}\\
\midrule
Field & $\mathrm{SU}(M_c)$ & $\mathrm{SU}(F)$ & $\mathrm{SU}(F)$ & Fugacity\\
\midrule
$T$ & $\antisymRep$ & $1$ & $1$ & $z_T$\\
$\widetilde T$ & $\overline{\antisymRep}$ & $1$ & $1$ & $z_{\widetilde T}$\\
$Q_i$ & $\square$ & $\square$ & $1$ & $c_i$\\
$\widetilde Q_t$ & $\overline\square$ & $1$ & $\square$ & $d_t$\\
\midrule
\multicolumn{5}{c}{Magnetic}\\
\midrule
Field & $\mathrm{SU}(\widetilde M_c)$ & $\mathrm{SU}(F)$ & $\mathrm{SU}(F)$ & Fugacity\\
\midrule
$\widehat T$ & $\antisymRep$ & $1$ & $1$ & $z_{\widehat T}$\\
$\widehat{\widetilde T}$ & $\overline{\antisymRep}$ & $1$ & $1$ & $z_{\widehat{\widetilde T}}$\\
$q_i$ & $\square$ & $\overline\square$ & $1$ & $z_q/c_i$\\
$\widetilde q_t$ & $\overline\square$ & $1$ & $\overline\square$ & $\alpha/(z_qd_t)$\\
\bottomrule
\end{tabular}
\caption{Charged matter in the mezzanine duality.}
\label{tab:MezzanineCharges}
\end{table}
The common factor $z_q$ in the magnetic quark fugacities is fixed below. One may choose $R(T)=R(\widetilde T)=R(\widehat T)=R(\widehat{\widetilde T})=\Delta$ and
\begin{equation}
R(Q)=R(\widetilde Q)=1-\frac{\Delta(M_c+2k)}{F},\qquad R(q)=R(\widetilde q)=\Delta-R(Q).
\end{equation}

\begin{table}[H]
\centering
\renewcommand{\arraystretch}{1.2}
\begin{tabular}{clc}
\toprule
Meson & Electric expression & Fugacity\\
\midrule
$(\mathcal M_j)_{it}$ & $\widetilde Q(T\widetilde T)^jQ$ & $\alpha^jc_id_t$\\
$(P_r)_{il}$ & $Q^T\widetilde T(T\widetilde T)^rQ$ & $\alpha^rz_{\widetilde T}c_ic_l$\\
$(\widetilde P_r)_{tt'}$ & $\widetilde Q(T\widetilde T)^rT\widetilde Q^T$ & $\alpha^rz_Td_td_{t'}$\\
\bottomrule
\end{tabular}
\caption{Mesons of the mezzanine. The indices range over $0\leq j\leq k$ and $0\leq r<k$.}
\label{tab:MezzanineMesons}
\end{table}
The $P_r$ and $\widetilde P_r$ are antisymmetric in flavor indices. The electric and magnetic superpotentials are
\begin{equation}\label{eq:AkMezzanineW}
\begin{aligned}
W_{\mathrm{el}}&=\operatorname{Tr}(T\widetilde T)^{k+1},\\
W_{\mathrm{mag}}&=\operatorname{Tr}(\widehat T\widehat{\widetilde T})^{k+1}
+\sum_{j=0}^{k}\mathcal M_j\widehat{\mathcal M}_{k-j}
+\sum_{r=0}^{k-1}\big[P_r\widehat P_{k-1-r}+\widetilde P_r\widehat{\widetilde P}_{k-1-r}\big].
\end{aligned}
\end{equation}
The balancing conditions are
\begin{equation}\label{eq:AkMezzanineBC}
z_Tz_{\widetilde T}=\alpha,\qquad
\alpha^{M_c-2}\prod_{i=1}^F c_i\prod_{t=1}^F d_t=(pq)^{F-2}.
\end{equation}
The ILS baryon map and the meson couplings fix the magnetic fugacities as
\begin{equation}\label{eq:AkMezzanineMagneticFugacities}
z_{\widehat T}z_{\widehat{\widetilde T}}=\alpha,\qquad
z_q^2=z_T z_{\widehat T},\qquad
z_q^{\widetilde M_c}=z_T^{k(F-2)}\prod_i c_i.
\end{equation}
The remaining ambiguity in the choice of root for $z_q$ corresponds to a transformation by the center of the magnetic gauge group.
The index identity, conjectured in~\cite{Spiridonov:2009za}, is
\begin{equation}\label{eq:AkMezzanineIndex}
\begin{aligned}
&I_{\mathrm{SU}(M_c)}\big(z_T,z_{\widetilde T};\mathbf c,\mathbf d\big)
=\prod_{j=0}^{k}\Gamma_e(\mathcal M_j)
\prod_{r=0}^{k-1}\big[\Gamma_e(P_r)\Gamma_e(\widetilde P_r)\big]\\
&\quad\times I_{\mathrm{SU}(\widetilde M_c)}\big(z_{\widehat T},z_{\widehat{\widetilde T}};z_q/\mathbf c,\alpha/(z_q\mathbf d)\big) .
\end{aligned}
\end{equation}
\endgroup
\section{Higgsing and confinement}\label{sec:AkHiggs}
\begingroup
\setlength{\intextsep}{8pt}
\setlength{\abovecaptionskip}{4pt}
\setlength{\belowcaptionskip}{2pt}
\newcommand{\USpA}[1]{\mathrm{USp}(#1)}
\newcommand{\SUA}[1]{\mathrm{SU}(#1)}
\newcommand{\TrA}{\operatorname{Tr}}
\newcommand{\PfA}{\operatorname{Pf}}
\newcommand{\idA}{\mathbf 1}
\newcommand{\YfA}{\mathcal Y_{\mathrm f}}

\subsection{The first and second loges}\label{sec:AkFirstHiggs}

The first loge duality follows from IKS duality by the argument of~\cite{Intriligator:1995ax}. We recall the steps needed for the index calculation in section~\ref{sec:AkIndices}, following the derivation of the unitary duality in~\cite{Fang:2026ddf}. For $k=1$ the antisymmetric tensor generated by the first IP duality is massive and the first loge duality follows from three IP dualities. In the following we consider $k\geq2$. We label the symplectic groups by their ranks.
\begin{equation}\label{eq:Afirstsequence}
\begin{aligned}
 &(N_c,N'_c)
 \xrightarrow{\mathrm{IP}\ (N_c)} (N_1,N'_c)
 \xrightarrow{\mathrm{IKS}\ (N'_c)} (N_1,N_2)
 \\
 &\hspace{12mm}\xrightarrow{\text{Higgsing}}
 (\widetilde N_c,N_{1,\mathrm{diag}})
 \xrightarrow{\mathrm{IP}\ (N_{1,\mathrm{diag}})}
 (\widetilde N_c,\widetilde N'_c).
\end{aligned}
\end{equation}
The intermediate ranks are
\begin{equation}\label{eq:Afirst}
 N_1\equiv N_f+N'_c-N_c-2,\qquad
 N_2\equiv k(N_1+N_f+N'_f-2)-N'_c .
\end{equation}
The first IP duality gives the quiver of Figure~\ref{fig:Afirstip}. Besides $M_0$, the mesons are $\nu_a\equiv\Phi^\tau S_a$ and $A\equiv\Phi^\tau\Phi$. We denote the symplectic forms at the two nodes by $J_1,J_2$ at each step. The superpotential is
\begin{equation}\label{eq:AfirstW}
\begin{aligned}
 W_1={}&\TrA A^{k+1}+\TrA(A\varphi^\tau\varphi)
 +\sum_a\nu_a^TJ_2\varphi^\tau\widehat s^{\,a}\\
 &+\sum_{a<b}(M_0)_{ab}(\widehat s^{\,a})^TJ_1\widehat s^{\,b}.
\end{aligned}
\end{equation}
\begin{figure}[H]
\centering
\begin{tikzpicture}[x=1cm,y=1cm,line width=.65pt,>=stealth,every node/.style={font=\small},
g/.style={draw,circle,fill=white,minimum size=9mm,inner sep=0pt},u/.style={g,fill=black!18},fl/.style={draw,rectangle,minimum height=6mm,inner sep=3pt}]
\node[g] (l) at (0,0) {$N_1$};
\node[g] (r) at (3.4,0) {$N'_c$};
\node[fl] (s) at (1.7,-1.45) {$2N_f$};
\node[fl] (t) at (5.6,0) {$2N'_f$};
\draw (l)--node[above]{$\varphi$}(r);
\draw (l)--node[below left,inner sep=2pt]{$\widehat s$}(s);
\draw (s)--node[below right,inner sep=2pt]{$\nu$}(r);
\draw (r)--node[above]{$S'$}(t);
\draw (r.north)--(3.4,.62);
\draw (3.29,.62) rectangle (3.51,1.06) (3.29,.84)--(3.51,.84);
\node at (3.85,.85) {$A$};
\end{tikzpicture}
\caption{The first loge after IP duality on $\USpA{2N_c}$. Rectangles denote flavor groups. The singlet $M_0$ is omitted.}
\label{fig:Afirstip}
\end{figure}
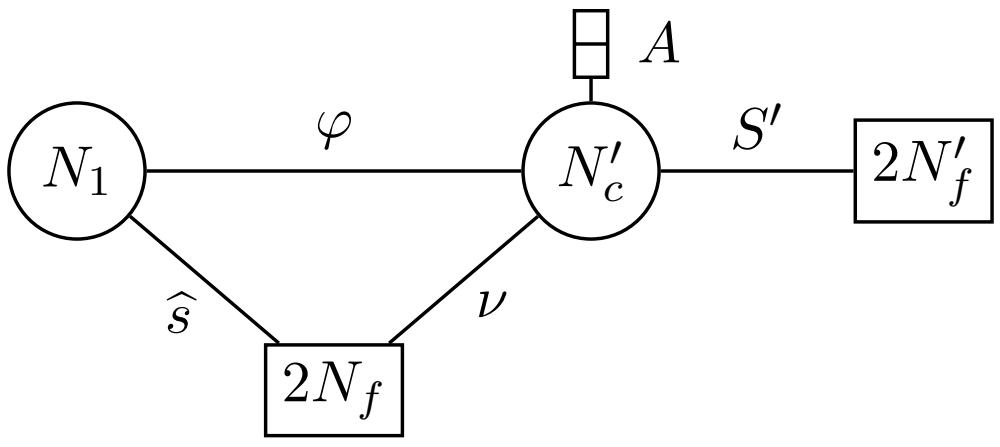
The cubic coupling of $A$ to $\varphi$ becomes a linear term in the IKS meson of $\varphi^\tau\varphi$ dressed by one power of $A$. Denoting the full magnetic tensor by $\YfA$ and the quarks dual to $\varphi$ by $\widehat\varphi$, the meson equations give
\begin{equation}\label{eq:Amom}
 \widehat\varphi^\tau\YfA^a\widehat\varphi
 =\epsilon\,\delta_{a,k-2}\idA_{2N_1},\qquad
 0\leq a\leq k-1 .
\end{equation}
Here $\epsilon\ne0$ is fixed by the cubic coupling. The symplectic analogue of the vacuum in~\cite{Fang:2026ddf} has $k-1$ blocks of size $2N_1$, labelled by $0\le i,j<k-1$,
\begin{equation}\label{eq:Avev}
\begin{aligned}
 J_2&=\operatorname{diag}\big((\delta_{i+j,k-2}J_1)_{ij},\widetilde J_1\big),\\
 \langle\widehat\varphi\rangle_i&=\gamma\delta_{i0}\idA_{2N_1},
 &\langle\YfA\rangle_{ij}&=\eta\delta_{i,j+1}\idA_{2N_1}.
\end{aligned}
\end{equation}
All other VEVs vanish. The only nonzero contraction in~\eqref{eq:Amom} pairs the first and last blocks, giving $\gamma^2\eta^{k-2}=\epsilon$. The tensor equation holds because $\langle\YfA\rangle^{k-1}=0$.
For $k>2$ the $D$-terms vanish for $|\gamma|^2=2|\eta|^2$ with canonical matrix kinetic terms. For $k=2$ only the quarks acquire a VEV.

The unbroken groups have ranks $N_2-(k-1)N_1=\widetilde N_c$ and $N_1$, the latter embedded diagonally. After integrating out the massive fields the diagonal group has a bifundamental $\chi$ and $2N'_f$ fundamentals $\Theta$ from the mesons $\varphi S'$. Its IP dual has rank
\begin{equation}\label{eq:Adiag}
 \widetilde N'_c=\widetilde N_c+N'_f-N_1-2 .
\end{equation}
The meson $\chi\chi^\tau$ pairs with the remaining antisymmetric tensor and $\Theta^TJ_1\Theta$ gives $M'_k$. The equation for $\chi\chi^\tau$, when substituted into the polynomial superpotential, generates the coupling $M_0\widehat M_k$. The remaining terms in~\eqref{eq:WAkMagnetic} follow from the IKS mesons and the field redefinitions discussed in appendix~\ref{app:Bshifts}.

In the second loge a Seiberg duality on $\SUA{M_c}$ makes the bifundamental $\Phi$ in~\eqref{eq:ThreeNodeAkCompositePhi} elementary. The dual group is $\SUA{M_1}$ with $M_1\equiv M_f+2N_c-M_c$. With the notation of Figure~\ref{fig:Aseiberg}, the other mesons are $\mathcal U\equiv X^T\widetilde Q^T$, $\mathcal U'\equiv\widetilde X^TQ$ and $\mathcal M_0\equiv\widetilde Q Q$. We obtain
\begin{equation}\label{eq:AseibergW}
 W_1=\TrA(\Phi\Phi^\tau)^{k+1}
  +\Phi x\widetilde x+\mathcal U x\widetilde p+
  \mathcal U'p\widetilde x+\mathcal M_0p\widetilde p .
\end{equation}
\begin{figure}[H]
\centering
\begin{tikzpicture}[x=1cm,y=1cm,line width=.65pt,>=stealth,every node/.style={font=\small},
g/.style={draw,circle,fill=white,minimum size=9mm,inner sep=0pt},u/.style={g,fill=black!18},fl/.style={draw,rectangle,minimum height=6mm,inner sep=3pt}]
\node[g] (l) at (-3,0) {$N_c$};
\node[g] (r) at (3,0) {$N'_c$};
\node[u] (c) at (0,-1.3) {$M_1$};
\draw (l)--node[above]{$\Phi$}(r);
\draw[->] (c)--node[above,inner sep=2pt]{$x$}(l);
\draw[->] (r)--node[above,inner sep=2pt]{$\widetilde x$}(c);
\node[fl] (s) at (-3,-1.8) {$\begin{matrix}2N_f\ (S)\\M'_f\ (\mathcal U)\end{matrix}$};
\node[fl] (t) at (3,-1.8) {$\begin{matrix}2N'_f\ (S')\\M_f\ (\mathcal U')\end{matrix}$};
\draw (l)--(s); \draw (r)--(t);
\node[fl] (p) at (-1,-2.85) {$M_f$};
\node[fl] (pt) at (1,-2.85) {$M'_f$};
\draw[->] (c)--node[left]{$p$}(p);
\draw[->] (pt)--node[right]{$\widetilde p$}(c);
\end{tikzpicture}
\caption{The second loge after Seiberg duality on $\SUA{M_c}$, with $M_1=M_f+2N_c-M_c$. The singlet $\mathcal M_0$ is omitted.}
\label{fig:Aseiberg}
\end{figure}
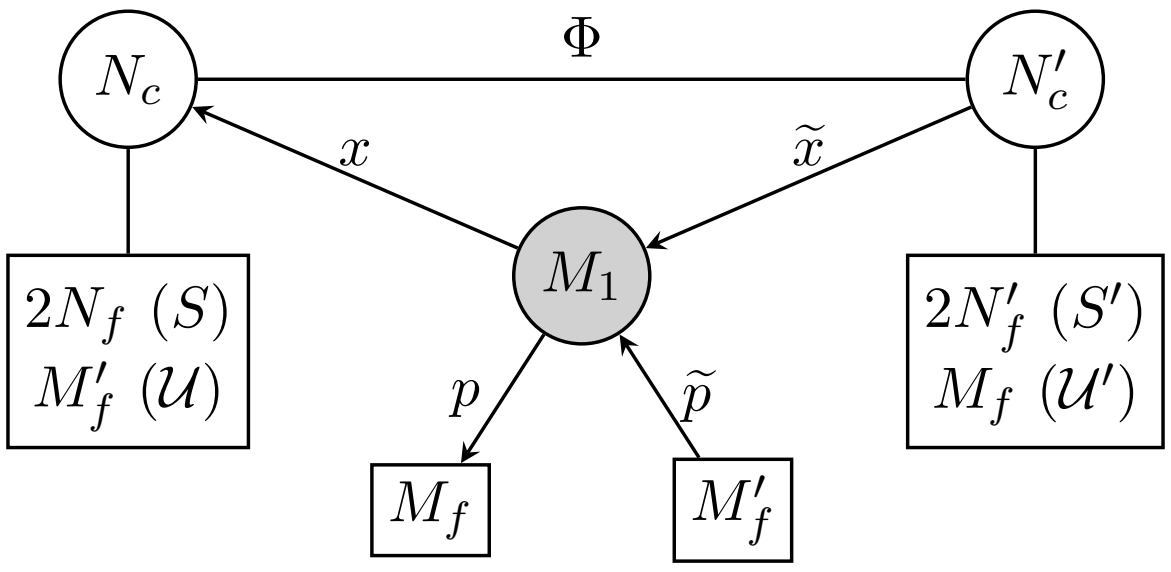
The duals of $X,Q$ are $x,p$ and those of $\widetilde X,\widetilde Q$ are $\widetilde x,\widetilde p$, respectively. The IP mesons $\Phi^\tau x$ and $x^TJ_1\mathcal U$ pair with $\widetilde x$ and $\widetilde p$, respectively. The IP meson $x^TJ_1x$ is an antisymmetric tensor of $\SUA{M_1}$ and couples to $\xi^TJ_1\xi$, where $\xi$ is the quark dual to $x$. After the Higgsing, $\xi^TJ_1\xi$ is a meson of the IP duality on the diagonal group. The two tensors are then massive and the last Seiberg duality acts on a unitary node with fundamental matter only. The right node now has the antisymmetric tensor $A$ and the fundamentals $\varphi,\Phi^\tau(\mathcal U,S),\mathcal U',S'$. The same cubic coupling gives~\eqref{eq:Amom}, leaving the unitary group unbroken. The sequence is
\begin{equation}\label{eq:Asecondsequence}
\begin{aligned}
 &(N_c,M_c,N'_c)
 \xrightarrow{\mathrm{Seiberg}\ (M_c)} (N_c,M_1,N'_c)
 \xrightarrow{\mathrm{IP}\ (N_c)} (N_1,M_1,N'_c)
 \\
 &\hspace{7mm}\xrightarrow{\mathrm{IKS}\ (N'_c)} (N_1,M_1,N_2)
 \xrightarrow{\text{Higgsing}} (N_{1,\mathrm{diag}},M_1,\widetilde N'_c)
 \\
 &\hspace{7mm}\xrightarrow{\mathrm{IP}\ (N_{1,\mathrm{diag}})}
 (\widetilde N_c,M_1,\widetilde N'_c)
 \xrightarrow{\mathrm{Seiberg}\ (M_1)}
 (\widetilde N_c,\widetilde M_c,\widetilde N'_c).
\end{aligned}
\end{equation}
Here the middle entry denotes the unitary group and
\begin{equation}\label{eq:AsecondN}
\begin{aligned}
 2N_1&=M_1+M_f+2N_f-4,\\
 N_2&=k\left(N_1+\frac{M_f+M'_f}{2}+N_f+N'_f-2\right)-N'_c ,\\
 N_3&\equiv N_2-(k-1)N_1=\widetilde N'_c .
\end{aligned}
\end{equation}
The last Seiberg duality gives the ranks~\eqref{eq:ThreeNodeAkMagneticRanks} and the superpotential~\eqref{eq:ThreeNodeAkWmagnetic}. We derive the coupling of $\mathcal M_0$ to $\widehat L_k$ in appendix~\ref{app:Bsecond}. We assume positive intermediate ranks and take the unitary groups in the Seiberg duality regime.

\subsection{The third loge and the mezzanine}\label{sec:AthirdHiggs}

Confining one or both symplectic groups of the second loge gives the third loge or the mezzanine, respectively~\cite{Intriligator:1995ax}. We explain how to remove the Pfaffians generated by confinement~\cite{Intriligator:1995ne,Csaki:1996sm,Csaki:1996zb} using extra flavors and mass deformations~\cite{Seiberg:1994bz}.

For the third loge we keep $M_c,N_c,N_f$ fixed and choose
\begin{equation}\label{eq:AthirdUV}
\begin{aligned}
 M_{f,\mathrm{UV}}&=M_f+\ell,& M'_{f,\mathrm{UV}}&=0,\\
 2N'_{f,\mathrm{UV}}&=M'_f+\ell,&
 2N'_{c,\mathrm{UV}}&=M_c+M'_f+\ell-4 .
\end{aligned}
\end{equation}
For the mezzanine we take
\begin{equation}\label{eq:AmezzUV}
\begin{aligned}
 M_{f,\mathrm{UV}}=M'_{f,\mathrm{UV}}&=\ell,\qquad
 2N_{f,\mathrm{UV}}=2N'_{f,\mathrm{UV}}=F+\ell,\\
 2N_{c,\mathrm{UV}}=2N'_{c,\mathrm{UV}}&=M_c+F+\ell-4 .
\end{aligned}
\end{equation}
We choose $\ell>0$ such that the symplectic ranks are integral and the intermediate dualities are defined. A star labels the $\ell$ additional flavors. On the right we add
\begin{equation}\label{eq:Athirddef}
 \delta W_R=\sigma_R N'_0+\sum_{i=1}^{\ell}m_i Q_{*i}^T\widetilde XJ_2 S'_{*i},
 \qquad N'_0=(S')^TJ_2S' .
\end{equation}
For the mezzanine we also add
\begin{equation}\label{eq:Amezzdef}
 \delta W_L=\sigma_L N_0+\sum_{j=1}^{\ell}m'_j\widetilde Q_{*j} XJ_1 S_{*j},
 \qquad N_0=S^TJ_1 S .
\end{equation}
All masses are nonzero. Confining the right group first gives $C\equiv\widetilde XJ_2S'$ and
\begin{equation}\label{eq:Athirdel}
 W\supset\kappa\,\PfA\begin{pmatrix}-\widetilde T&C\\-C^T&N'_0\end{pmatrix}
 +\sigma_R N'_0+\sum_i m_i Q_{*i}^TC_{*i}.
\end{equation}
The equations for $\sigma_R,Q_{*i}$ set $N'_0=C_{*i}=0$. The Pfaffian has $\ell$ vanishing rows and the surviving columns of $C$ give $\widetilde Q^T$. On the left the same argument applies to $T$, $XJ_1S$ and $N_0$. This gives the electric superpotentials in~\eqref{eq:SUUSpElectricW} and~\eqref{eq:AkMezzanineW}.

We can instead dualize the unitary node first. In~\eqref{eq:AseibergW} the equations for $\mathcal U'_*$ and $\mathcal U_*$ give, up to normalization,
\begin{equation}\label{eq:Aearly}
 S'_*=\widetilde x p_*^T,\qquad S_*=x\widetilde p_* ,
\end{equation}
where the second equation applies only to the mezzanine. The massive pairs can thus be integrated out before the symplectic dualities. Table~\ref{tab:Iranks} gives the ranks in~\eqref{eq:Asecondsequence} with the reduced flavor content.
\begin{table}[H]
\centering
\renewcommand{\arraystretch}{1.35}
\begin{tabular}{ccc}
\toprule
 & Third loge & Mezzanine\\
\midrule
$M_1$ & $M'_f+\ell-4$ & $F+2\ell-4$\\
$2N_1$ & $M_1+M_f+\ell+2N_f-4$ & $M_1+F-4$\\
$N_2$ & $k(N_1+L/2)-N'_{c,\mathrm{UV}}$ & $k(N_1+F-2)-N'_{c,\mathrm{UV}}$\\
$2N_3$ & $\widetilde M_c+\ell-4$ & $\widetilde M_c+\ell-4$\\
$2N_4$ & $2\widetilde N_c$ & $\widetilde M_c+\ell-4$\\
\bottomrule
\end{tabular}
\caption{Ranks when the masses are imposed as in~\eqref{eq:Aearly}. Here $N_4$ is the rank after dualizing the diagonal group, $L=M_f+M'_f+2N_f-4$ in the third loge, and $N_3=N_2-(k-1)N_1$ in both columns. The tilded ranks are those of~\eqref{eq:SUUSpRanks} and~\eqref{eq:AkMezzanineRank}.}
\label{tab:Iranks}
\end{table}
The flippers with no extra indices pair with $N'_0$ and, for the mezzanine, $N_0$. Those with one extra index pair with mixed mesons of the last Seiberg duality. For the components with two extra indices, let $\xi$ be dual to $x$ under the first IP duality. The relation $\widetilde x\propto\varphi^\tau\xi$ makes the right deformation linear in the undressed IKS meson of $\varphi^\tau\varphi$. It shifts only the last moment in~\eqref{eq:Amom}. In~\eqref{eq:Afluc} this amounts to adding $\idA_{k-1}\otimes D$ to $H$, with $D\propto\xi p_*^T\sigma_R^{**}p_*\xi^TJ_1$. The $k-1$ possible positions of $D$ give the required moment. In~\eqref{eq:Apoly} they give a coupling of $\sigma_R^{**}$ to the bilinear of $(\chi\xi)p_*^T$. The remaining polynomial is proportional to $\TrA D^{k+1}$, by the degree argument of appendix~\ref{app:Btracepart}.

The equation for $x^TJ_1x$ sets $\xi^TJ_1\xi$ to zero in the third loge and to $-\widetilde p_*\sigma_L^{**}\widetilde p_*^T$ in the mezzanine. In the latter case the left flipper couples to the bilinear of $\widehat\xi\widetilde p_*$, where $\widehat\xi$ is dual to $\xi$ under the diagonal IP duality. The term containing both flippers is proportional to $\TrA[(\sigma_R^{**}P\sigma_L^{**}P^T)^{k+1}]$ with $P\equiv p_*\widetilde p_*$. The last Seiberg duality makes $P$ elementary. The equation for the first Seiberg meson $(\mathcal M_0)_{**}$ sets $P=0$.

Each remaining symplectic group to be confined has $\widetilde M_c+\ell$ fundamentals. Denoting the tensor by $B$, the mixed mesons by $C$ and the bilinears of the extra fundamentals by $G$, we obtain on either side
\begin{equation}\label{eq:Amagpf}
 W\supset\kappa\,\PfA\begin{pmatrix} B&C\\-C^T&G\end{pmatrix}
 +\sigma^{**}G+q_{\rm extra} C .
\end{equation}
The flippers and the extra dual quarks impose $G=C=0$. The Pfaffian vanishes and its derivatives determine the massive partners. The surviving mesons are identified as follows, with $0\le j\le k$ and $0\le r<k$,
\begin{center}
$\begin{array}{c|cccccc}
 \text{Second loge}&R'_j&L_j&N'_{r+1}&P_j&N_j&R_r\\ \hline
 \text{Third loge}&\mathcal M_j&-\widetilde R_j&\widetilde P_r&P_j&N_j&R_r
\end{array}$

\medskip
$\begin{array}{c|ccc}
\text{Second loge}&L_j&N_{r+1}&N'_{r+1}\\ \hline
\text{Mezzanine}&-\mathcal M_j&-P_r&\widetilde P_r
\end{array}$
\end{center}
The signs follow from the symplectic transpose in~\eqref{eq:PhiTau}. With the conventions of section~\ref{sec:AkReview} we recover~\eqref{eq:SUUSpMagneticW} and~\eqref{eq:AkMezzanineW} up to singlet normalizations. No unitary group confines in this sequence.
\endgroup
\section{Superconformal index identities}\label{sec:AkIndices}
\begingroup
\setlength{\intextsep}{8pt}
\setlength{\abovecaptionskip}{4pt}
\setlength{\belowcaptionskip}{2pt}
\newcommand{\spI}[1]{\mathrm{USp}(#1)}
\newcommand{\suI}[1]{\mathrm{SU}(#1)}
\newcommand{\gI}{\Gamma_e}
\newcommand{\txI}{z_{\widetilde X}}
\newcommand{\tyI}{z_{\widetilde Y}}
\newcommand{\dtxI}{z_{\widetilde x}}
\newcommand{\tphiI}{z_\varphi}
We derive the integral identities of section~\ref{sec:AkReview} following the sequences of dualities in section~\ref{sec:AkHiggs}. We use the IP and Seiberg integral transformations~\cite{Rains:2005lkc,Spiridonov:2009za} and the IKS identity~\eqref{eq:AkIKSIndex}, assuming its validity for the ranks involved. Related symplectic integral identities were studied in~\cite{Spiridonov:2008zr}.

We will repeatedly use the reflection formula and the residue of the elliptic gamma function~\cite{Ruijsenaars:1997aqs,Spiridonov:2008essays},
\begin{equation}\label{eq:Ireflection}
 \gI(t)\gI(pq/t)=1,\qquad
 \lim_{t\to1}(1-t)\gI(t)=\frac{1}{(p;p)_\infty(q;q)_\infty}.
\end{equation}
The Higgsing of section~\ref{sec:AkFirstHiggs} corresponds to a specialization of the fugacities at which poles approaching the integration contour from opposite sides coincide. The residues fix the gauge fugacities of the Higgsed colors, while the remaining integral gives the index of the unbroken gauge group. Similar prescriptions have been discussed in~\cite{Amariti:2023wts,Bajeot:2023gyl,Gaiotto:2012xa,Hwang:2021ulb,Comi:2022aqo,Amariti:2024sde}. Pole pinching can also occur in theories with chiral symmetry breaking~\cite{Spiridonov:2014cxa}.

We perform each transformation at fixed holonomies of the other gauge groups and extend the identities by meromorphic continuation on the balancing conditions.

\subsection{The first loge and the Higgsing residue}\label{sec:Ifirst}

Applying IP duality to the first gauge group gives the quiver of Figure~\ref{fig:Afirstip}, with
\begin{equation}\label{eq:Ifirstip}
 z_A=\alpha,\qquad \tphiI=\frac{\sqrt{pq}}{\alpha^{1/2}}=\alpha^{k/2},
 \qquad z_{\nu_a}=\alpha^{1/2}u_a,\qquad
 z_{\widehat s^{\,a}}=\frac{\sqrt{pq}}{u_a}.
\end{equation}
Denoting the holonomies of $\spI{2N_1}$ by $w_i$, the fundamental fugacities of the second gauge group are $\tphiI w_i^{\pm1}$ and
\begin{equation}\label{eq:Ibal}
 (t_c)=(\alpha^{1/2}u_a,v_{a'}).
\end{equation}
The balancing conditions~\eqref{eq:AkBalancing} imply $\alpha^{2N'_c-2}\tphiI^{2N_1}\prod_c t_c=(pq)^{N_1+N_f+N'_f-2}$, as required by~\eqref{eq:AkIKSBC}.

The cubic interaction in~\eqref{eq:AfirstW} fixes $\alpha\tphiI^2=pq$. Consequently, applying~\eqref{eq:AkIKSIndex} produces a vanishing meson factor $\gI(pq)$ for each pair $\tphiI w_i^{\pm1}$. We evaluate its product with the singular magnetic integral.

We first consider one pair of fugacities $x,y$ and keep the others generic, varying one of them to preserve balancing. We apply~\eqref{eq:AkIKSIndex} before taking $x\to\tphiI/w$, $y\to\tphiI w$. The corresponding magnetic quarks have fugacities $a\equiv\alpha/x$ and $b\equiv\alpha/y$. The poles of $\gI(a/z_0)$ and $\gI(\alpha z_{j-1}/z_j)$ fix
\begin{equation}\label{eq:Ipoles}
 z_j=a\alpha^j,\qquad 0\leq j\leq k-2,\qquad
 bz_{k-2}=\frac{\alpha^k}{xy}\longrightarrow1 .
\end{equation}
Here $z_j$ label the integration variables involved in this residue. The pole of $\gI(bz_{k-2})$ approaches the contour from the opposite side. Its singular factor cancels the meson zero by the reflection formula~\eqref{eq:Ireflection},
\begin{equation}\label{eq:Ipair}
 \gI(\alpha xy)\gI\left(\frac{\alpha^k}{xy}\right)=1 .
\end{equation}
A pinch involving the same two quarks and $d$ tensor insertions requires $ab\alpha^dp^m q^n=1$ for nonnegative integers $d,m,n$. At $xy=\alpha^k$, generic $p,q$ require $m=n$ and $d=k-2-(k+1)m$. Thus only $d=k-2$ and $m=n=0$ contribute. The other choices of fixed colors are related by Weyl transformations.

For each remaining holonomy $z$, the vector multiplet and antisymmetric tensor contributions involving the fixed colors give
\begin{equation}\label{eq:Itelescope}
 \gI(az^{\pm1})\gI(bz^{\pm1})
 \prod_{j=0}^{k-2}\frac{\gI(\alpha z_j^{\pm1}z^{\pm1})}{\gI(z_j^{\pm1}z^{\pm1})}
 =\gI(xz^{\pm1})\gI(yz^{\pm1}),
\end{equation}
where the product telescopes using $z_{j+1}=\alpha z_j$. Similarly, for each fundamental of fugacity $t_c$,
\begin{equation}\label{eq:Imixed}
 \prod_{j=0}^{k-2}\gI\left(\frac{\alpha}{t_c}z_j^{\pm1}\right)
 =\prod_{j=1}^{k-1}
 \frac{1}{\gI(\alpha^jxt_c)\gI(\alpha^jyt_c)} .
\end{equation}
Thus only the mixed mesons with $j=0$ survive.

Each residue cancels one factor of $(p;p)_\infty(q;q)_\infty$ in~\eqref{eq:Imeasure}, while the $2^{k-1}N_2!/(N_2-k+1)!$ Weyl images give the measure of the unbroken group. The factors depending on $a^{\pm2}$ cancel against the long roots and the quark contributions by the identity $\prod_{i=0}^{j-1}\gI(\alpha z_i z_j)/\gI(z_i z_j)=\gI(z_j^2)/\gI(a z_j)$ and its analogue for the inverse weights. The remaining factors from the fixed colors are
\begin{equation}\label{eq:Ineutral}
 \prod_{d=1}^{k-1}\gI(\alpha^d)\prod_{d=1}^{k-2}\gI(\alpha^{-d}).
\end{equation}
These factors and the remaining meson factors $\gI(\alpha^k)\prod_{j=2}^{k-1}\gI(\alpha^{k+j})$ cancel by the reflection formula~\eqref{eq:Ireflection}.

Repeating the calculation for all $N_1$ pairs gives $N_3=N_2-(k-1)N_1$. The contributions involving two different holonomies $w_i,w_j$ cancel, leaving the original measure of $\spI{2N_1}$. We give the details of these cancellations and of~\eqref{eq:Ineutral} in appendix~\ref{app:AkResidue}.

For arbitrary remaining fugacities $\mathbf t=(t_c)$ satisfying~\eqref{eq:AkIKSBC} together with the $N_1$ pairs, we obtain
\begin{equation}\label{eq:Ires}
\begin{aligned}
 &I_{\spI{2N'_c}}\big(\alpha;\mathbf t,\tphiI w_i^{\pm1}\big)\\
 &\quad=\prod_{j=0}^{k-1}\prod_{c<d}\gI(\alpha^jt_ct_d)
 \prod_{i=1}^{N_1}\prod_c\gI(\tphiI t_c w_i^{\pm1})\,
 I_{\spI{2N_3}}\big(\alpha;\alpha/\mathbf t,\tphiI w_i^{\pm1}\big).
\end{aligned}
\end{equation}
For the first loge $N_3=\widetilde N_c$. Inserting~\eqref{eq:Ibal} in~\eqref{eq:Ires}, the factors with fugacities $\tphiI\alpha^{1/2}u_a=\sqrt{pq}\,u_a$ cancel the contributions of $\widehat s^{\,a}$. The remaining fundamentals of the diagonal group have fugacities $\tphiI v_{a'}$ besides the bifundamental.

The last IP transformation gives the magnetic bifundamental and quarks of fugacities $\alpha^{1/2}$ and $\alpha^{1/2}/v_{a'}$. The mixed mesons of fugacities $\alpha^kv_{a'}$ cancel the quarks of fugacities $\alpha/v_{a'}$. The two antisymmetric tensors cancel because $\alpha^{k+1}=pq$, including their zero weights. The first and last IP transformations supply $M_0$ and $M'_k$, respectively. Together with the first product in~\eqref{eq:Ires} they reproduce the mesons of Table~\ref{tab:FirstLogeMesons}, which gives~\eqref{eq:AkIndexIdentity}.

\subsection{The second loge}\label{sec:Isecond}

Following~\eqref{eq:Asecondsequence}, we first apply Seiberg duality to the unitary node. The balancing conditions~\eqref{eq:ThreeNodeAkIndexBalancing} fix the fugacities of the dual quarks in Figure~\ref{fig:Aseiberg} to be
\begin{equation}\label{eq:ISeiberg}
\begin{aligned}
 z_x^{M_1}&=z_X^{M_c-M_f}\prod_i c_i,&
 \dtxI^{M_1}&=\txI^{M_c-M'_f}\prod_t d_t,\\
 z_x\dtxI&=\frac{pq}{\alpha^{1/2}},&
 z_{p_i}&=\frac{z_Xz_x}{c_i},\qquad
 z_{\widetilde p_t}=\frac{\txI\dtxI}{d_t}.
\end{aligned}
\end{equation}
The mesons $\Phi,\mathcal U_t,\mathcal U'_i$ have fugacities $\alpha^{1/2},z_Xd_t,\txI c_i$, respectively. After the first IP transformation the massive pairs cancel by the reflection formula~\eqref{eq:Ireflection}. We can then apply~\eqref{eq:Ires} with
\begin{equation}\label{eq:Ilist}
 (t_c)=\big(\alpha^{1/2}z_Xd_t,\ \alpha^{1/2}u_a,\
                  \txI c_i,\ v_{a'}\big).
\end{equation}
The balancing condition~\eqref{eq:AkIKSBC} follows from~\eqref{eq:ThreeNodeAkIndexBalancing}, and $N_3=\widetilde N'_c$ by~\eqref{eq:AsecondN}.

The IP transformation of the diagonal group proceeds as in section~\ref{sec:Ifirst}. The additional fundamentals of fugacity $\sqrt{pq}/z_x$ give dual quarks of fugacity $z_x$ and mixed mesons of fugacity $\tphiI\sqrt{pq}/z_x=\dtxI$. Their antisymmetric mesons $\xi^TJ_1\xi$ have fugacity $pq/z_x^2$ and cancel the contribution of $x^TJ_1x$, of fugacity $z_x^2$, by the reflection formula~\eqref{eq:Ireflection}. The flavors of $\suI{M_1}$ before the last Seiberg transformation are therefore
\begin{center}
\begin{tabular}{ccc}
\toprule
 & Fugacity & Multiplicity\\ \midrule
Antifundamentals & $z_x$ & $2\widetilde N_c$\\
 & $z_xu_a$ & $2N_f$\\ \midrule
Fundamentals & $\dtxI$ & $2\widetilde N'_c$\\
 & $\dtxI v_{a'}$ & $2N'_f$\\ \bottomrule
\end{tabular}
\end{center}
The first entry in each set also carries the corresponding symplectic holonomies.

The product of these fugacities is $(z_x\dtxI)^{M_1+\widetilde M_c}\prod_a u_a\prod_{a'}v_{a'}=(pq)^{\widetilde M_c}$. The last Seiberg transformation gives
\begin{equation}\label{eq:Ilastprod}
 z_Y^{\widetilde M_c}=z_x^{M_1}\prod_a u_a,\qquad
 \tyI^{\widetilde M_c}=\dtxI^{M_1}\prod_{a'}v_{a'},
\end{equation}
with $z_Y\tyI=\alpha^{1/2}$, reproducing~\eqref{eq:ThreeNodeAkIndexMagneticFugacities}.

The mesons with fugacities $z_x\dtxI$ times $1,u_a,v_{a'}$ are massive. The remaining meson has fugacity $\alpha^{k+1/2}u_av_{a'}$ and gives $L_k$. Similarly, the factors $\gI(\alpha^{j+1}c_i d_t)$ in~\eqref{eq:Ires}, together with the first Seiberg meson, give the full $\mathcal M_j$ contribution. Collecting the remaining factors as in Table~\ref{tab:SecondLogeMesons} gives~\eqref{eq:ThreeNodeAkIndexIdentity}.

\subsection{The third loge and the mezzanine}\label{sec:Iconf}

We follow section~\ref{sec:AthirdHiggs} and evaluate the index of the second loge in two different orders. Confining the symplectic groups first gives the electric indices of the third loge and the mezzanine. Applying Seiberg duality first allows us to integrate out the massive flavors before using~\eqref{eq:Ires}.

We denote the fugacities of the additional flavors by a star. The mass terms and the balancing condition for confinement of the right symplectic group give
\begin{equation}\label{eq:Iright}
 \txI c_i^* v_i^*=pq,\qquad \txI^{M_c}\prod_t v_t\prod_i v_i^*=pq .
\end{equation}
For the mezzanine we also have
\begin{equation}\label{eq:Ileft}
 z_X d_j^* u_j^*=pq,\qquad z_X^{M_c}\prod_a u_a\prod_j u_j^*=pq .
\end{equation}
In the electric theory the contributions of $N'_0$ and, for the mezzanine, $N_0$ cancel those of their flippers. The remaining mesons give
\begin{equation}\label{eq:Iel}
 z_{\widetilde T}=\txI^2,\qquad d_t=\txI v_t,\qquad z_T=z_X^2,\qquad c_a=z_Xu_a,
\end{equation}
where the last two relations apply only to the mezzanine. Eliminating the products of the additional fugacities from~\eqref{eq:ThreeNodeAkIndexBalancing} using~\eqref{eq:Iright} and~\eqref{eq:Ileft} gives~\eqref{eq:SUUSpBalancing} and~\eqref{eq:AkMezzanineBC}, respectively. Neither Pfaffian imposes an additional balancing condition.

We now start with~\eqref{eq:ISeiberg}. At each symplectic holonomy $w$, the reflection formula~\eqref{eq:Ireflection} gives
\begin{equation}\label{eq:Iearly}
\begin{aligned}
 \gI(\txI c_i^* w^{\pm1})\gI(v_i^* w^{\pm1})&=1,\\
 \gI(z_X d_j^* w^{\pm1})\gI(u_j^* w^{\pm1})&=1 .
\end{aligned}
\end{equation}
These are precisely the masses in~\eqref{eq:Aearly}. The lists entering~\eqref{eq:Ires} reduce to
\begin{equation}\label{eq:Ilists}
(t_c)=\begin{cases}
(\alpha^{1/2}u_a,\txI c_i,v_t)&\text{third loge},\\
(\alpha^{1/2}u_a,v_t)&\text{mezzanine}.
\end{cases}
\end{equation}
The ranks are given in Table~\ref{tab:Iranks}. The additional quarks $p_i$ and, for the mezzanine, $\widetilde p_j$ are still present at the last Seiberg transformation. Their mesons have fugacities
\begin{equation}\label{eq:Iextra}
\begin{aligned}
 z_{p_i}\dtxI&=v_i^*,& z_{p_i}\dtxI v_t&=v_i^*v_t,\\
 z_xz_{\widetilde p_j}&=u_j^*,& z_xu_az_{\widetilde p_j}&=u_au_j^*,\\
 z_{p_i}z_{\widetilde p_j}&=\frac{pq}{c_i^*d_j^*}.
\end{aligned}
\end{equation}
The first column in the first two lines gives the additional symplectic fundamentals, while the second cancels the flippers with one additional flavor index. The last line cancels the corresponding components of $\mathcal M_0$.

Including these quarks in~\eqref{eq:Ilastprod} gives
\begin{equation}\label{eq:IYextra}
\begin{aligned}
 z_Y^{\widetilde M_c}&=\begin{cases}
 z_X^{M_c-M_f}\prod_i c_i\prod_a u_a &\text{third loge},\\
 z_X^{M_c}\prod_a u_a &\text{mezzanine},
 \end{cases}\\
 \tyI^{\widetilde M_c}&=\txI^{M_c}\prod_t v_t .
\end{aligned}
\end{equation}
The right magnetic group thus satisfies $\tyI^{\widetilde M_c}\prod_i v_i^*=pq$ by~\eqref{eq:Iright}. In the mezzanine,~\eqref{eq:Ileft} also gives $z_Y^{\widetilde M_c}\prod_j u_j^*=pq$. These are the balancing conditions for magnetic confinement.

The resulting mesons involving one additional flavor cancel the duals of $p_i,\widetilde p_j$, because
\begin{equation}\label{eq:Ifinalmass}
 \frac{z_Y c_i^*}{z_X}\,\tyI v_i^*=pq,\qquad
 \frac{\tyI d_j^*}{\txI}\,z_Y u_j^*=pq .
\end{equation}
The singlets with two additional flavor indices cancel the corresponding flippers. The flippers with two physical flavor indices have already canceled against the undressed mesons of the symplectic groups.

For the third loge we are left with $z_{\widehat{\widetilde T}}=\tyI^2$ and the magnetic fugacities~\eqref{eq:SUUSpMagneticFugacities}. For the mezzanine we also have $z_{\widehat T}=z_Y^2$. Setting $z_q=z_Xz_Y$, we obtain $z_q^{\widetilde M_c}=z_X^{\widetilde M_c+M_c-F}\prod_a c_a=z_T^{k(F-2)}\prod_a c_a$, in agreement with~\eqref{eq:AkMezzanineMagneticFugacities}. The meson identifications of section~\ref{sec:AthirdHiggs} reproduce the singlet contributions in~\eqref{eq:SUUSpIndex} and~\eqref{eq:AkMezzanineIndex}, completing the derivation.
\endgroup
\section{Tensor deconfinement}\label{sec:AkDeconf}
\begingroup
\newcommand{\USpD}[1]{\mathrm{USp}(#1)}
\newcommand{\TrD}{\operatorname{Tr}}
\newcommand{\idD}{\mathbf 1}
\setlength{\intextsep}{8pt}
\setlength{\abovecaptionskip}{4pt}
\setlength{\belowcaptionskip}{2pt}

The first loge duality admits a second derivation based on the confining duality of~\cite{Benvenuti:2024glr}. Starting from Figure~\ref{fig:Afirstip}, we deconfine the antisymmetric tensor $A$ and apply IP duality to the resulting quiver. In this way we obtain the first magnetic gauge group and the singlets of Table~\ref{tab:FirstLogeMesons}. A second confining quiver allows us to recover the other magnetic gauge group by IKS duality and Higgsing.

We discuss the construction for $k\geq3$. The cubic superpotential requires only IP dualities and the confining duality of~\cite{Benvenuti:2024glr}, as we show in appendix~\ref{app:AkCubic}.

\subsection{The two confining quivers}\label{sec:Dconfine}

Consider the BCPS quiver $C_k[\USpD{2N}]$ of~\cite{Benvenuti:2024glr}, reviewed in appendix~\ref{app:BCPS}. We take $N>k$ and write $N=kq+\ell$ with $0\leq\ell<k$. The first $k-1$ nodes are gauge groups $\USpD{2L_j}$ and the last one is the flavor group, where
\begin{equation}\label{eq:Dtail}
 L_j\equiv jq+\max(0,j-k+\ell),\qquad L_0=0,\quad L_k=N.
\end{equation}
Each gauge node has an antisymmetric tensor $a_j$, including its trace, and two fundamentals $l_j,r_j$. The bifundamental $b_j$ is a $2L_j\times 2L_{j+1}$ matrix. We use~\eqref{eq:PhiTau} for its transpose, denoting by $J_j$ the symplectic form at node $j$.

We remove $X$ from the quiver in Figure~\ref{fig:BCtail} and denote the resulting theory by $C_k^F$. The superpotential is
\begin{equation}\label{eq:DtailW}
\begin{aligned}
 W_{\rm tail}={}&\TrD(a_1b_1b_1^\tau)
 +\sum_{j=2}^{k-1}\TrD\!\left[a_j(b_{j-1}^\tau b_{j-1}-b_jb_j^\tau)\right]\\
 &+\sum_{j=1}^{k-1}r_j^TJ_jb_jl_{j+1}
 +l_1^TJ_1b_1\cdots b_{k-2}
 \begin{cases}
 r_{k-1},&\ell\ne0,\\
 (a_{k-1}+\sigma\idD)r_{k-1},&\ell=0 .
 \end{cases}
\end{aligned}
\end{equation}
Here $\sigma$ is a singlet and an empty product is the identity. In the notation of~\eqref{eq:AkDelta}, $R(b_j)=\Delta$ and $R(a_j)=2-2\Delta$.

We gauge $\USpD{2N}$ for $N=N'_c$ and identify the unflipped meson with $S'_1$. The BCPS map is
\begin{equation}\label{eq:Dmap}
 \widehat A\ \longleftrightarrow\ b_{k-1}^\tau b_{k-1},\qquad
 S'_1\ \longleftrightarrow\
 \begin{cases}
 b_{k-1}^\tau\cdots b_{k-\ell+1}^\tau l_{k-\ell+1},&\ell\ne0,\\
 b_{k-1}^\tau\cdots b_1^\tau l_1,&\ell=0.
 \end{cases}
\end{equation}
The tensor $\widehat A$ is traceless. We flip the BCPS singlets $\beta_j$ as discussed in appendix~\ref{app:BCtraces}. The confined superpotential is
\begin{equation}\label{eq:Dconf}
 W_{\rm conf}=g\TrD\widehat A^{k+1}+W_{\rm multi}
 +\sum_{j=2}^{\min(\ell,k-\ell)}\beta_j(\TrD\widehat A^j+\tau_j).
\end{equation}
We integrate out the pairs $(\beta_j,\tau_j)$ whenever they occur. The term $W_{\rm multi}$ denotes products of traces of total degree $k+1$. As in~\cite{Benvenuti:2024glr}, we allow for the corresponding marginal deformations~\cite{Leigh:1995ep,Green:2010da}.

The IP meson in~\eqref{eq:AfirstW} also contains $t\equiv\TrD A/(2N'_c)$. Writing $A=\widehat A+t\idD$ and normalizing the single trace in~\eqref{eq:Dconf} to one, we have to add
\begin{equation}\label{eq:Dtrace}
 \sum_{j=1}^{k-1}\binom{k+1}{j}t^j\TrD\widehat A^{k+1-j}
 +2N'_ct^{k+1}+t\TrD(\varphi^\tau\varphi).
\end{equation}
We specify these deformations in the confined theory. A shift of the meson $b_{k-1}^\tau b_{k-1}$ by a multiple of $t\idD$ also modifies its coupling to $\varphi^\tau\varphi$.

\paragraph{The first $k$ IP dualities.}
We collect the remaining fundamentals of the second gauge group in $P_I\equiv(\nu_a,S'_\alpha)$, with $2\leq\alpha\leq2N'_f$. We dualize the nodes of ranks $L_k=N'_c,L_{k-1},\ldots,L_1$. At each step the meson of the bifundamental pairs with the next $a_j$. The meson containing $l_{j+1}$ pairs with $r_j$ through~\eqref{eq:DtailW}, leaving $l_j$ in place of $l_{j+1}$. The other $2N_f+2N'_f-1$ fundamentals are the mesons obtained by multiplying $P_I$ by the bifundamentals already dualized. Thus each node has $N_f+N'_f$ flavors besides the bifundamentals. Setting $M^{(-1)}\equiv N_1$, we obtain for $0\leq i<k$
\begin{equation}\label{eq:Dforward}
\begin{aligned}
 M^{(i)}&=M^{(i-1)}+L_{k-i-1}-L_{k-i}+N_f+N'_f-2\\
 &=N_1+(i+1)(N_f+N'_f-2)-N'_c+L_{k-i-1}.
\end{aligned}
\end{equation}
In particular, by~\eqref{eq:AkMagRanks} and~\eqref{eq:Afirst},
\begin{equation}\label{eq:Dfirstmag}
 M^{(k-1)}=\widetilde N_c .
\end{equation}

\paragraph{The second confining quiver.}
The last IP duality generates an antisymmetric tensor $T$ and a fundamental $v$ of the group of rank $M^{(k-2)}$. We introduce a symplectic group of rank $M'^{(k-1)}=M^{(k-2)}-1$ with a bifundamental $w$ and two fundamentals $\eta,\zeta$. The mesons $ww^\tau,w\eta$ give $T,v$. A fundamental $\xi$ of the group of rank $M^{(k-2)}$ flips $w\zeta$ and a singlet $\sigma_a$ flips $\zeta^TJ_{M'^{(k-1)}}\eta$. Indeed, the group of rank $M'^{(k-1)}$ has $M'^{(k-1)}+2$ flavors and confines by IP duality. The two equations of the flippers set the row of the Pfaffian containing $\zeta$ to zero~\cite{Bajeot:2022kwt,Bajeot:2022lah}.

We now dualize the nodes of ranks $M^{(k-2)},\ldots,M^{(0)}$. Each has three bifundamentals and two fundamentals. The resulting ranks satisfy
\begin{equation}\label{eq:Dsecond}
\begin{aligned}
 M'^{(i)}-M'^{(i+1)}&=M^{(i-1)}-M^{(i)}+\widetilde N_c-1,\\
 M'^{(i)}&=(k-i)(M^{(k-2)}-1)+\max(\ell-i,0).
\end{aligned}
\end{equation}
These are precisely the ranks~\eqref{eq:Dtail} in reverse order, with $N=M'^{(0)}$. In particular,
\begin{equation}\label{eq:Dcongruence}
 M'^{(0)}=k(M^{(k-2)}-1)+\ell .
\end{equation}
The two confining quivers thus have the same value of $\ell$ and the same set of singlets $\beta_j$. As shown in appendix~\ref{app:BCtraces}, the IP dualities map the two mesons in~\eqref{eq:BCpaths} to the corresponding mesons of the second quiver. A generic linear combination has a nonzero component along $\beta_j$ in both descriptions. We can therefore integrate out the pairs $(\beta_j,\tau_j)$ also in the second quiver.

It remains to show how the superpotential~\eqref{eq:DtailW} is recovered and how the confined tensor couples to the first magnetic gauge group. We discuss these two points explicitly for the quartic potential.

\subsection{The quartic superpotential}\label{sec:Dquartic}

The quartic potential is the first case requiring both deconfinements. The two gauge groups of the first tail have ranks $L_1=q$ and $L_2=2q+\delta_{\ell,2}$, with $N'_c=3q+\ell$. Writing $p\equiv l_1$, the three expressions for $S'_1$ in~\eqref{eq:Dmap} are $b_2^\tau b_1^\tau p,l_3,b_2^\tau l_2$ for $\ell=0,1,2$, respectively.

Figure~\ref{fig:DquarticPath} summarizes the dualities and Table~\ref{tab:DquarticSteps} gives the ranks at each step. Figure~\ref{fig:Dquartic} shows four of the same quivers with the fundamentals involved in the superpotential.
\begin{table}[H]
\centering\small
\renewcommand{\arraystretch}{1.11}
\begin{tabular}{@{}lll@{}}
\toprule
Duality or deformation & Gauge ranks after the step & Figure \\
\midrule
Electric theory & $N_c,N'_c$ & \\
IP on $N_c$ & $N_1,N'_c$ & \ref{fig:Afirstip}\\
BCPS deconfinement of $A$ & $N_1,N'_c,L_2,L_1$ & \ref{fig:Dquartic}(a)\\
\midrule
IP on $N'_c$ & $N_1,M^{(0)},L_2,L_1$ & \\
IP on $L_2$ & $N_1,M^{(0)},M^{(1)},L_1$ & \\
IP on $L_1$ & $N_1,M^{(0)},M^{(1)},\widetilde N_c$ & \ref{fig:Dquartic}(b)\\
\midrule
Deconfinement of $T,v$ &
 $N_1,M^{(0)},M^{(1)},\widetilde N_c,M'^{(2)}$ & \\
IP on $M^{(1)}$ & $N_1,M^{(0)},\widetilde N_c,M'^{(1)},M'^{(2)}$ & \\
IP on $M^{(0)}$ & $N_1,M'^{(0)},\widetilde N_c,M'^{(1)},M'^{(2)}$ & \ref{fig:Dquartic}(c)\\
BCPS confinement of $M'^{(1)},M'^{(2)}$ & $N_1,M'^{(0)},\widetilde N_c$ & \ref{fig:Dquartic}(d)\\
\midrule
IP on $N_1$ & $N_6,M'^{(0)},\widetilde N_c$ & \\
IP on $M'^{(0)}$ & $N_6,N_7,\widetilde N_c$ & \\
IKS on $N_6$ & $N_8,N_7,\widetilde N_c$ & \\
Higgsing & $\widetilde N'_c,N_{7,\mathrm{diag}},\widetilde N_c$ & \\
IP confinement of $N_{7,\mathrm{diag}}$ & $\widetilde N_c,\widetilde N'_c$ & \\
\bottomrule
\end{tabular}
\caption{Dualities for the first loge with $k=3$. The entries list the ranks of all symplectic gauge factors. The rank $M'^{(2)}=M^{(1)}-1$ is that of the group used to deconfine $T,v$. The ranks before the second confinement are calculated in~\eqref{eq:Afirst}, \eqref{eq:Dtail}, \eqref{eq:Dforward} and~\eqref{eq:Dsecond}. The last part follows from~\eqref{eq:Dlast} and~\eqref{eq:Dres}. The subscript $\mathrm{diag}$ denotes the unbroken diagonal group of rank $N_7$, which confines.}
\label{tab:DquarticSteps}
\end{table}

\tikzset{Dflow/.style={x=1cm,y=1cm,line width=.65pt,>=stealth,
 every node/.style={font=\small}},
 Dflowg/.style={draw,circle,fill=white,minimum size=10mm,inner sep=1pt,font=\small},
 Dflowedge/.style={font=\scriptsize,inner sep=1pt,fill=white},
 Dflowmove/.style={->,line width=.95pt},
 Dflowlabel/.style={font=\small,align=center,inner sep=2pt}}
\newcommand{\Dflowtwo}[3]{%
 \node[Dflowg] (g0) at (-1.35,0) {$#2$};
 \node[Dflowg] (g1) at (1.35,0) {$#3$};
 \draw (g0)--node[Dflowedge,above]{$#1$}(g1);}
\newcommand{\Dflowfour}[7]{%
 \node[Dflowg] (g0) at (-2.13,0) {$#4$};
 \node[Dflowg] (g1) at (-.71,0) {$#5$};
 \node[Dflowg] (g2) at (.71,0) {$#6$};
 \node[Dflowg] (g3) at (2.13,0) {$#7$};
 \draw (g0)--node[Dflowedge,above]{$#1$}(g1);
 \draw (g1)--node[Dflowedge,above]{$#2$}(g2);
 \draw (g2)--node[Dflowedge,above]{$#3$}(g3);}
\newcommand{\DflowAS}[2]{%
 \draw (#1.north)--++(0,1.9mm) coordinate (d);
 \draw ([xshift=-1.1mm]d) rectangle ([xshift=1.1mm,yshift=4.2mm]d)
 ([xshift=-1.1mm,yshift=2.1mm]d)--([xshift=1.1mm,yshift=2.1mm]d);
 \node[Dflowedge,right] at ([xshift=1.3mm,yshift=2.1mm]d) {$#2$};}
\newcommand{\DflowASdown}[2]{%
 \draw (#1.south)--++(0,-1.9mm) coordinate (d);
 \draw ([xshift=-1.1mm]d) rectangle ([xshift=1.1mm,yshift=-4.2mm]d)
 ([xshift=-1.1mm,yshift=-2.1mm]d)--([xshift=1.1mm,yshift=-2.1mm]d);
 \node[Dflowedge,right] at ([xshift=1.3mm,yshift=-2.1mm]d) {$#2$};}
\newcommand{\Dflowtriangle}[6]{%
 \node[Dflowg] (g0) at (-2.12,0) {$#4$};
 \node[Dflowg] (g1) at (0,0) {$#5$};
 \node[Dflowg] (g3) at (2.12,0) {$#6$};
 \draw (g0)--node[Dflowedge,above]{$#1$}(g1);
 \draw (g1)--node[Dflowedge,above]{$#2$}(g3);
 \draw (g0.north east) .. controls (-1.55,1.22) and (1.55,1.22) ..
 node[Dflowedge,above]{$#3$}(g3.north west);}
\newcommand{\Dflowfork}[5]{%
 \node[Dflowg] (g0) at (-2.12,0) {$#3$};
 \node[Dflowg] (g1) at (0,0) {$#4$};
 \node[Dflowg] (g3) at (2.12,0) {$#5$};
 \draw (g0)--node[Dflowedge,above]{$#1$}(g1);
 \draw (g0.north east) .. controls (-1.55,1.22) and (1.55,1.22) ..
 node[Dflowedge,above]{$#2$}(g3.north west);}

\begin{figure}[H]
\centering
\begin{tikzpicture}[Dflow]
\begin{scope}[shift={(2.72,0)}]
 \Dflowtwo{\Phi}{N_c}{N'_c}
 \node[font=\small] at (0,.87) {Electric};
\end{scope}
\begin{scope}[shift={(12.00,0)}]
 \Dflowtwo{\varphi}{N_1}{N'_c}
 \DflowAS{g1}{A}
\end{scope}
\draw[Dflowmove] (5.64,0)--node[Dflowlabel,above]{IP on $N_c$}(9.09,0);
\draw[Dflowmove] (12.00,-.66)--node[Dflowlabel,left]{BCPS deconfinement\\of $A$}(12.00,-1.83);
\begin{scope}[shift={(12.00,-2.95)}]
 \Dflowfour{\varphi}{b_2}{b_1}{N_1}{N'_c}{L_2}{L_1}
 \DflowAS{g2}{a_2}\DflowAS{g3}{a_1}
\end{scope}
\begin{scope}[shift={(2.72,-2.95)}]
 \Dflowfour{d}{c}{b_1}{N_1}{M^{(0)}}{L_2}{L_1}
 \DflowAS{g0}{R}\DflowAS{g3}{a_1}
\end{scope}
\draw[Dflowmove] (9.09,-2.95)--node[Dflowlabel,above]{IP on $N'_c$}(5.64,-2.95);
\draw[Dflowmove] (2.72,-3.62)--node[Dflowlabel,right]{IP on $L_2$}(2.72,-4.76);
\begin{scope}[shift={(2.72,-5.90)}]
 \Dflowfour{d}{e}{g}{N_1}{M^{(0)}}{M^{(1)}}{L_1}
 \DflowAS{g0}{R}\DflowAS{g1}{Q}
\end{scope}
\begin{scope}[shift={(12.00,-5.90)}]
 \Dflowfour{d}{e}{b}{N_1}{M^{(0)}}{M^{(1)}}{\widetilde N_c}
 \DflowAS{g0}{R}\DflowAS{g1}{Q}\DflowAS{g2}{T}
\end{scope}
\draw[Dflowmove] (5.64,-5.90)--node[Dflowlabel,above]{IP on $L_1$}(9.09,-5.90);
\draw[Dflowmove] (12.00,-6.57)--node[Dflowlabel,left]{Deconfinement\\of $T,v$}(12.00,-7.71);
\begin{scope}[shift={(12.00,-8.85)}]
 \Dflowfour{d}{e}{b}{N_1}{M^{(0)}}{M^{(1)}}{\widetilde N_c}
 \DflowAS{g0}{R}\DflowAS{g1}{Q}
 \node[Dflowg] (g4) at (.71,-1.36) {$M'^{(2)}$};
 \draw (g2)--node[Dflowedge,right]{$w$}(g4);
\end{scope}
\begin{scope}[shift={(2.72,-8.85)}]
 \Dflowfour{d}{\epsilon}{\beta}{N_1}{M^{(0)}}{M'^{(1)}}{\widetilde N_c}
 \node[Dflowg] (g4) at (.71,-1.36) {$M'^{(2)}$};
 \draw (g2)--node[Dflowedge,right]{$\omega$}(g4);
 \draw (g1.north east) .. controls (-.22,1.02) and (1.65,1.02) ..
 node[Dflowedge,above]{$C$}(g3.north west);
 \DflowAS{g0}{R}\DflowASdown{g3}{\mathcal B}\DflowASdown{g4}{\mathcal H}
\end{scope}
\draw[Dflowmove] (9.09,-8.85)--node[Dflowlabel,above]{IP on $M^{(1)}$}(5.64,-8.85);
\draw[Dflowmove] (2.72,-11.39)--node[Dflowlabel,right]{IP on $M^{(0)}$}(2.72,-12.29);
\begin{scope}[shift={(2.72,-13.80)}]
 \Dflowtriangle{d_5}{c_5}{Cd}{N_1}{M'^{(0)}}{\widetilde N_c}
 \node[Dflowg] (g4) at (0,-1.36) {$M'^{(1)}$};
 \node[Dflowg] (g5) at (1.53,-1.36) {$M'^{(2)}$};
 \draw (g1)--node[Dflowedge,left]{$\epsilon_5$}(g4);
 \draw (g4)--node[Dflowedge,below]{$\omega$}(g5);
 \DflowASdown{g4}{\widetilde{\mathcal E}_5}\DflowASdown{g5}{\mathcal H}
\end{scope}
\begin{scope}[shift={(12.00,-13.80)}]
 \Dflowtriangle{d_5}{c_5}{Cd}{N_1}{M'^{(0)}}{\widetilde N_c}
 \DflowASdown{g1}{\mathcal A}\DflowASdown{g3}{\mathcal B,\mathcal G}
\end{scope}
\draw[Dflowmove] (5.64,-13.80)--node[Dflowlabel,above]{BCPS confinement\\of $M'^{(1)},M'^{(2)}$}(9.09,-13.80);
\end{tikzpicture}
\caption{The sequence of IP dualities and the two deconfinements for $k=3$. We show the bifundamentals and the antisymmetric tensors relevant to the dualities and omit the fundamentals and gauge singlets. The ranks are given in~\eqref{eq:Afirst}, \eqref{eq:Dtail}, \eqref{eq:Dforward} and~\eqref{eq:Dsecond}, with $M'^{(2)}=M^{(1)}-1$. The last quiver is the starting point of Figure~\ref{fig:DquarticEnd}.}
\label{fig:DquarticPath}
\end{figure}
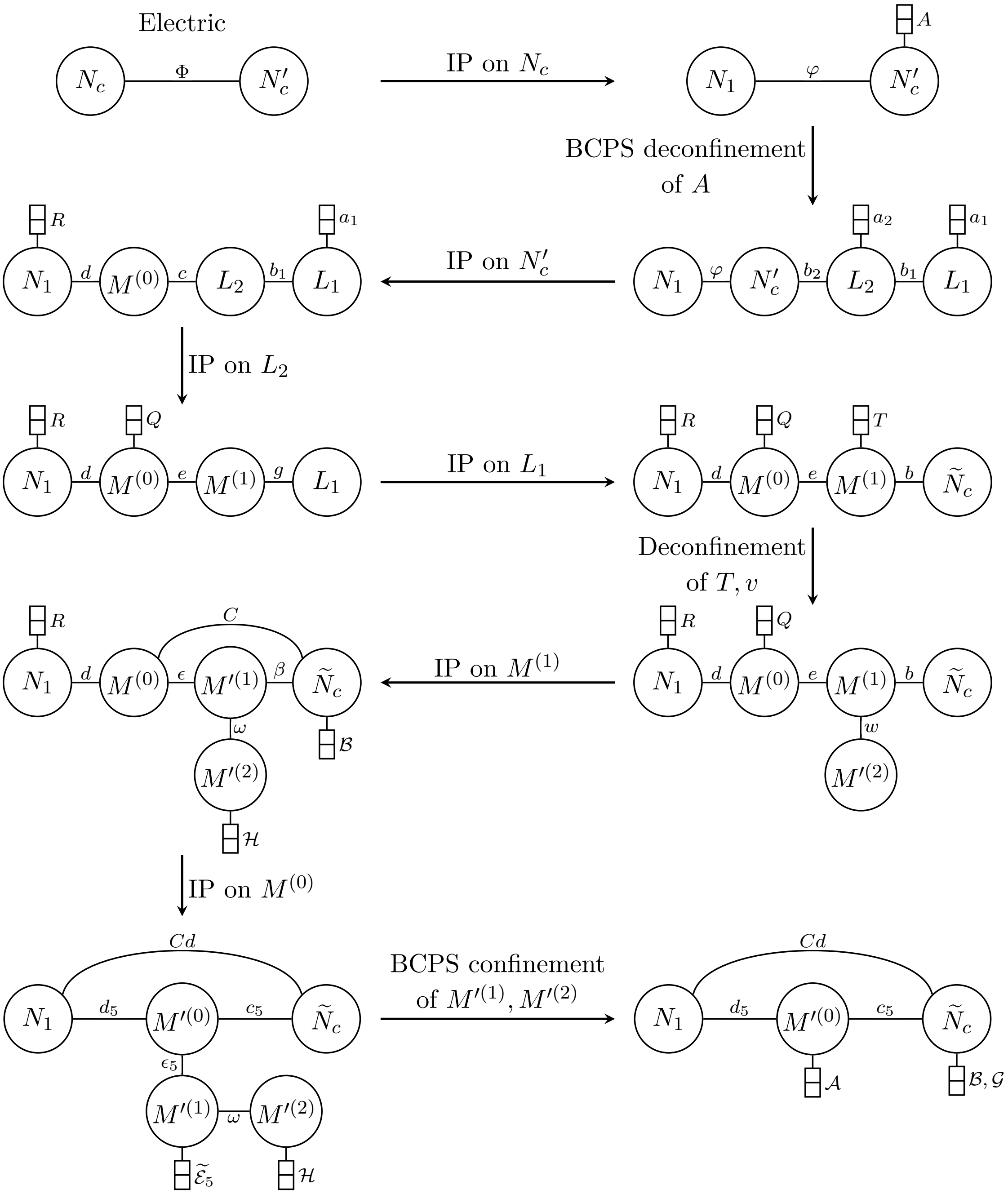
\begin{figure}[H]
\centering
\tikzset{Dg/.style={draw,circle,fill=white,minimum size=9mm,inner sep=0pt,font=\small},
Df/.style={draw,rectangle,inner sep=2pt,minimum height=5mm},
Dq/.style={x=1.83cm,y=1cm,line width=.65pt,every node/.style={font=\small}}}
\newcommand{\Dfour}[7]{%
 \node[Dg] (g0) at (0,0) {$#4$};
 \node[Dg] (g1) at (1,0) {$#5$};
 \node[Dg] (g2) at (2,0) {$#6$};
 \node[Dg] (g3) at (3,0) {$#7$};
 \draw (g0)--node[above]{$#1$}(g1)--node[above]{$#2$}(g2)--node[above]{$#3$}(g3);}
\newcommand{\Dten}[2]{\draw (g#1.north)--++(0,2mm) coordinate (d);
 \draw ([xshift=-1.1mm]d) rectangle ([xshift=1.1mm,yshift=4.4mm]d)
 ([xshift=-1.1mm,yshift=2.2mm]d)--([xshift=1.1mm,yshift=2.2mm]d);
 \node[right] at ([xshift=1.2mm,yshift=2.2mm]d) {$#2$};}
\newcommand{\Dfund}[2]{\node[Df] (f#1) at (#1,-.9) {$#2$};\draw (g#1)--(f#1);}
\begin{tikzpicture}[Dq]
\path[use as bounding box] (-.43,-1.78) rectangle (3.48,1.22);
\Dfour{\varphi}{b_2}{b_1}{N_1}{N'_c}{L_2}{L_1}
\Dten{2}{a_2}\Dten{3}{a_1}
\Dfund{0}{\widehat s}\Dfund{1}{P_I,l_3}\Dfund{2}{l_2,r_2}\Dfund{3}{p,r_1}
\node at (1.5,-1.55) {(a)};
\end{tikzpicture}\hfill
\begin{tikzpicture}[Dq]
\path[use as bounding box] (-.43,-1.78) rectangle (3.48,1.22);
\Dfour{d}{e}{b}{N_1}{M^{(0)}}{M^{(1)}}{\widetilde N_c}
\Dten{0}{R}\Dten{1}{Q}\Dten{2}{T}
\Dfund{0}{\Theta_{l_3},\Theta'_\alpha}\Dfund{1}{U_0,\widehat P^{\,l_3}}\Dfund{2}{v,q^0}\Dfund{3}{\widehat p,s^I}
\node at (1.5,-1.55) {(b)};
\end{tikzpicture}\par\medskip
\begin{tikzpicture}[Dq]
\path[use as bounding box] (-.43,-2.36) rectangle (3.48,1.80);
\node[Dg] (g0) at (0,0) {$N_1$};
\node[Dg] (g1) at (1,0) {$M'^{(0)}$};
\node[Dg] (g3) at (3,0) {$\widetilde N_c$};
\draw (g0)--node[above]{$d_5$}(g1)--node[above]{$c_5$}(g3);
\draw (g0.north) .. controls (0,1.65) and (2.65,1.65) ..node[above]{$Cd$}(g3.north west);
\draw (g3.south)--++(0,-2mm) coordinate (d);
\draw ([xshift=-1.1mm]d) rectangle ([xshift=1.1mm,yshift=-4.4mm]d)
 ([xshift=-1.1mm,yshift=-2.2mm]d)--([xshift=1.1mm,yshift=-2.2mm]d);
\node[left,inner sep=2pt] at ([xshift=-1.1mm,yshift=-2.2mm]d) {$\mathcal B,\mathcal G$};
\node[Dg] (g4) at (1,-1.35) {$M'^{(1)}$};
\node[Dg] (g5) at (2,-1.35) {$M'^{(2)}$};
\draw (g1)--node[left]{$\epsilon_5$}(g4)--node[below]{$\omega$}(g5);
\draw (g4.west)--++(-2mm,0) coordinate (d);
\draw ([xshift=-2.2mm,yshift=-2.2mm]d) rectangle ([yshift=2.2mm]d)
 ([xshift=-2.2mm]d)--(d);
\node[left,inner sep=2pt] at ([xshift=-2.2mm]d) {$\widetilde{\mathcal E}_5$};
\draw (g5.east)--++(2mm,0) coordinate (d);
\draw ([yshift=-2.2mm]d) rectangle ([xshift=2.2mm,yshift=2.2mm]d)
 (d)--([xshift=2.2mm]d);
\node[right,inner sep=2pt] at ([xshift=2.2mm]d) {$\mathcal H$};
\node at (1.5,-2.14) {(c)};
\end{tikzpicture}\hfill
\begin{tikzpicture}[Dq]
\path[use as bounding box] (-.43,-2.36) rectangle (3.48,1.80);
\node[Dg] (g0) at (0,0) {$N_1$};
\node[Dg] (g1) at (1,0) {$M'^{(0)}$};
\node[Dg] (g3) at (3,0) {$\widetilde N_c$};
\draw (g0)--node[above]{$d_5$}(g1)--node[above]{$c_5$}(g3);
\draw (g0.north) .. controls (0,1.65) and (2.65,1.65) ..node[above]{$Cd$}(g3.north west);
\draw (g3.south)--++(0,-2mm) coordinate (d);
\draw ([xshift=-1.1mm]d) rectangle ([xshift=1.1mm,yshift=-4.4mm]d)
 ([xshift=-1.1mm,yshift=-2.2mm]d)--([xshift=1.1mm,yshift=-2.2mm]d);
\node[left,inner sep=2pt] at ([xshift=-1.1mm,yshift=-2.2mm]d) {$\mathcal B,\mathcal G$};
\Dten{1}{\mathcal A}
\Dfund{0}{\Theta'_\alpha,d^\tau L_\xi}
\node[Df] (f1) at (1,-1.2) {$f_5,\ell_5$};\draw (g1)--(f1);
\node at (1.5,-2.14) {(d)};
\end{tikzpicture}
\caption{The quartic theory after deconfining $A$ (a), after the three IP dualities~\eqref{eq:Dforward} (b), and before (c) and after (d) confining the second tail. The two lower groups in (c) confine according to~\eqref{eq:Dconf}. We omit gauge singlets throughout, fundamentals in (c) and those of $\USpD{2\widetilde N_c}$ in (d). The single tensor symbol on the right in (c) and (d) denotes both $\mathcal B$ and $\mathcal G$.}
\label{fig:Dquartic}
\end{figure}
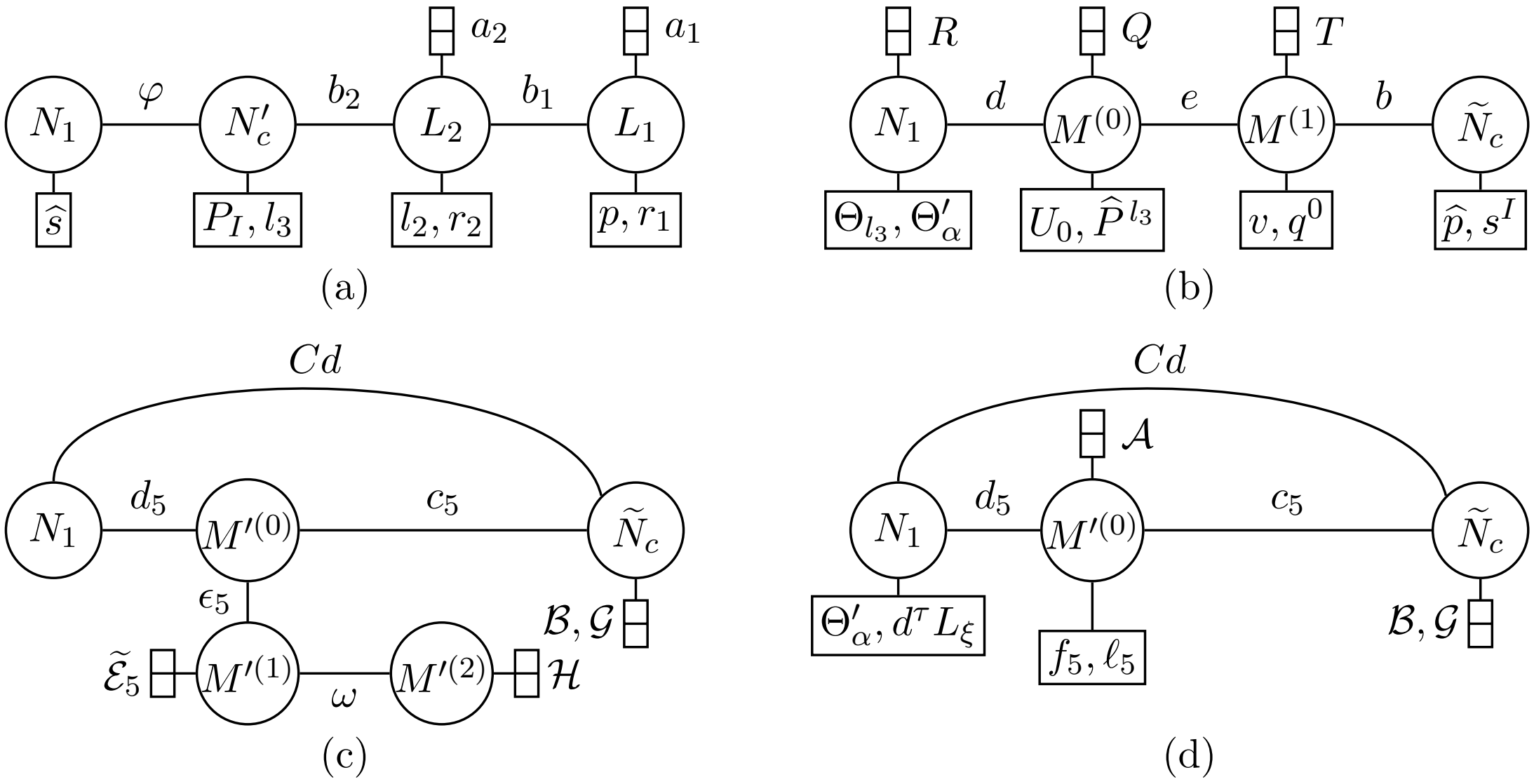

In Figure~\ref{fig:Dquartic}(a) we dualize the node of rank $N'_c$. The quarks $c,d,\widehat P^{\,I},\widehat P^{\,l_3}$ are dual to $b_2,\varphi,P_I,l_3$, respectively. The mesons $b_2b_2^\tau,b_2l_3,\varphi\nu_a$ pair with $a_2,r_2,\widehat s^{\,a}$. The coupling of $\widehat A$ to $\varphi^\tau\varphi$ gives a mass to $K\equiv b_2\varphi^\tau$,
\begin{equation}
 \TrD(KK^\tau)+2\TrD(Kd^\tau c)
 \quad\longrightarrow\quad -\TrD(cc^\tau dd^\tau),
 \qquad K=-c^\tau d .
\end{equation}
We denote the other mesons containing $\varphi$ by $R\equiv\varphi\varphi^\tau$, $\Theta_{l_3}\equiv\varphi l_3$ and $\Theta'_\alpha\equiv\varphi S'_\alpha$.

The second IP duality acts on $c,b_1,l_2,X_I$, where $X_I\equiv b_2P_I$. We denote the dual quarks by $e,g,q^0,q^I$. The mesons $b_1b_1^\tau,b_1l_2,cX_I$ pair with $a_1,r_1,\widehat P^{\,I}$. We write $Q\equiv cc^\tau$, $U_0\equiv cl_2$. The interaction of $H\equiv cb_1^\tau$ depends on the last term of~\eqref{eq:DtailW}. Denoting by $J_{L_1}$ the form at the node of rank $L_1$, we obtain
\begin{equation}\label{eq:DH}
\begin{aligned}
 W_H={}&\TrD(HH^\tau)+2\TrD(Hg^\tau e)+p^TJ_{L_1}H^\tau F,\\
 F\equiv{}&\begin{cases}
 (Q+\sigma\idD)\widehat P^{\,l_3},&\ell=0,\\
 \widehat P^{\,l_3},&\ell=1,2 .
 \end{cases}
\end{aligned}
\end{equation}
The equation for $H$ gives $H=-e^\tau g-Fp^TJ_{L_1}/2$. As $p^TJ_{L_1}p=0$, the result is
\begin{equation}\label{eq:DHout}
 W_H\longrightarrow -\TrD(ee^\tau gg^\tau)-p^TJ_{L_1}g^\tau eF .
\end{equation}

The third IP duality acts on $g,p,Z_I$, where $Z_I\equiv b_1X_I$. The dual quarks are $b,\widehat p,s^I$ and the mesons $gZ_I$ set $q^I=-b^\tau s^I$. The two terms in~\eqref{eq:DHout} now involve $T\equiv gg^\tau$ and $v\equiv gp$, respectively. These are precisely the two fields we deconfine in Figure~\ref{fig:Dquartic}(b).

We deconfine $T,v$ as in section~\ref{sec:Dconfine}. IP duality on the node of rank $M^{(1)}$ gives $\epsilon,\beta,\omega,r_0,r_\xi$ dual to $e,b,w,q^0,\xi$. The mesons $e^\tau e,e^\tau q^0$ pair with $Q,U_0$. The term containing $T$ in~\eqref{eq:DHout} and the IP coupling $\TrD(Tb^\tau b)$ give masses to $e^\tau w$ and $bw$. We denote the other mesons by
\begin{equation}
 \mathcal B\equiv bb^\tau,\quad C\equiv be,\quad
 \mathcal H\equiv w^\tau w,\quad L_\xi\equiv e^\tau\xi,\quad V_0\equiv bq^0 .
\end{equation}
IP duality on the node of rank $M^{(0)}$ gives $d_5,\epsilon_5,c_5,p_5,\ell_5$ dual to $d,\epsilon,C,\widehat P^{\,l_3},L_\xi$. The mesons $d^\tau d$ and $d^\tau\widehat P^{\,l_3}$ pair with $R$ and $\Theta_{l_3}$, while $C\epsilon^\tau,\epsilon L_\xi$ set $\beta=-c_5\epsilon_5^\tau$ and $r_\xi=-\epsilon_5\ell_5$. We write $\mathcal G\equiv CC^\tau$. The equation for $e^\tau e$ sets $Q=-\epsilon^\tau\epsilon$, so that the quartic term $-\TrD(cc^\tau dd^\tau)$ gives a mass to the meson formed from $d$ and $\epsilon$. Integrating it out generates a coupling of $\epsilon_5^\tau\epsilon_5$ to $d_5^\tau d_5$.

The two lower nodes in Figure~\ref{fig:Dquartic}(c) have the ranks of a confining $C_3^F$ quiver. Its superpotential follows from the mass term of $bw$. Integrating out $bw$ gives $-\TrD(\beta^\tau\beta\omega\omega^\tau)$. Using the equation for $\beta$, we redefine the meson $\epsilon\epsilon^\tau$ and find
\begin{equation}\label{eq:DE}
\begin{aligned}
 \widetilde{\mathcal E}_5&\equiv\epsilon\epsilon^\tau-\epsilon_5c_5^\tau c_5\epsilon_5^\tau,\\
 W&\supset\TrD\!\left[\widetilde{\mathcal E}_5(\omega\omega^\tau+\epsilon_5\epsilon_5^\tau)\right]
 +\TrD(\mathcal H\omega^\tau\omega)
 +\TrD\!\left[c_5^\tau c_5(\epsilon_5^\tau\epsilon_5)^2\right].
\end{aligned}
\end{equation}
The first two traces reproduce the couplings of the antisymmetric tensors in~\eqref{eq:DtailW} up to a field normalization. The last trace couples the confined tensor to $c_5$.

The last term of~\eqref{eq:DHout} also fixes which fundamental appears in~\eqref{eq:Dmap}. In the case $\ell=0$, the equation for $e^\tau e$ sets $Q=-\epsilon^\tau\epsilon$. Integrating out $e^\tau w$ then gives, in terms of $E_{l_3}\equiv\epsilon\widehat P^{\,l_3}$,
\begin{equation}
 W\supset(\omega\eta)^TJ_{M'^{(1)}}(\epsilon\epsilon^\tau-\sigma\idD)E_{l_3}
 +E_{l_3}^TJ_{M'^{(1)}}\epsilon_5p_5 .
\end{equation}
The shift in~\eqref{eq:DE} generates a term that we absorb by substituting
\begin{equation}\label{eq:Dp}
 p_5\longmapsto p_5+c_5^\tau c_5\epsilon_5^\tau\omega\eta .
\end{equation}
This gives the insertion of $a_2$ in~\eqref{eq:DtailW}, up to the sign of $\sigma$. For $\ell=1,2$ the first term reduces to $(\omega\eta)^TJ_{M'^{(1)}}E_{l_3}$.

The second tail therefore confines to an antisymmetric tensor $\mathcal A\equiv\epsilon_5^\tau\epsilon_5$ and a fundamental $f_5$, as in Figure~\ref{fig:Dquartic}(d). The fundamental mesons are identified with
\begin{equation}\label{eq:Dorder}
\begin{array}{c|ccc}
 &\ell=0&\ell=1&\ell=2\\ \hline
 \epsilon_5^\tau\omega\eta & f_5&\mathcal A f_5&\mathcal A^2 f_5\\
 \epsilon_5^\tau r_0 &\mathcal A f_5&\mathcal A^2 f_5&f_5\\
 p_5 &\mathcal A^2 f_5&f_5&\mathcal A f_5
\end{array}
\end{equation}
up to nonzero normalizations and lower powers of $\mathcal A$ multiplied by traces. We justify these identifications in appendix~\ref{app:Bfund} and discuss the corresponding field redefinitions in appendix~\ref{app:Bshifts}.

\subsection{The duality for generic \texorpdfstring{$k$}{k}}\label{sec:Dgeneral}

The last trace in~\eqref{eq:DE} generalizes directly to higher $k$. Denote the bifundamentals of this tail by $q_j$, of size $2M'^{(j)}\times 2M'^{(j-1)}$. At vanishing fundamentals and $t=0$, each IP duality adds one bifundamental to each side of the quadratic term generated by integrating out $bw$. The antisymmetric mesons generated by IP duality couple to the difference of the two neighboring bifundamental bilinears. Their equations give $q_jq_j^\tau=q_{j+1}^\tau q_{j+1}$, hence
\begin{equation}
 (q_j\cdots q_1)^\tau(q_j\cdots q_1)=\mathcal A^j,\qquad
 \mathcal A\equiv q_1^\tau q_1 .
\end{equation}
Terms proportional to these equations are absorbed by shifting the antisymmetric tensors as in~\eqref{eq:DE}. The mixed mesons containing $l_{j+1}$ reproduce the cubic terms of~\eqref{eq:DtailW}, while the contraction in~\eqref{eq:DH} gives the additional insertion for $\ell=0$.

Keeping the notation of Figure~\ref{fig:Dquartic}(d) for general $k$, confinement gives
\begin{equation}\label{eq:Dmixed}
 W\supset W_{k+1}(\mathcal A,t)+
 \gamma\TrD(c_5^\tau c_5\mathcal A^{k-1}),\qquad \gamma\ne0 .
\end{equation}
Here $W_{k+1}$ includes the products of traces in~\eqref{eq:Dconf} and the terms depending on $t$. The omitted terms containing $c_5$ have lower powers of $\mathcal A$.

The remaining dualities for generic $k$ are summarized in Figure~\ref{fig:DquarticEnd}. We first apply IP duality to the groups of ranks $N_1,M'^{(0)}$, obtaining
\begin{equation}\label{eq:Dlast}
 N_6=M'^{(0)}+\widetilde N_c+N'_f-N_1-2,\qquad
 N_7=N_6+N'_f-M'^{(0)}-2 .
\end{equation}
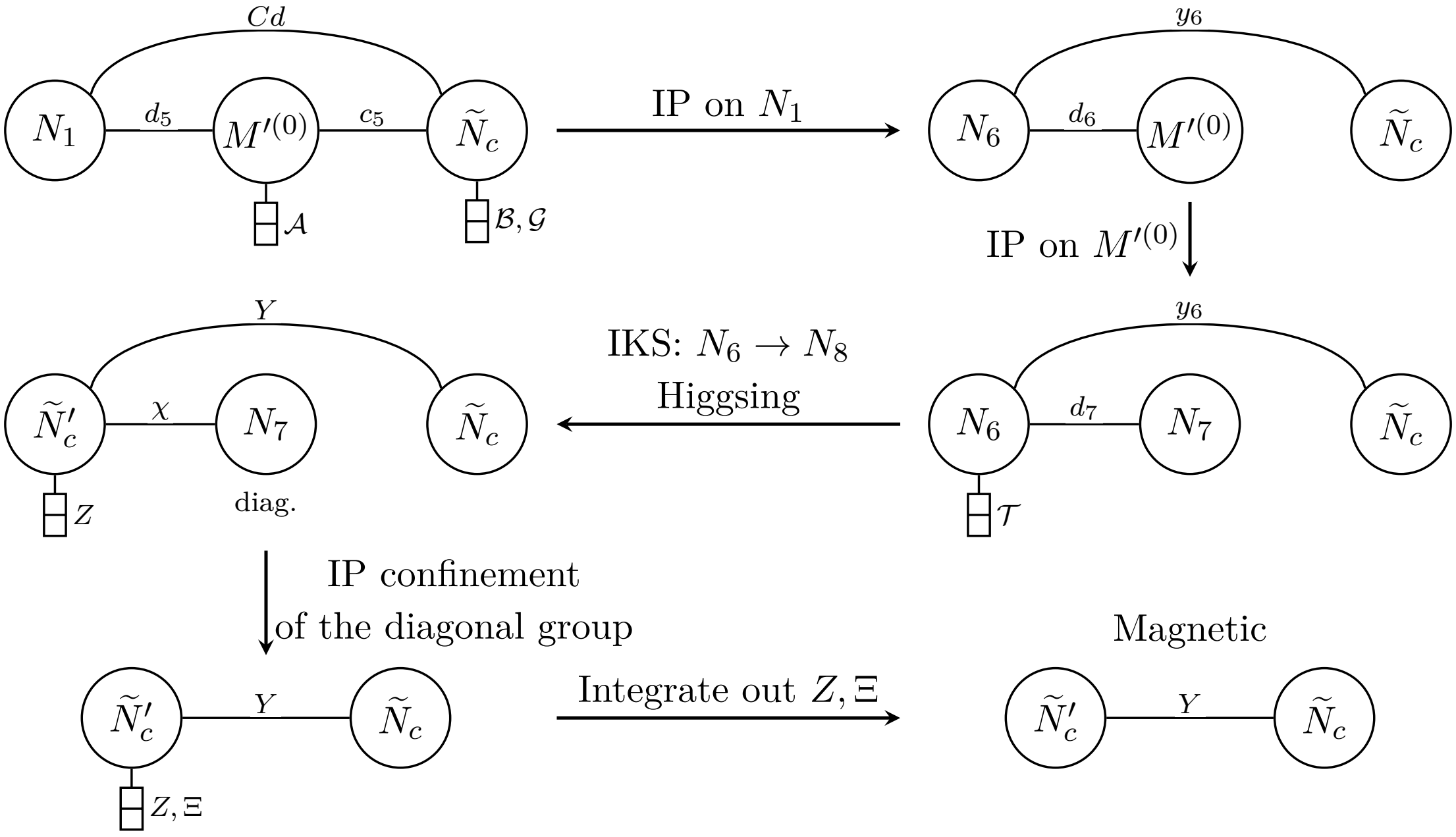
\begin{figure}[H]
\centering
\begin{tikzpicture}[Dflow]
\begin{scope}[shift={(2.72,0)}]
 \Dflowtriangle{d_5}{c_5}{Cd}{N_1}{M'^{(0)}}{\widetilde N_c}
 \DflowASdown{g1}{\mathcal A}\DflowASdown{g3}{\mathcal B,\mathcal G}
\end{scope}
\begin{scope}[shift={(12.00,0)}]
 \Dflowfork{d_6}{y_6}{N_6}{M'^{(0)}}{\widetilde N_c}
\end{scope}
\draw[Dflowmove] (5.64,0)--node[Dflowlabel,above]{IP on $N_1$}(9.09,0);
\draw[Dflowmove] (12.00,-.72)--node[Dflowlabel,left]{IP on $M'^{(0)}$}(12.00,-1.47);
\begin{scope}[shift={(12.00,-2.95)}]
 \Dflowfork{d_7}{y_6}{N_6}{N_7}{\widetilde N_c}
 \DflowASdown{g0}{\mathcal T}
\end{scope}
\begin{scope}[shift={(2.72,-2.95)}]
 \Dflowfork{\chi}{Y}{\widetilde N'_c}{N_7}{\widetilde N_c}
 \DflowASdown{g0}{Z}
 \node[Dflowedge] at (0,-.8) {diag.};
\end{scope}
\draw[Dflowmove] (9.09,-2.95)--node[Dflowlabel,above]{IKS: $N_6\to N_8$\\Higgsing}(5.64,-2.95);
\draw[Dflowmove] (2.72,-4.22)--node[Dflowlabel,right]{IP confinement\\of the diagonal group}(2.72,-5.27);
\begin{scope}[shift={(2.72,-5.90)}]
 \Dflowtwo{Y}{\widetilde N'_c}{\widetilde N_c}
 \DflowASdown{g0}{Z,\Xi}
\end{scope}
\begin{scope}[shift={(12.00,-5.90)}]
 \Dflowtwo{Y}{\widetilde N'_c}{\widetilde N_c}
 \node at (0,.87) {Magnetic};
\end{scope}
\draw[Dflowmove] (5.64,-5.90)--node[Dflowlabel,above]{Integrate out $Z,\Xi$}(9.09,-5.90);
\end{tikzpicture}
\caption{The last two IP dualities, IKS duality on $N_6$ and Higgsing, followed by IP confinement of the diagonal group of rank $N_7$. The new ranks are given in~\eqref{eq:Dlast} and~\eqref{eq:Dres}. We show the quiver after integrating out the massive mesons at each step, except for $Z,\Xi$ before the last step. As in Figure~\ref{fig:DquarticPath}, fundamentals, gauge singlets and antisymmetric tensors not needed to identify the dualized nodes are omitted.}
\label{fig:DquarticEnd}
\end{figure}
The first node has fundamentals $d_5,Cd,\Theta'_\alpha,d^\tau L_\xi$ in Figure~\ref{fig:Dquartic}(d). We call their duals $d_6,y_6,q_\alpha,\ell_6$. Integrating out the mixed mesons gives
\begin{equation}\label{eq:Dmixedout}
 c_5=-y_6^\tau d_6,\qquad
 \ell_5=-d_6^\tau\ell_6,\qquad
 s^\alpha=-y_6^\tau q_\alpha .
\end{equation}
The meson $\mathcal D_6\equiv d_5d_5^\tau$ couples through
\begin{equation}
 -\TrD\!\left[\mathcal D_6(\mathcal A+\zeta_0t\idD-d_6^\tau d_6)\right],
\end{equation}
where $\zeta_0$ includes the scalar shift discussed below~\eqref{eq:Dtrace}. The second IP duality acts on $d_6,f_5,d_5\Theta'_\alpha$. The dual quarks are $d_7,f_7,q_{7,\alpha}$. Its mesons include $\mathcal T\equiv d_6d_6^\tau$ and $\mathcal P\equiv d_6f_5$. The mesons $d_6d_5\Theta'_\alpha$ pair with $q_\alpha$ and set $q_\alpha=-d_7^\tau q_{7,\alpha}$.

The equation for $\mathcal D_6$ fixes every trace in~\eqref{eq:Dmixed}. Expanding the power before using cyclicity gives
\begin{equation}\label{eq:Dalltraces}
 \TrD\mathcal A^j=2M'^{(0)}(-\zeta_0t)^j+
 \sum_{i=1}^{j}\binom ji(-\zeta_0t)^{j-i}\TrD\mathcal T^i .
\end{equation}
In a traceless basis for $\mathcal A$, the $j=1$ equation fixes $2M'^{(0)}\zeta_0t=\TrD\mathcal T$ for generic trace coupling. Equation~\eqref{eq:Dalltraces} therefore leaves the coefficient $g$ of $\TrD\mathcal T^{k+1}$ unchanged.

The last term in~\eqref{eq:Dmixed} gives $\gamma\TrD(y_6^\tau\mathcal T^k y_6)$ plus lower powers by~\eqref{eq:Dmixedout}. We absorb the highest power by the substitution
\begin{equation}\label{eq:DshiftT}
 \mathcal T\longmapsto\mathcal T-\frac{\gamma}{(k+1)g}\,y_6y_6^\tau .
\end{equation}
Every other term generated in the trace polynomial contains a bilinear $y_6^\tau\mathcal T^j y_6$ with $j<k$. For instance, two insertions of $y_6y_6^\tau$ divide a trace into two such bilinears. Each bilinear has a linear coupling to an antisymmetric IP meson. In the quartic case these are $\mathcal B_6\equiv(Cd)(Cd)^\tau,\mathcal G,\mathcal B$ for $j=0,1,2$, respectively. We shift these fields by the coefficients of the bilinears, including the changes in their singlet couplings as in~\eqref{eq:Dshifts}.
An extra term comes from the IP coupling $\TrD(\mathcal T d_7^\tau d_7)$. It gives
\begin{equation}\label{eq:Dtheta}
 \Delta W=-\frac{\gamma}{(k+1)g}\TrD[(d_7y_6)^\tau(d_7y_6)] .
\end{equation}
This term gives a mass to the IKS meson of $d_7y_6$.

\paragraph{IKS duality and Higgsing.}
The group of rank $N_6$ has an antisymmetric tensor $\mathcal T$, two bifundamentals $y_6,d_7$ and two fundamentals $\mathcal P,\ell_6$. Applying IKS duality gives a gauge group of rank $N_8=k(\widetilde N_c+N_7-1)-N_6$.

The coupling $\TrD(\mathcal T d_7^\tau d_7)$ becomes linear in the meson $d_7\mathcal T d_7^\tau$. We recover the Higgsing of~\eqref{eq:Amom} and~\eqref{eq:Avev}, with $N_7,N_8$ in place of $N_1,N_2$. The unbroken groups have ranks $N_7$ and
\begin{equation}\label{eq:Dres}
 N_8-(k-1)N_7=k\widetilde N_c+N_7-N_6-k
 =\widetilde N'_c=N_7+2-N'_f ,
\end{equation}
where we used~\eqref{eq:Dforward}, \eqref{eq:Dsecond} and~\eqref{eq:Dlast}.
The products of traces modify the masses of the trace components of the antisymmetric tensors $B_j$ of the diagonal group. For generic couplings satisfying~\eqref{eq:Bmasscondition}, their equations can be solved in increasing order of $j$. As shown in appendix~\ref{app:Btracepart}, the solutions are proportional to the identity and modify only products of traces in the superpotential.

We denote the light antisymmetric tensor of $\USpD{2\widetilde N'_c}$ by $Z$. The light components of the quarks dual to $y_6,\mathcal P,\ell_6$ are $Y^\tau,s'_1,p_\ell$, respectively. The meson $\Theta_y$ of $d_7y_6$ has the mass~\eqref{eq:Dtheta} and couples to $\chi^\tau Y^\tau$ by~\eqref{eq:Aquarks}. In the normalization
\begin{equation}
 W_{\Theta_y}=c_\Theta\TrD(\Theta_y^\tau\Theta_y)
 +2c_Y\TrD(\Theta_y^\tau\chi^\tau Y^\tau)
\end{equation}
we obtain $\Theta_y=-(c_Y/c_\Theta)\chi^\tau Y^\tau$. Integrating it out gives $-(c_Y^2/c_\Theta)\TrD(\chi\chi^\tau Y^\tau Y)$.

The diagonal group has the bifundamental $\chi$, the $2N'_f-1$ quarks $q_{7,\alpha}$ and the IKS meson $\Theta_\ell$ of $d_7\ell_6$. By~\eqref{eq:Dres} this group has $N_7+2$ flavors and confines. Its mesons include $\Xi\equiv\chi\chi^\tau$ and $s'_\alpha\equiv\chi q_{7,\alpha}$. The others have quadratic couplings
\begin{equation}\label{eq:Ddiag}
\begin{aligned}
 W\supset{}&\tfrac12\sum_{\alpha,\beta}\mathcal S_{\alpha\beta}
 q_{7,\alpha}^TJ_{N_7}q_{7,\beta}
 -\sum_\alpha H_{\alpha\xi}q_{7,\alpha}^TJ_{N_7}\Theta_\ell
 +(\chi\Theta_\ell)^T\widetilde J_2p_\ell .
\end{aligned}
\end{equation}
Here $\mathcal S_{\alpha\beta}$ is the meson of $d_5\Theta'_\alpha,d_5\Theta'_\beta$ and $H_{\alpha\xi}$ that of $\Theta'_\alpha,d^\tau L_\xi$. The equations for $H_{\alpha\xi}$ and $p_\ell$ set the entire $\Theta_\ell$ row of the meson matrix to zero. The Pfaffian therefore vanishes. Its derivatives enter the equations determining the massive partners in~\eqref{eq:Ddiag}.

Setting the flavor singlets to zero, we are left with
\begin{equation}\label{eq:Dfinal}
 W=P_0(Z)+\beta\TrD(Z\Xi)+\delta\TrD Z\TrD\Xi
 -\frac{c_Y^2}{c_\Theta}\TrD(\Xi Y^\tau Y).
\end{equation}
The polynomial $P_0(Z)$ includes the products of traces generated by integrating out the $B_j$. The coefficient of $\TrD Z^{k+1}$ is unchanged. The couplings of $Z$ to $\Xi$ give masses to their traceless and trace components proportional to $\beta$ and $\beta+2\widetilde N'_c\delta$, respectively. Both are nonzero for generic couplings. The $\Xi$ equation then gives
\begin{equation}\label{eq:DZ}
 Z=\frac{c_Y^2}{\beta c_\Theta}
 \left(Y^\tau Y-\frac{\delta\TrD(Y^\tau Y)}{\beta+2\widetilde N'_c\delta}\idD\right).
\end{equation}
All terms containing $\Xi$ cancel. The single trace of degree $k+1$ in $P_0$ gives a nonzero multiple of $\TrD(Y^\tau Y)^{k+1}$. The second term in~\eqref{eq:DZ} changes only products of traces.

\paragraph{The magnetic singlets.}
The IP duality at step $i$ of~\eqref{eq:Dforward} gives the mesons of $P_I$ dressed by $i$ bifundamental bilinears. Moving the bilinears through the product using~\eqref{eq:DtailW} gives $P_I^TJ_2 A^iP_J$ up to lower powers multiplied by traces. The mesons involving $S'_1$ appear in a different order. The charges derived in appendix~\ref{app:BCmap} give
\begin{equation}\label{eq:Dji}
 R(l_k)=R(S')+2\Delta j_0,\qquad
 j_i\equiv(\ell-1-i)\bmod k,\qquad 0\leq j_i<k .
\end{equation}
Replacing $l_j$ by $l_{j-1}$ at the next IP duality decreases the dressing by one, with $0$ followed by $k-1$. This gives the order~\eqref{eq:Dorder} for the quartic potential.
The coefficients of the highest powers are nonzero by the argument of appendix~\ref{app:Bfund}, which applies to both confining quivers. The resulting singlets and their magnetic couplings are collected in Table~\ref{tab:Dmesons}.
\begin{table}[H]
\centering\small
\renewcommand{\arraystretch}{1.15}
\begin{tabular}{@{}clll@{}}
\toprule
IP step & Meson & Electric singlet & Magnetic polynomial\\
\midrule
$i$ & $\nu_a^TJ_2 A^i\nu_b$ & $(M_{i+1})_{ab}$ & $\widehat M_{k-1-i}$\\
$i$ & $\nu_a^TJ_2 A^i S'_\alpha$ & $(P_i)_{a\alpha}$ & $\widehat P_{k-1-i}$\\
$i$ & $(S'_\alpha)^TJ_2 A^i S'_\beta$ & $(M'_i)_{\alpha\beta}$ & $\widehat M'_{k-i}$\\
$i$ & $\nu_a^TJ_2 A^{j_i}S'_1$ & $(P_{j_i})_{a1}$ & $\widehat P_{k-1-j_i}$\\
$i$ & $(S'_\alpha)^TJ_2 A^{j_i}S'_1$ & $(M'_{j_i})_{\alpha1}$ & $\widehat M'_{k-j_i}$\\
\midrule
$N_1$ & $(\Theta'_\alpha)^TJ_1\Theta'_\beta$ & $(M'_k)_{\alpha\beta}$ & $\widehat M'_0$\\
$M'^{(0)}$ & $f_5^TJ_{M'^{(0)}}d_5\Theta'_\alpha$ & $(M'_k)_{1\alpha}$ & $\widehat M'_0$\\
\bottomrule
\end{tabular}
\caption{The singlets generated after deconfining $A$, for $0\leq i<k$ and $\alpha,\beta>1$. The magnetic polynomials appear in~\eqref{eq:WAkMagnetic}. We label the first $k$ dualities by $i$ as in~\eqref{eq:Dforward} and the last two by the electric ranks in~\eqref{eq:Dlast}.}
\label{tab:Dmesons}
\end{table}

The powers of the magnetic fields in Table~\ref{tab:Dmesons} follow from the complementary powers of the antisymmetric tensor in the IKS superpotential~\eqref{eq:AkIKSW}. For example, the fields paired with $y_6^\tau\mathcal T^j\mathcal P$ give $YZ^{k-1-j}s'_1$ after Higgsing. Also $s^\alpha=(d_7y_6)^\tau q_{7,\alpha}$ by~\eqref{eq:Dmixedout}, so that $s^\alpha$ becomes proportional to $Ys'_\alpha$. This accounts for the extra power of $Y^\tau Y$ in the $M'$ couplings. The equation for the IKS meson of $d_7\mathcal P$ sets $f_7$ proportional to $\chi^\tau s'_1$, giving the last row.

Finally, $M_0$ was already present in~\eqref{eq:AfirstW}. In the quartic calculation the equations for $\varphi\nu_a,cX_I,gZ_I$ give $\widehat s^{\,a}$ proportional to $(Cd)^\tau s_a$. Thus $M_0$ couples to $s^T\widetilde J_1\mathcal B_6s$. The IKS meson of $y_6^\tau y_6$ pairs with $\mathcal B_6$ and replaces it by a multiple of $YZ^{k-1}Y^\tau$. The same contraction for general $k$ gives $\widehat M_k$ by~\eqref{eq:DZ}. Lower powers and terms nonlinear in the singlets are absorbed in decreasing order of the number of bifundamentals, as in~\eqref{eq:Acut}.

We thus recover the magnetic ranks~\eqref{eq:AkMagRanks} and the singlet couplings of~\eqref{eq:WAkMagnetic}. The derivation requires $N'_c,M'^{(0)}>k$ and positive intermediate gauge ranks. As in~\cite{Benvenuti:2024glr}, the construction allows for marginal deformations along the conformal manifold. The coefficients of the products of traces at the magnetic point dual to the purely single-trace electric superpotential remain undetermined. The index identity~\eqref{eq:AkIndexIdentity} is independent of these coefficients.
\endgroup

\section{Conclusions}\label{sec:AkConclusions}

In this paper we have studied four $A_k$ dualities of~\cite{Intriligator:1995ax} and their relation to IKS duality. Following the argument of~\cite{Intriligator:1995ax} for the first loge and the Higgsing construction of~\cite{Fang:2026ddf} for the unitary theory, we have obtained a common derivation of the three loges and the mezzanine.

The confining limits relating these theories require some care because of the Pfaffian superpotentials generated by symplectic confinement. We have shown how to choose the additional flavors and their superpotential so that the Pfaffians vanish upon integrating out the massive fields on both sides of the duality. The same construction allows us to recover the full set of abelian flavor symmetries of the ILS theories.

At the level of the superconformal index, the four identities follow from a single specialization of the IKS identity, together with the integral transformations associated with Seiberg and IP dualities. The residue calculation accounts for the Higgsing of the magnetic gauge group and gives the contributions of the surviving chiral fields. The derivation applies whenever the single-node identities hold for the intermediate ranks.

We have also extended the tensor deconfinement construction of~\cite{Benvenuti:2024glr} to the first loge. In the cubic case the duality follows from IP dualities and confinement alone. For higher polynomial degrees the reconstruction of a second confining quiver generates a coupling between the confined tensor and the bifundamental. This coupling gives a mass to one of the IKS mesons and is responsible for recovering the polynomial superpotential of the magnetic bifundamental.

As in the BCPS derivation of IKS duality, this construction recovers the magnetic theory along the conformal manifold. Determining the magnetic couplings corresponding to a purely single-trace electric superpotential remains an open problem. The superconformal index is insensitive to these couplings.

A natural extension of our analysis concerns the four-dimensional $D$-type dualities. In this case the confining quivers must reproduce both the polynomial superpotential and the interaction between the two tensors. It would be interesting to understand whether these interactions can be generated by combining SQCD dualities and confinement, as in the three-dimensional theories studied in~\cite{Amariti:2026zpu}.

\section*{Acknowledgments}
This work has been supported in part by the Italian Ministero dell'Istruzione, Universit\`a e Ricerca (MIUR), in part by Istituto Nazionale di Fisica Nucleare (INFN) through the ``Gauge Theories, Strings, Supergravity'' (GSS) research project.
C.M. would also like to thank the Instituto de Física Teórica (IFT UAM-CSIC) in Madrid for hospitality during the preparation of this manuscript.

\vspace{1 em}
\noindent ChatGPT and Claude were used to assist with algebraic calculations and in the preparation of this work. The authors take full responsibility for its content. A.A. is grateful to Anthropic for providing access to Claude through its Team plan for scientists.

\appendix
\section{Deconfinement for the cubic potential}\label{app:AkCubic}
\begingroup
\newcommand{\TrC}{\operatorname{Tr}}
\newcommand{\idC}{\mathbf 1}
\newcommand{\spC}[1]{\mathrm{USp}(#1)}

The first loge duality for $k=2$ can be derived using only IP duality and the cubic confining duality of~\cite{Benvenuti:2024glr,Bajeot:2023gyl}. After deconfining $A$ in~\eqref{eq:AfirstW}, two IP dualities give another cubic confining quiver. Its flavor group contains both $\spC{2N_1}$ and $\spC{2\widetilde N_c}$. The off-diagonal block of the confined tensor is a bifundamental of these groups, so one more IP duality suffices to obtain the magnetic theory. The ranks along the sequence are
\begin{equation}
\begin{aligned}
 &(N_1,N'_c,L_1)\xrightarrow{\mathrm{IP}}(N_1,M^{(0)},L_1)
 \xrightarrow{\mathrm{IP}}(N_1,M^{(0)},\widetilde N_c)\\
 &\qquad\xrightarrow{\text{BCPS confinement}}(N_1,\widetilde N_c)
 \xrightarrow{\mathrm{IP}}(\widetilde N'_c,\widetilde N_c).
\end{aligned}
\end{equation}

\paragraph{The trace of the electric tensor.}
The tail has rank $L_1=q$ for $N'_c=2q+\ell$, $\ell=0,1$. We denote the tensor at the node of rank $L_1$ by $T$, the bifundamental by $b$ and the two fundamentals by $p,r_1$. The superpotential~\eqref{eq:DtailW} becomes
\begin{equation}\label{eq:Ctail}
 W_{\rm tail}=\TrC(Tbb^\tau)+r_1^TJ_3bl_2+
 \begin{cases}
 p^TJ_3r_1,&\ell=1,\\
 p^TJ_3(T+\sigma\idC)r_1,&\ell=0 .
 \end{cases}
\end{equation}
Here $J_3$ is the symplectic form of $\spC{2L_1}$. For odd $N'_c$, $p,r_1$ are massive and $l_2=S'_1$. For even $N'_c$ the fundamental in~\eqref{eq:Dmap} is $b^\tau p$.

We can determine the coupling $3t\TrC\widehat A^2$ in~\eqref{eq:Dtrace} by deforming the isolated tail. In the odd case we add $\zeta\TrC T$. The equation $bb^\tau=-\zeta\idC$ gives two eigenvalues of the traceless part of $b^\tau b$,
\begin{equation}
 -\frac{L_1+1}{N'_c}\zeta,\qquad \frac{L_1}{N'_c}\zeta ,
\end{equation}
of multiplicities $2L_1$ and $2(L_1+1)$. The sum of the two distinct eigenvalues fixes the quadratic coefficient in the cubic potential by the traceless $F$-term equation. The critical value of the superpotential vanishes, fixing the constant term. We find
\begin{equation}\label{eq:Cdeform}
 W_{\rm tail}+\zeta\TrC T\ \longleftrightarrow\
 \TrC\widehat A^3+\frac{3\zeta}{2N'_c}\TrC\widehat A^2
 -\frac{(N'_c)^2-1}{4(N'_c)^2}\zeta^3 .
\end{equation}

In the even case the deformation is $\zeta\sigma$. We can include $p,r_1$ among the fundamentals of the odd tail of flavor rank $N'_c+1$ and flip the mixed mesons with $b$. Writing $\omega\equiv p^TJ_3r_1$, its traceless tensor is
\begin{equation}
 \begin{pmatrix}
 \widehat A-\dfrac{\omega}{2N'_c}\idC_{2N'_c}&0\\[2pt]
 0&\dfrac{\omega}{2}\idC_2
 \end{pmatrix}.
\end{equation}
Taking the trace of the cube and imposing $\omega=-\zeta$ gives the right hand side of~\eqref{eq:Cdeform}. Removing the flipper of $b^\tau p$ restores $S'_1$.

We set $u\equiv N'_ct$ and $\zeta=2u$. Adding $2u^3$ to~\eqref{eq:Cdeform} gives exactly $\TrC A^3$. The full coupling to $\varphi$ follows from
\begin{equation}\label{eq:Cfull}
 A=b^\tau b+\ell u\idC,\qquad \TrC A=2u .
\end{equation}
Indeed, for odd $N'_c$ the trace of $b^\tau b$ is $-4L_1u$, whereas for even $N'_c$ the $T$ equation sets it to $-\omega=2u$.

\paragraph{The two IP dualities.}
Equation~\eqref{eq:Dforward} gives $M^{(0)}=N_1+L_1+N_f+N'_f-N'_c-2$ and $M^{(1)}=\widetilde N_c$. The flavor rank of the resulting cubic quiver is therefore
\begin{equation}\label{eq:Cranks}
 M\equiv N_1+\widetilde N_c=2M^{(0)}+\ell .
\end{equation}
We use $c,d$ for the quarks dual to $b,\varphi$. As in section~\ref{sec:Dquartic}, $bb^\tau$ pairs with $T$ and $b\varphi^\tau=-c^\tau d$. The second duality gives the quark $e$ dual to $c$ and the meson $Q\equiv cc^\tau$. We also write $R\equiv\varphi\varphi^\tau$.

For odd $N'_c$ the equations for $T,bb^\tau$ set $bb^\tau=-2u\idC$ and $T=-c^\tau c$. After a phase redefinition of $d$ the two IP dualities give
\begin{equation}\label{eq:Codd}
 W\supset\TrC[Q(dd^\tau+ee^\tau-2u\idC)]
 +\TrC[R(u\idC-d^\tau d)]+2u^3 .
\end{equation}
Thus $Q$ couples to the bilinear of $(d,e)$ with the deformation $-2u\TrC Q$.

For even $N'_c$ the meson $bl_2$ pairs with $r_1$. Denoting the quark dual to $l_2$ by $a$, we obtain $r_1=-c^\tau a$ up to a phase. The node of rank $L_1$ has $p$ in place of $bl_2$. The second duality gives $v\equiv cp$ and the quark $U_p$ dual to $p$. Writing $H_{l_2}\equiv\varphi l_2$, we have
\begin{equation}\label{eq:Ceven}
\begin{aligned}
 W\supset{}&\TrC[Q(dd^\tau+ee^\tau)]+v^TJ_2Qa
 +\sigma(v^TJ_2a-2u)-\TrC(Rd^\tau d)+2u^3\\
 &+a^TJ_2dH_{l_2}+v^TJ_2eU_p .
\end{aligned}
\end{equation}
Here $J_2$ is the symplectic form at the node of rank $M^{(0)}$. The insertion of $Q$ follows from $p^TJ_3Tr_1$ in~\eqref{eq:Ctail}.

We complete $H_{l_2},U_p$ to fundamentals $(H_{l_2},F_2)$ and $(G_1,U_p)$ of $\spC{2M}$ by adding
\begin{equation}
 \Delta W=a^TJ_2eF_2+v^TJ_2dG_1
 +\xi^T\widetilde J_1F_2+\eta^TJ_1G_1 .
\end{equation}
Integrating out the two pairs gives back~\eqref{eq:Ceven}. Alternatively we can confine the node of rank $M^{(0)}$ first. The equations for $G_1,F_2$ give $d^\tau v=-\eta$, $e^\tau a=-\xi$. The mixed component of the $Q$ equation, obtained by multiplying by $d^\tau$ and $e$, then contains $\eta\xi^T\widetilde J_1/2$. This gives the coupling $\lambda\eta^TJ_1\chi^\tau\xi$ with $\lambda\ne0$, where $\chi$ is the mixed meson of $d,e$. 

\paragraph{Confinement and the magnetic superpotential.}
Both~\eqref{eq:Codd} and~\eqref{eq:Ceven} have the deformation~\eqref{eq:Cdeform} with $\zeta=-2u$ and flavor rank $M$. The confined tensor and its coupling to $R$ are
\begin{equation}\label{eq:Cblocks}
\begin{aligned}
 \mathcal B&=\begin{pmatrix}D&\chi^\tau\\ \chi&Z\end{pmatrix}
 -\frac{u}{M}\idC,\qquad \TrC D+\TrC Z=0,\\
 W&\supset g\TrC\mathcal B^3-\TrC(R\mathcal B_{11})+2(g+1)u^3 .
\end{aligned}
\end{equation}
The first block has size $2N_1$. The equation $\mathcal B_{11}=0$ gives $u=-M\TrC Z/(2N_1)$. Defining $\mathcal Z\equiv Z+\TrC Z\,\idC/(2N_1)$, we obtain
\begin{equation}\label{eq:Clight}
 W\supset g\TrC\mathcal Z^3+3g\TrC(\mathcal Z\chi\chi^\tau)
 -\frac{g+1}{4}(\TrC\mathcal Z)^3 .
\end{equation}
The change of variables from $Z$ to $\mathcal Z$ multiplies the trace by $M/N_1$ and is invertible.

The second IP mesons for odd $N'_c$ contain $b^\tau b=A-u\idC$. Their expressions are $M_2-uM_1$, $P_1-uP_0$ and $M'_1-uM'_0$. We use $M_2,P_1,M'_1$ as independent singlets by adding back the lower powers. For even $N'_c$ the mesons containing $l_2$ and $p$ exchange their order as in~\eqref{eq:Dji}. The mixed mesons $cbP_I$ set the quarks dual to $P_I$ equal to $-es$ or $-ep_{S'}$. The surviving fundamentals $\Theta$ of the group of rank $N_1$ couple through $\Theta^TJ_1\chi^\tau p_{S'}$. In the even case $\eta,\xi$ supply the remaining components of $\Theta,p_{S'}$, respectively.

The last IP duality gives the rank~\eqref{eq:Adiag}. Its mesons are $\Xi\equiv\chi\chi^\tau$, $\Omega\equiv\chi\Theta$ and $M'_2=\Theta^TJ_1\Theta$. The equations for $\Omega,\Xi$ give $p_{S'}=-Ys'$ and, at vanishing flavor singlets, $\mathcal Z=-YY^\tau/(3g)$. Equation~\eqref{eq:Clight} then gives
\begin{equation}
 W_{\rm mag}\supset-\frac{1}{27g^2}\TrC(YY^\tau)^3
 +\frac{g+1}{108g^3}\big(\TrC YY^\tau\big)^3 .
\end{equation}
As in section~\ref{sec:Dgeneral}, the coefficient of the product of traces is not fixed by the derivation. The term linear in $M_0$ follows by substituting the single-trace part $\Xi=-\mathcal Z^2$ in $M_0s^T\widetilde J_1\Xi s$. Its trace correction shifts $M_2$. The other mesons give the couplings in \eqref{eq:WAkMagnetic} at $k=2$. This derivation requires positive IP ranks and both confining quivers in the domain of the cubic duality.
\endgroup
\section{Trace components and field redefinitions}\label{app:AkTraceMesons}
\begingroup
\newcommand{\TrB}{\operatorname{Tr}}
\newcommand{\YfullB}{\mathcal Y_{\mathrm f}}
\newcommand{\oneB}{\mathbf 1}
\newcommand{\TrD}{\operatorname{Tr}}
\newcommand{\idD}{\mathbf 1}

\subsection{Antisymmetric tensors and Higgsing}\label{app:Btracepart}

The IKS duality of section~\ref{sec:AkIKS} involves a traceless antisymmetric tensor, while the IP meson in~\eqref{eq:AfirstW} includes its trace. We first relate the two descriptions and then discuss the masses of the antisymmetric tensors of the diagonal gauge group.

Writing $\YfullB=\mathcal Y+\lambda\oneB$, with $\lambda\equiv\TrB\YfullB/(2N_2)$, we denote by $\Sigma_i,\Sigma'_i$ the singlets multiplying the quark bilinears dressed by $\YfullB^{k-1-i}$ and $\mathcal Y^{k-1-i}$, respectively. The binomial expansion gives
\begin{equation}\label{eq:Bbasis}
 \Sigma'_j=\sum_{i=0}^j\binom{k-1-i}{j-i}\lambda^{j-i}\Sigma_i .
\end{equation}
The inverse follows by exchanging the two sets of singlets and replacing $\lambda$ by $-\lambda$. In particular, the linear deformation involves $\Sigma_1=\Sigma'_1-(k-1)\lambda\Sigma'_0$ in the $\varphi\varphi$ sector. Equation~\eqref{eq:Amom} becomes
\begin{equation}
 \widehat\varphi^\tau\mathcal Y^a\widehat\varphi
 =\epsilon\big[\delta_{a,k-2}-(k-1)\lambda\delta_{a,k-1}\big]\oneB_{2N_1},
 \qquad 0\leq a\leq k-1 .
\end{equation}
We now consider the fluctuations around~\eqref{eq:Avev}. A holomorphic change of basis sets the nonzero entries of the quark and tensor VEVs to one and multiplies the symplectic form on the first $k-1$ blocks by $\epsilon$. Keeping $\widehat\varphi$ at its VEV and writing $e_{ij}\equiv\delta_{i,j+1}$, $f\equiv e^T$, we have
\begin{equation}\label{eq:Afluc}
\begin{gathered}
 \YfullB=\begin{pmatrix}H&U\\ V&R\end{pmatrix},\qquad
 H=e\otimes\oneB_{2N_1}
 +\sum_{j=2}^{k-1}\frac{f^{j-1}}{j-1}\otimes B_j,\\
 U_i=\delta_{i0}\chi^\tau/\epsilon,\qquad
 V_j=\delta_{j,k-2}\chi,\qquad
 \chi^\tau\equiv J_1^{-1}\chi^T\widetilde J_1 .
\end{gathered}
\end{equation}
The $B_j$ and $R$ are antisymmetric tensors of the diagonal and remaining symplectic groups, respectively, and $\chi$ is a bifundamental. Both types of antisymmetric tensors include their trace. A product taking block zero to block $k-2$ requires at least $k-2$ factors of $e$. Inserting $B_j$ requires $j$ more factors and passing through the remaining colors requires at least two more. This proves~\eqref{eq:Amom} for arbitrary fields in~\eqref{eq:Afluc}.

The mixed IKS mesons with $1\leq j<k$ pair with the quark components along the first $k-1$ blocks. At the vacuum their equations select block $j-1$ of each quark. For quarks $u,v$ supported on the remaining colors and $0\leq a<k$, equation~\eqref{eq:Afluc} gives
\begin{equation}\label{eq:Aquarks}
 u^TJ_2\YfullB^av=u_{\rm r}^T\widetilde J_1R^av_{\rm r},
 \qquad
 \widehat\varphi^\tau\YfullB^au=\delta_{a,k-1}\chi^\tau u_{\rm r},
\end{equation}
where the subscript denotes restriction to the remaining colors. A product leaving and returning to these colors requires at least $k$ factors of $\YfullB$.

The $k$ antisymmetric constraints in~\eqref{eq:Amom} are independent at the vacuum. The first $k-1$ follow by varying the corresponding blocks of $\widehat\varphi$ and the last by a common diagonal variation of $H$. Subtracting these constraints and the broken gauge generators leaves
\begin{equation}\label{eq:Acount}
 \widetilde N_c(2\widetilde N_c-1)+4N_1\widetilde N_c
 +(k-2)N_1(2N_1-1)
\end{equation}
components, precisely those of $R,\chi,B_j$. The variations in~\eqref{eq:Afluc} commute with $(f\otimes\oneB)\oplus0$ and are orthogonal to the gauge variations generated by commutators with $(e\otimes\oneB)\oplus0$.

Let $Z$ denote the restriction of $\mathcal Y$ to the remaining colors. As $\TrB H=0$,
\begin{equation}\label{eq:Btrace}
 2N_2\lambda=\TrB R=\TrB Z+2\widetilde N_c\lambda,\qquad
 R=Z+\frac{\TrB Z}{2(k-1)N_1}\oneB .
\end{equation}
The change of variables multiplies the trace by $N_2/[(k-1)N_1]$. In section~\ref{sec:Dgeneral} we replace $(N_1,N_2,\widetilde N_c)$ by $(N_7,N_8,\widetilde N'_c)$. The single trace then gives $\delta/\beta=1/[2(k-1)N_7]$ in~\eqref{eq:Dfinal}.

\paragraph{Integrating out the $B_j$.}
The products of traces in section~\ref{sec:Dgeneral} can also modify the masses of the $B_j$ in~\eqref{eq:Afluc}. We write the polynomial part of the IKS superpotential as
\begin{equation}\label{eq:Bmulti}
 W=g\TrB\YfullB^{k+1}
 +\frac12\sum_{j=1}^k g_j\TrB\YfullB^j\TrB\YfullB^{k+1-j}+\ldots ,
\end{equation}
where $g_j=g_{k+1-j}$ and the dots denote products of three or more traces of total degree $k+1$.

All traces vanish on the nilpotent VEV. Hence only the terms displayed in~\eqref{eq:Bmulti} contribute to the masses. The linear term in $\TrB H^j$ contains $j-1$ factors of $e$ and one insertion of $f^{j-1}\otimes B_j/(j-1)$. The $j$ positions of this insertion are equivalent by cyclicity and $e^{j-1}f^{j-1}$ has $k-j$ nonzero diagonal entries equal to one. The linear term is therefore $j(k-j)\TrB B_j/(j-1)$.

In the single trace two insertions of $f^r,f^s$ require $r+s=k-1$. Summing over their relative positions gives $\sum_{a=0}^{k-1}\operatorname{tr}_{k-1}(e^af^re^{k-1-a}f^s)=rs$, canceling the denominators in~\eqref{eq:Afluc}. The quadratic superpotential is
\begin{equation}\label{eq:Bquadratic}
 W\supset\frac12\sum_{j=2}^{k-1}\left[
 (k+1)g\TrB(B_jB_{k+1-j})+
 j(k+1-j)g_j\TrB B_j\TrB B_{k+1-j}\right].
\end{equation}
The traceless components are massive for $g\ne0$. The trace components are also massive provided that
\begin{equation}\label{eq:Bmasscondition}
 (k+1)g+2N_7j(k+1-j)g_j\ne0,\qquad 2\leq j\leq k-1 .
\end{equation}
The terms containing both $U$ and $V$ in~\eqref{eq:Afluc} require at least $k-2$ factors of $e$. At degrees $k$ and $k+1$ we obtain
\begin{equation}\label{eq:Apoly}
\begin{aligned}
 \TrB\YfullB^k&=\TrB H^k+\TrB R^k+\frac{k}{\epsilon}\TrB(\chi\chi^\tau),\\
 \TrB\YfullB^{k+1}&=\TrB H^{k+1}+\TrB R^{k+1}
  +\frac{k+1}{\epsilon}\TrB(R\chi\chi^\tau).
\end{aligned}
\end{equation}
The first expression follows from $V(e^{k-2}\otimes\oneB)U=\chi\chi^\tau/\epsilon$ and its cyclic permutations. The second requires one additional insertion of $R$. Thus the only product of traces involving $\chi$ is proportional to $\TrB R\,\TrB(\chi\chi^\tau)$.

Each insertion of $B_j$ requires $j-1$ factors of $e$ to close the trace. Assigning degree $j$ to $B_j$ and degree one to $R$, the equation for $B_{k+1-j}$ has degree $j$. Apart from the mass term in~\eqref{eq:Bquadratic}, it can only contain $B_2,\ldots,B_{j-1}$ and traces of powers of $R$. The equation for $B_{k-1}$ thus fixes $B_2$ to be proportional to the identity, with coefficient a linear combination of $\TrB R^2$ and $(\TrB R)^2$.

If the preceding blocks are proportional to the identity, the same holds for the terms independent of $B_j$ in the equation for $B_{k+1-j}$. The traceless part of $B_j$ then vanishes and~\eqref{eq:Bmasscondition} allows us to solve for its trace. Proceeding in increasing order of $j$, we obtain $B_j=b_j\oneB_{2N_7}$, where $b_j$ is a polynomial in traces of powers of $R$ of total degree $j$. As $\TrB H^{k+1}$ is at least quadratic in the $B_j$, substituting these solutions modifies only products of traces. The coefficient of $\TrB R^{k+1}$ and the couplings to $\Xi=\chi\chi^\tau$ are unchanged. Separating the trace as in~\eqref{eq:Btrace} gives~\eqref{eq:Dfinal}.
\subsection{The fundamental mesons of the confining quiver}\label{app:Bfund}

The $R$-charges in~\eqref{eq:Dji} allow the fundamental mesons of the confining quiver to mix with lower powers of the antisymmetric tensor multiplied by traces. We show that the coefficient of the highest power is nonzero for each meson.

We consider the isolated quiver $C_k^F[\mathrm{USp}(2N)]$ of section~\ref{sec:Dconfine}, with $N=kq+\ell>k$. We gauge the flavor symmetry and add $F=2q+7$ fundamentals $Q_u$ with no superpotential. This choice allows us to apply IP duality to all the nodes without intermediate confinements.

Dualizing the nodes of ranks $L_k,\ldots,L_1$ in this order as in~\cite{Benvenuti:2024glr}, we obtain the magnetic ranks
\begin{equation}\label{eq:Bproberanks}
 M^{(i)}=(i+1)\left(\frac{F+1}{2}-2\right)-N+L_{k-i-1}
 =2(i+1)-\min(i+1,\ell),\qquad 0\leq i<k .
\end{equation}
The last gauge group has rank $2k-\ell>k$ and the remaining tail confines according to~\eqref{eq:Dconf}.

Each IP duality produces a meson in the fundamental representation of $\mathrm{SU}(F)$,
\begin{equation}\label{eq:Bprobemesons}
 Q_u^TJ_k b_{k-1}^\tau\cdots b_{k-i}^\tau l_{k-i},\qquad 0\leq i<k ,
\end{equation}
where the product is empty for $i=0$. The other singlets carrying flavor indices are antisymmetric tensors of $\mathrm{SU}(F)$, while the surviving antifundamentals are charged under the last gauge group. The $k$ fundamental singlets therefore have independent linear fluctuations at the origin.

We can instead confine the tail while the gauge group of rank $N$ is weakly coupled. The corresponding $k$ independent mesons are $Q_u^TJ_k\widehat A^jQ_x$, with $0\leq j<k$, in the notation of appendix~\ref{app:BCmap}. A rotation assigning charge one to the $Q_u$ and zero to the tail fields assigns charge $F$ to the instanton factor of the gauged flavor group. An instanton correction of order $n>0$ would require $1-nF$ factors of $Q_u$, in contradiction with regularity at the origin. Negative powers of the instanton factor are excluded in the weak coupling limit.

By~\eqref{eq:BCorder}, the meson~\eqref{eq:Bprobemesons} generated at step $i$ maps to $Q_u^TJ_k\widehat A^{j_i}Q_x$ up to normalization and lower powers multiplied by traces. If the coefficient of $\widehat A^{j_i}Q_x$ vanished, the meson would be a sum of products of invariants vanishing at the origin and would have no independent linear fluctuation there. This establishes the identification in~\eqref{eq:Dji} for both confining quivers of section~\ref{sec:Dconfine}.

\subsection{Field redefinitions for the quartic potential}\label{app:Bshifts}

We collect the field redefinitions used in sections~\ref{sec:Dquartic} and~\ref{sec:Dgeneral}. The trace deformation~\eqref{eq:Dtrace} can be specified using the recursive construction of~\cite{Benvenuti:2024glr}, in which the tail of flavor rank $N'_c$ is obtained from the one of flavor rank $N'_c-1$. We separate the last two flavors of the quartic tail. We write
\begin{equation}
 A=\begin{pmatrix} A_-&u\\u^\tau&(t+s)\idD_2\end{pmatrix},\qquad
 A_-=\widehat B+\left(t-\frac{s}{N'_c-1}\right)\idD,\qquad
 \TrD\widehat B=0 .
\end{equation}
The tail of rank $N'_c-1$ gives $\TrD A_-^4$. Squaring the block matrix twice fixes the other terms,
\begin{equation}
\begin{aligned}
 \TrD A^4-\TrD A_-^4={}&4\TrD_2(u^\tau A_-^2u)+4(t+s)\TrD_2(u^\tau A_-u)\\
 &+4(t+s)^2\TrD_2(u^\tau u)+2\TrD_2[(u^\tau u)^2]+2(t+s)^4 .
\end{aligned}
\end{equation}
For $\ell=2$ the quiver of rank $N'_c-1$ also has a singlet flipping $m\equiv p^TJ_{L_1}r_1$. Both fields have $R$-charge one. We can complete their coupling to $\lambda(\sigma+m/(2\lambda))^2$, which vanishes after integrating out $\sigma$.
\paragraph{The fundamental mesons.}
Consider the $\ell=1$ column of~\eqref{eq:Dorder}. The meson of highest degree can mix with the other two according to
\begin{equation}
 \epsilon_5^\tau r_0\ \longleftrightarrow\
 (\mathcal A^2+\lambda t\mathcal A+\delta_0\idD)p_5,
 \qquad \delta_0=\lambda_1t^2+\lambda_2\TrD\mathcal A^2 .
\end{equation}
We denote $C_{l_3}\equiv C\widehat P^{\,l_3}$ and $\mathcal L_{l_3\xi}\equiv(\widehat P^{\,l_3})^TJ_{M^{(0)}}L_\xi$. Let $\mathcal N_{0\xi}\equiv(q^0)^TJ_{M^{(1)}}\xi$. The three powers of $\mathcal A$ couple to $C_{l_3},\widehat p,V_0$ through $c_5$ and to $\mathcal L_{l_3\xi},\sigma_a,\mathcal N_{0\xi}$ through $\ell_5$. The singlets $\Sigma_{I l_3}\equiv P_I^TJ_2l_3$, $N_{0I}\equiv l_2^TJ_{L_2}X_I$ and $\Pi_I\equiv p^TJ_{L_1}Z_I$ couple to $s^I$ through the combination
\begin{equation}
 \sum_I(-\Sigma_{I l_3}C_{l_3}+\Pi_I\widehat p-N_{0I}V_0)^T\widetilde J_1s^I .
\end{equation}
We remove the lower powers by the simultaneous substitutions
\begin{equation}\label{eq:Dshifts}
\begin{aligned}
 \widehat p&\mapsto\widehat p+\lambda tV_0,&
 \sigma_a&\mapsto\sigma_a-\lambda t\mathcal N_{0\xi},\\
 C_{l_3}&\mapsto C_{l_3}+\delta_0 V_0,&
 \mathcal L_{l_3\xi}&\mapsto\mathcal L_{l_3\xi}+\delta_0\mathcal N_{0\xi},\\
 N_{0I}&\mapsto N_{0I}-\delta_0\Sigma_{I l_3}+\lambda t\Pi_I .
\end{aligned}
\end{equation}
The last line cancels the change in the coupling to $s^I$. All the fields added on the right are unchanged, so the inverse shifts have opposite signs. The other columns of~\eqref{eq:Dorder} give the corresponding permutations.
The quartic theory with $\ell=0$ has an additional coupling from~\eqref{eq:Dp}. After the two IP dualities it is
\begin{equation}
 (y_6^\tau\mathcal P)^T\widetilde J_1
 \left[(y_6^\tau\mathcal T y_6)C_{l_3}-\mathcal L_{l_3\xi}y_6^\tau\mathcal T\ell_6\right].
\end{equation}
The two bilinears in brackets couple to $\mathcal G$ and $CL_\xi$, respectively. Shifting these partners cancels the displayed term. The change in $\tfrac12\Sigma_{IJ}(s^I)^T\widetilde J_1\mathcal Gs^J$, where $\Sigma_{IJ}\equiv P_I^TJ_2P_J$, requires
\begin{equation}
\begin{aligned}
 \widehat p&\mapsto\widehat p+\tfrac12\sum_{I,J}\Sigma_{IJ}(C_{l_3}^T\widetilde J_1s^I)s^J ,\\
 \Sigma_{I l_3}&\mapsto\Sigma_{I l_3}+\tfrac12\sum_{J,K}\Sigma_{IJ}\Pi_K(s^J)^T\widetilde J_1s^K .
\end{aligned}
\end{equation}
The second shift cancels the change in $\Pi_I\widehat p^T\widetilde J_1s^I$. 

\paragraph{Terms containing several singlets.}
The equations for the massive tensors can also give terms nonlinear in the flavor singlets. For instance, the contribution of $M_0$ to the tensor equation gives $R=cYY^\tau+K$, with $K=c'sM_0s^T\widetilde J_1$. For any positive integer $a$,
\begin{equation}\label{eq:Acut}
 R^a-(cYY^\tau)^a
 =\sum_{b=0}^{a-1}(cYY^\tau)^b K R^{a-1-b}.
\end{equation}
Each insertion of $K$ splits a quark bilinear into two bilinears containing fewer bifundamentals. A correction to an $M'_j$ coupling contains mixed bilinears and can be absorbed by shifting a $P$ singlet. Corrections to the $P_j$ and $M_j$ couplings involve singlets of strictly higher index in the same family. A trace of degree $k+1$ with at least two insertions of $K$ contains at most $k-1$ factors of $YY^\tau$ and shifts only $M_1,\ldots,M_k$.

We can therefore treat the $P$ couplings and then the $M$ couplings in increasing order of their indices. Reversing the order and subtracting each shift gives the inverse.

\subsection{The second loge}\label{app:Bsecond}

We show how the last Seiberg duality in section~\ref{sec:AkFirstHiggs} gives the coupling of $\mathcal M_0$ to $\widehat L_k$ in~\eqref{eq:ThreeNodeAkWmagnetic}.

Let $\xi,u$ denote the quarks dual to $x,\mathcal U$, respectively, under the first IP duality. Integrating out $\widetilde x,\widetilde p$ and their mesonic partners in~\eqref{eq:AseibergW} gives
\begin{equation}
 W\supset -\mathcal U'p\,\varphi^\tau\xi-\mathcal M_0p\,\xi^TJ_1u .
\end{equation}
After Higgsing, using~\eqref{eq:Aquarks} in the equation of the IKS meson formed from $\varphi$ and $\Phi^\tau\mathcal U$ gives $u=\chi^\tau s'$. We denote the quarks dual to $\chi,\xi$ under the diagonal IP duality by $\widehat\chi,\widehat\xi$, respectively. The first term pairs $p$ with the IP meson $\xi^TJ_1\Theta_{\mathcal U'}$, where $\Theta_{\mathcal U'}$ is the IKS meson of $\varphi\mathcal U'$. The equation of the IP meson gives $p=\widehat\xi s$.

Substituting these expressions for $u$ and $p$ in the second term couples $\mathcal M_0$ to $s,s'$ and the meson formed from $\widehat\xi$ and $\chi\xi$. The last Seiberg duality makes this meson elementary. Its equation gives
\begin{equation}
 \widehat\chi=-\Phi_{\mathrm m}^{\tau}+c\,s'\mathcal M_0^Ts^T\widetilde J_1,\qquad c\ne0 .
\end{equation}
The term linear in $\mathcal M_0$ in $\TrB(\widehat\chi\widehat\chi^\tau)^{k+1}$ is proportional to
\begin{equation}
 \mathcal M_0\,s^T\widetilde J_1
 (\Phi_{\mathrm m}\Phi_{\mathrm m}^{\tau})^k\Phi_{\mathrm m}s'
 =\mathcal M_0\widehat L_k .
\end{equation}
Each further insertion of $\mathcal M_0$ replaces one bifundamental by two quarks. The resulting products of shorter quark bilinears can be absorbed by shifting the corresponding singlets in~\eqref{eq:ThreeNodeAkWmagnetic}.

The other light quarks are determined in the same way. Let $p_S,p_{\mathcal U'},p_{S'}$ denote the light quarks dual to $\Phi^\tau S,\mathcal U',S'$ under IKS duality, so that $\widehat s=\chi^\tau p_S$ by~\eqref{eq:Aquarks}, and let $\widehat\Theta_{S'}$ be the quark dual to $\Theta_{S'}$ under the diagonal IP duality. Before the last Seiberg duality the antifundamentals of $\mathrm{SU}(M_1)$ are $\widehat\xi$ and $x^TJ_1S$, while its fundamentals are $\chi\xi$ and $\xi^TJ_1\Theta_{S'}$. Their duals are $Y,q,\widetilde Y,\widetilde q$, respectively. The equations for the massive mesons of the diagonal IP duality and of the last Seiberg duality give, up to signs fixed by the normalization of the mesons,
\begin{equation}\label{eq:Blight}
\begin{aligned}
 p_{\mathcal U'}&=-\widehat\chi s,&\qquad
 p_{S'}&=-\widehat\chi\,\widehat\Theta_{S'},\\
 \widehat\Theta_{S'}&=-Y^T\widetilde q^{\,T},&\qquad
 p_S&=-\widetilde Y^Tq .
\end{aligned}
\end{equation}
Substituting~\eqref{eq:Blight} in the couplings of the IKS mesons gives the remaining terms of~\eqref{eq:ThreeNodeAkWmagnetic}.

The fourth meson of the last Seiberg duality is formed from $x^TJ_1S$ and $\xi^TJ_1\Theta_{S'}$, where $\Theta_{S'}$ is the IKS meson of $\varphi S'$. Contracting the equation of $\widehat s$ with $\Theta_{S'}$ and using $\varphi^\tau\varphi\propto A^k$ identifies this meson with $L_k$. Its coupling to the dual quarks gives $L_k\widehat{\mathcal M}_0$ in~\eqref{eq:ThreeNodeAkWmagnetic}.
\endgroup
\section{The Higgsing residue}\label{app:AkResidue}
\begingroup
\newcommand{\gC}{\Gamma_e}
We evaluate the contributions of the fixed colors in~\eqref{eq:Ipoles} that enter the derivation of~\eqref{eq:Ires}.

For two colors fixed by the same holonomy, $z_j/z_i=\alpha^{j-i}$. At each $j\geq1$ the pole of $\gC(\alpha z_{j-1}/z_j)$ has already been used to fix $z_j$. The remaining ratios of tensor and vector multiplet contributions give
\begin{equation}\label{eq:Cratios}
\begin{aligned}
 \prod_{i=0}^{j-1}\frac{\gC(\alpha z_j/z_i)}{\gC(z_j/z_i)}&=\frac{\gC(\alpha^{j+1})}{\gC(\alpha)},\\
 \frac{\prod_{i=0}^{j-2}\gC(\alpha z_i/z_j)}
      {\prod_{i=0}^{j-1}\gC(z_i/z_j)}&=\frac{1}{\gC(\alpha^{-j})}.
\end{aligned}
\end{equation}
The finite quark contributions follow from $a/z_j=\alpha^{-j}$ for $j>0$ and $bz_j=\alpha^{j+2-k}$ for $j<k-2$. Including the zero weights of the antisymmetric tensor gives
\begin{equation}
\begin{aligned}
 &\gC(\alpha)^{k-1}
 \left[\prod_{d=1}^{k-2}\gC(\alpha^{-d})\right]^2
 \prod_{j=1}^{k-2}
 \frac{\gC(\alpha^{j+1})}{\gC(\alpha)\gC(\alpha^{-j})}\\
 &\hspace{15mm}=\prod_{d=1}^{k-1}\gC(\alpha^d)
 \prod_{d=1}^{k-2}\gC(\alpha^{-d}),
\end{aligned}
\end{equation}
reproducing~\eqref{eq:Ineutral}.

For distinct holonomies $w_i,w_j$, we first take the residue associated with $w_i$. Equation~\eqref{eq:Imixed} leaves four undressed mesons of fugacities $\alpha^kw_i^{\pm1}w_j^{\pm1}$. At the second set of poles, $z_s^{(j)}=\alpha^{1+s}w_j/z_\varphi$, the quark factors in~\eqref{eq:Itelescope} have arguments
\begin{equation}
 z_\varphi w_i^{\pm1} z_s^{(j)}
 =\alpha^{s+1}w_i^{\pm1} w_j,\qquad
 \frac{z_\varphi w_i^{\pm1}}{z_s^{(j)}}
 =\alpha^{k-1-s}w_i^{\pm1} w_j^{-1},
 \qquad 0\leq s\leq k-2 .
\end{equation}
The exponents run from $1$ to $k-1$ in opposite orders. Including the four mesons and using the reflection formula~\eqref{eq:Ireflection}, we obtain
\begin{equation}
 \prod_{\epsilon,\eta=\pm1}\prod_{d=1}^{k}
 \gC(\alpha^dw_i^\epsilon w_j^\eta)=1 .
\end{equation}
Finally, each pair of fundamental fugacities changes from $(\alpha/x_i,\alpha/y_i)$ to $(x_i,y_i)$, with $x_iy_i=\alpha^k$. The ratio of their products is $\alpha^{2(k-1)}$. The change in the tensor contribution to~\eqref{eq:AkIKSBC} compensates this factor because
\begin{equation}
 \alpha^{2(N_3-N_2)+2(k-1)N_1}=1 .
\end{equation}
This verifies the balancing condition of the remaining integral in~\eqref{eq:Ires}.
\endgroup
\section{The BCPS confining duality}\label{app:BCPS}
\begingroup
\newcommand{\TrBC}{\operatorname{Tr}}
\newcommand{\USpBC}[1]{\mathrm{USp}(#1)}
\setlength{\intextsep}{8pt}
\setlength{\abovecaptionskip}{4pt}
\tikzset{sGauge/.style={circle,draw,fill=white,minimum size=12mm,inner sep=0pt,font=\small},
sFlav/.style={rectangle,draw,inner sep=3pt},
sOne/.style={rectangle,draw,minimum size=11pt,inner sep=1.5pt,font=\scriptsize},
sRank/.style={font=\small,fill=white,inner sep=1pt}}
\newcommand{\BCten}[2]{%
 \draw (#1.north)--++(0,2mm) coordinate (d);
 \draw ([xshift=-1.1mm]d) rectangle ([xshift=1.1mm,yshift=4.4mm]d)
 ([xshift=-1.1mm,yshift=2.2mm]d)--([xshift=1.1mm,yshift=2.2mm]d);
 \node[right,inner sep=1pt] at ([xshift=1.1mm,yshift=2.2mm]d) {$#2$};}

The quiver $C_k[\USpBC{2N}]$ confines to a traceless antisymmetric tensor of $\USpBC{2N}$ and a set of singlets~\cite{Benvenuti:2024glr}. The construction uses deformations of four-dimensional mirror pairs~\cite{Hwang:2020wpd} and the nodewise implementation of mirror dualities~\cite{Hwang:2021ulb,Comi:2022aqo}. In section~\ref{sec:Dconfine} we also need a fundamental of this group. We review how to obtain it by removing a flipper and how to identify the singlets that couple to traces of the tensor.

\subsection{The confining quivers}\label{app:BCquivers}

Consider the quivers of Figure~\ref{fig:BCtail}, with ranks~\eqref{eq:Dtail}. Denoting by $\mathcal M_X$ the meson identified with $S'_1$ in~\eqref{eq:Dmap}, the BCPS superpotential is
\begin{equation}\label{eq:BCfull}
 W_{C_k}=W_{\rm tail}+X^TJ_k\mathcal M_X ,
\end{equation}
where $W_{\rm tail}$ is given in~\eqref{eq:DtailW}.

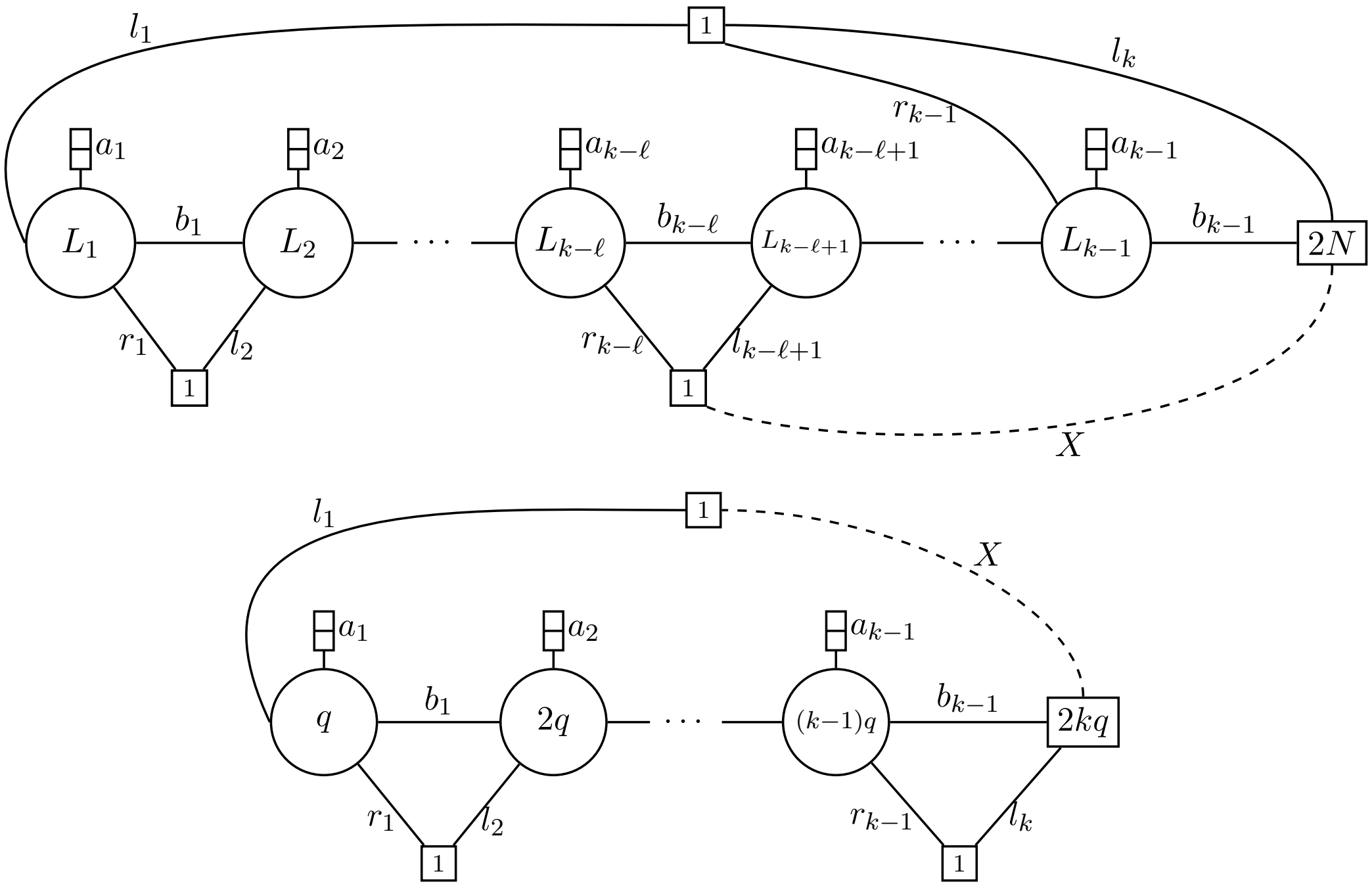
\begin{figure}[H]
\centering
\resizebox{.97\linewidth}{!}{%
\begin{tikzpicture}[x=1cm,y=1cm,line width=.75pt,every node/.style={font=\small}]
\node[sGauge] (n1) at (0,0) {$L_1$};
\node[sGauge] (n2) at (2.4,0) {$L_2$};
\node (d1) at (3.9,0) {$\cdots$};
\node[sGauge] (nm) at (5.4,0) {$L_{k-\ell}$};
\node[sGauge] (np) at (8.0,0) {$\scriptstyle L_{k-\ell+1}$};
\node (d2) at (9.7,0) {$\cdots$};
\node[sGauge] (nl) at (11.2,0) {$L_{k-1}$};
\node[sFlav] (nf) at (13.8,0) {$2N$};
\draw (n1) -- node[above,inner sep=2pt]{$b_1$} (n2);
\draw (n2) -- (d1); \draw (d1) -- (nm);
\draw (nm) -- node[above,inner sep=2pt]{$b_{k-\ell}$} (np);
\draw (np) -- (d2); \draw (d2) -- (nl);
\draw (nl) -- node[above,inner sep=2pt]{$b_{k-1}$} (nf);
\foreach \n/\a in {n1/a_1,n2/a_2,nm/a_{k-\ell},np/a_{k-\ell+1},nl/a_{k-1}}
  {\BCten{\n}{\a}}
\node[sOne] (t1) at (1.2,-1.6) {$1$};
\draw (n1) -- node[left,pos=.7,inner sep=2pt]{$r_1$} (t1);
\draw (n2) -- node[right,pos=.7,inner sep=2pt]{$l_2$} (t1);
\node[sOne] (tm) at (6.7,-1.6) {$1$};
\draw (nm) -- node[left,pos=.7,inner sep=2pt]{$r_{k-\ell}$} (tm);
\draw (np) -- node[right,pos=.7,inner sep=2pt]{$l_{k-\ell+1}$} (tm);
\node[sOne] (top) at (6.9,2.4) {$1$};
\draw (n1.west) .. controls +(-1.25,2.65) and +(-4.3,0) .. node[above left,pos=.48,inner sep=1pt]{$l_1$} (top);
\draw (nl.north west) .. controls +(-.72,1.26) and +(2.2,-.55) .. node[below,pos=.55,inner sep=2pt]{$r_{k-1}$} (top.south east);
\draw (nf.north) .. controls +(0,1.5) and +(2.5,0) .. node[above right,pos=.5,inner sep=1pt]{$l_k$} (top);
\draw[dashed] (nf.south) .. controls +(0,-2.0) and +(1.5,-0.6) .. node[below,pos=.5,inner sep=2pt]{$X$} (tm.south east);
\end{tikzpicture}%
}\par\medskip
\resizebox{.64\linewidth}{!}{%
\begin{tikzpicture}[x=1cm,y=1cm,line width=.75pt,every node/.style={font=\small}]
\node[sGauge] (n1) at (0,0) {$q$};
\node[sGauge] (n2) at (2.6,0) {$2q$};
\node (d1) at (4.1,0) {$\cdots$};
\node[sGauge] (nl) at (5.8,0) {$\scriptstyle (k-1)q$};
\node[sFlav] (nf) at (8.6,0) {$2kq$};
\draw (n1) -- node[above,inner sep=2pt]{$b_1$} (n2);
\draw (n2) -- (d1); \draw (d1) -- (nl);
\draw (nl) -- node[above,inner sep=2pt]{$b_{k-1}$} (nf);
\foreach \n/\a in {n1/a_1,n2/a_2,nl/a_{k-1}}
  {\BCten{\n}{\a}}
\node[sOne] (t1) at (1.3,-1.6) {$1$};
\draw (n1) -- node[left,pos=.7,inner sep=2pt]{$r_1$} (t1);
\draw (n2) -- node[right,pos=.7,inner sep=2pt]{$l_2$} (t1);
\node[sOne] (tl) at (7.2,-1.6) {$1$};
\draw (nl) -- node[left,pos=.7,inner sep=2pt]{$r_{k-1}$} (tl);
\draw (nf) -- node[right,pos=.7,inner sep=2pt]{$l_k$} (tl);
\node[sOne] (top) at (4.3,2.4) {$1$};
\draw (n1.west) .. controls +(-1.25,2.65) and +(-2.75,0) .. node[above left,pos=.48,inner sep=1pt]{$l_1$} (top);
\draw[dashed] (nf) .. controls +(0,1.3) and +(2.2,0) .. node[above right,pos=.5,inner sep=1pt]{$X$} (top);
\end{tikzpicture}%
}
\caption{The BCPS quivers for $\ell\ne0$ (above) and $\ell=0$ (below). The circles denote symplectic gauge groups and the rectangular node the flavor group. The antisymmetric tensors include their traces. The dashed line denotes $X$. We omit $\sigma$ for $\ell=0$.}
\label{fig:BCtail}
\end{figure}

For $\ell\ne0$ the rank difference $L_{j+1}-L_j$ increases from $q$ to $q+1$ at $j=k-\ell$. The meson flipped by $X$ starts at the next node. For $\ell=0$ the rank difference is constant and the meson starts at the first node. Under $\mathrm U(1)_C$ the $l_j$ have charge $-1$, while the $r_j$ and $X$ have charge $+1$. The other fields are neutral. Mixing with $\mathrm U(1)_C$ leaves $R(\mathcal M_X)$ arbitrary and~\eqref{eq:BCfull} fixes $R(X)=2-R(\mathcal M_X)$.

We normalize the index of a fundamental to one. The indices of the adjoint and the antisymmetric tensor of $\USpBC{2L_j}$ are then $2(L_j+1)$ and $2(L_j-1)$. Cancellation of the mixed gauge-$R$ anomaly gives
\begin{equation}\label{eq:BCanomaly}
\begin{aligned}
0={}&2(L_j+1)+2(L_j-1)(1-2\Delta)\\
 &+2(L_{j-1}+L_{j+1})(\Delta-1)+R(l_j)+R(r_j)-2 .
\end{aligned}
\end{equation}
The coupling $r_j^TJ_jb_jl_{j+1}$ fixes $R(r_j)=2-\Delta-R(l_{j+1})$. Substituting in~\eqref{eq:BCanomaly} and using~\eqref{eq:Dtail} we obtain
\begin{equation}\label{eq:BCcharges}
 R(l_{j+1})-R(l_j)=3\Delta-2(1-\Delta)\delta_{j,k-\ell},
 \qquad 1\leq j<k .
\end{equation}
The meson $l_1^TJ_1b_1\cdots b_{k-2}r_{k-1}$ has charge $2+(k-3)\Delta+R(l_1)-R(l_k)$. Summing~\eqref{eq:BCcharges} gives $2$ for $\ell\ne0$ and $2\Delta$ for $\ell=0$. In the latter case the insertion of $a_{k-1}$ gives a term of charge two and the singlet $\sigma$ flipping the meson has $R(\sigma)=2-2\Delta$.

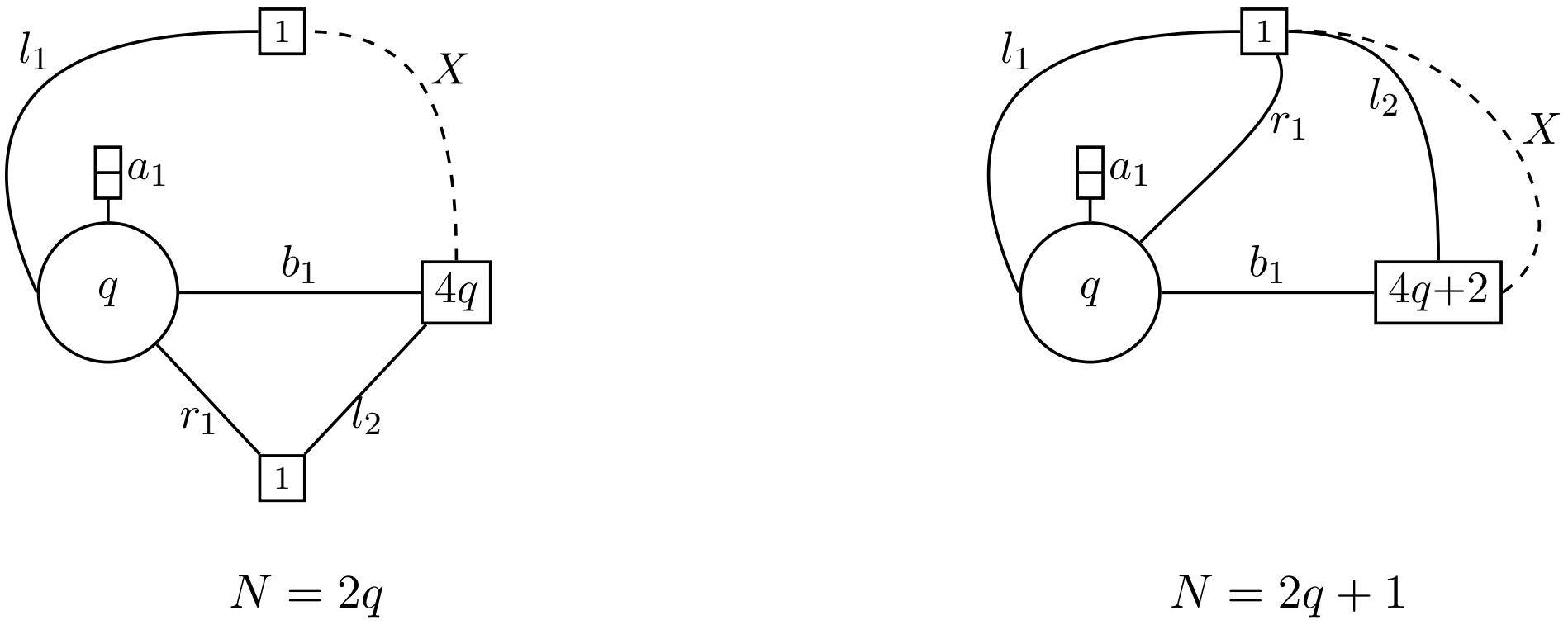
\begin{figure}[H]
\centering
\begin{minipage}[b]{.48\linewidth}\centering
\resizebox{.694\linewidth}{!}{%
\begin{tikzpicture}[x=1cm,y=1cm,line width=.75pt,every node/.style={font=\small}]\path[use as bounding box] (-1,-2) rectangle (4.42,2.64);
\node[sGauge] (n1) at (0.00,0) {$q$};
\node[sFlav] (n2) at (3.00,0) {$4q$};
\draw (n1) -- node[above,inner sep=2pt]{$b_{1}$} (n2);
\BCten{n1}{a_{1}}
\node[sOne] (t1) at (1.50,-1.6) {$1$};
\draw (n1) -- node[left,pos=.7,inner sep=2pt]{$r_{1}$} (t1);
\draw (n2) -- node[right,pos=.7,inner sep=2pt]{$l_2$} (t1);
\node[sOne] (top) at (1.50,2.25) {$1$};
\draw (n1.west) .. controls +(-.95,2.1) and +(-1.2,0) .. node[above left,pos=.48,inner sep=1pt]{$l_1$} (top);
\draw[dashed] (n2.north) .. controls +(0,1.3) and +(1.2,0) .. node[above right,pos=.5,inner sep=1pt]{$X$} (top);
\end{tikzpicture}%
}\par\smallskip{\small $N=2q$}
\end{minipage}\hfill
\begin{minipage}[b]{.48\linewidth}\centering
\resizebox{.694\linewidth}{!}{%
\begin{tikzpicture}[x=1cm,y=1cm,line width=.75pt,every node/.style={font=\small}]\path[use as bounding box] (-1,-2) rectangle (4.42,2.64);
\node[sGauge] (n1) at (0.00,0) {$q$};
\node[sFlav] (n2) at (3.00,0) {$4q{+}2$};
\draw (n1) -- node[above,inner sep=2pt]{$b_{1}$} (n2);
\BCten{n1}{a_{1}}
\node[sOne] (top) at (1.50,2.25) {$1$};
\draw (n1.west) .. controls +(-.95,2.1) and +(-1.2,0) .. node[above left,pos=.48,inner sep=1pt]{$l_1$} (top);
\draw (n1.north east) .. controls +(0.70,0.7) and +(0.32,-0.6) .. node[right,pos=.55,inner sep=3pt]{$r_{1}$} (top);
\draw (n2.north) .. controls +(0,1.3) and +(1.2,0) .. node[left,pos=.47,inner sep=2pt]{$l_2$} (top);
\draw[dashed] (n2.east) .. controls +(0.9,0.6) and +(1.6,0.1) .. node[above right,pos=.45,inner sep=1pt]{$X$} (top.east);
\end{tikzpicture}%
}\par\smallskip{\small $N=2q+1$}
\end{minipage}
\caption{The two cubic quivers before integrating out the massive fields. The gauge group has rank $q$ in both cases.}
\label{fig:BCcubic}
\end{figure}

For $\ell=1$ the fields $X,l_k$ are massive. Their equations give $l_k=0$ and $X=-b_{k-1}^\tau r_{k-1}$. In the cubic theory $l_1,r_1$ are also massive for odd $N$, while for even $N$ they couple through $l_1^TJ_1(a_1+\sigma\mathbf 1)r_1$~\cite{Benvenuti:2024glr,Bajeot:2023gyl}. Figures~\ref{fig:BCcubic} and~\ref{fig:BCshort} show the cubic and quartic quivers.

\begin{figure}[!ht]
\centering
\begin{minipage}[b]{.48\linewidth}\centering
\resizebox{.95\linewidth}{!}{%
\begin{tikzpicture}[x=1cm,y=1cm,line width=.75pt,every node/.style={font=\small}]\path[use as bounding box] (-1,-2.16) rectangle (6.7,2.75);
\node[sGauge] (n1) at (0.00,0) {$q$};
\node[sGauge] (n2) at (2.60,0) {$2q$};
\node[sFlav] (n3) at (5.20,0) {$6q$};
\draw (n1) -- node[above,inner sep=2pt]{$b_{1}$} (n2);
\BCten{n1}{a_{1}}
\draw (n2) -- node[above,inner sep=2pt]{$b_{2}$} (n3);
\BCten{n2}{a_{2}}
\node[sOne] (t1) at (1.30,-1.6) {$1$};
\draw (n1) -- node[left,pos=.7,inner sep=2pt]{$r_{1}$} (t1);
\draw (n2) -- node[right,pos=.7,inner sep=2pt]{$l_{2}$} (t1);
\node[sOne] (t2) at (3.90,-1.6) {$1$};
\draw (n2) -- node[left,pos=.7,inner sep=2pt]{$r_{2}$} (t2);
\draw (n3) -- node[right,pos=.7,inner sep=2pt]{$l_3$} (t2);
\node[sOne] (top) at (2.60,2.25) {$1$};
\draw (n1.west) .. controls +(-.95,2.1) and +(-1.2,0) .. node[above left,pos=.48,inner sep=1pt]{$l_1$} (top);
\draw[dashed] (n3.north) .. controls +(0,1.3) and +(1.2,0) .. node[above right,pos=.5,inner sep=1pt]{$X$} (top);
\end{tikzpicture}%
}\par\smallskip{\small $N=3q$}
\end{minipage}\hfill
\begin{minipage}[b]{.48\linewidth}\centering
\resizebox{.95\linewidth}{!}{%
\begin{tikzpicture}[x=1cm,y=1cm,line width=.75pt,every node/.style={font=\small}]\path[use as bounding box] (-1,-2.16) rectangle (6.7,2.75);
\node[sGauge] (n1) at (0.00,0) {$q$};
\node[sGauge] (n2) at (2.60,0) {$2q$};
\node[sFlav] (n3) at (5.20,0) {$6q{+}2$};
\draw (n1) -- node[above,inner sep=2pt]{$b_{1}$} (n2);
\BCten{n1}{a_{1}}
\draw (n2) -- node[above,inner sep=2pt]{$b_{2}$} (n3);
\BCten{n2}{a_{2}}
\node[sOne] (t1) at (1.30,-1.6) {$1$};
\draw (n1) -- node[left,pos=.7,inner sep=2pt]{$r_{1}$} (t1);
\draw (n2) -- node[right,pos=.7,inner sep=2pt]{$l_{2}$} (t1);
\node[sOne] (top) at (2.60,2.25) {$1$};
\draw (n1.west) .. controls +(-.95,2.1) and +(-1.2,0) .. node[above left,pos=.48,inner sep=1pt]{$l_1$} (top);
\draw (n2.north east) .. controls +(0.85,1.1) and +(0.91,-0.42) .. node[right,pos=.56,inner sep=1pt]{$r_{2}$} (top);
\draw (n3.north) .. controls +(0,1.3) and +(1.2,0) .. node[below left,pos=.4,inner sep=1pt]{$l_3$} (top);
\draw[dashed] (n3.east) .. controls +(0.9,0.6) and +(1.6,0.1) .. node[above right,pos=.45,inner sep=1pt]{$X$} (top.east);
\end{tikzpicture}%
}\par\smallskip{\small $N=3q+1$}
\end{minipage}\par\medskip
\begin{minipage}[b]{.48\linewidth}\centering
\resizebox{.95\linewidth}{!}{%
\begin{tikzpicture}[x=1cm,y=1cm,line width=.75pt,every node/.style={font=\small}]\path[use as bounding box] (-1,-2.16) rectangle (6.7,2.75);
\node[sGauge] (n1) at (0.00,0) {$q$};
\node[sGauge] (n2) at (2.60,0) {$2q{+}1$};
\node[sFlav] (n3) at (5.20,0) {$6q{+}4$};
\draw (n1) -- node[above,inner sep=2pt]{$b_{1}$} (n2);
\BCten{n1}{a_{1}}
\draw (n2) -- node[above,inner sep=2pt]{$b_{2}$} (n3);
\BCten{n2}{a_{2}}
\node[sOne] (t1) at (1.30,-1.6) {$1$};
\draw (n1) -- node[left,pos=.7,inner sep=2pt]{$r_{1}$} (t1);
\draw (n2) -- node[right,pos=.7,inner sep=2pt]{$l_{2}$} (t1);
\node[sOne] (top) at (2.60,2.25) {$1$};
\draw (n1.west) .. controls +(-.95,2.1) and +(-1.2,0) .. node[above left,pos=.48,inner sep=1pt]{$l_1$} (top);
\draw (n2.north east) .. controls +(0.85,1.1) and +(0.91,-0.42) .. node[right,pos=.56,inner sep=1pt]{$r_{2}$} (top);
\draw (n3.north) .. controls +(0,1.3) and +(1.2,0) .. node[above right,pos=.5,inner sep=1pt]{$l_3$} (top);
\draw[dashed] (n3.south) .. controls +(0,-1.6) and +(0.8,-0.6) .. node[below,pos=.5,inner sep=2pt]{$X$} (t1.south east);
\end{tikzpicture}%
}\par\smallskip{\small $N=3q+2$}
\end{minipage}
\caption{The three quartic quivers for $\ell=0,1,2$. The fundamental $X$ flips $b_2^\tau b_1^\tau l_1$, $l_3$ and $b_2^\tau l_2$, respectively.}
\label{fig:BCshort}
\end{figure}
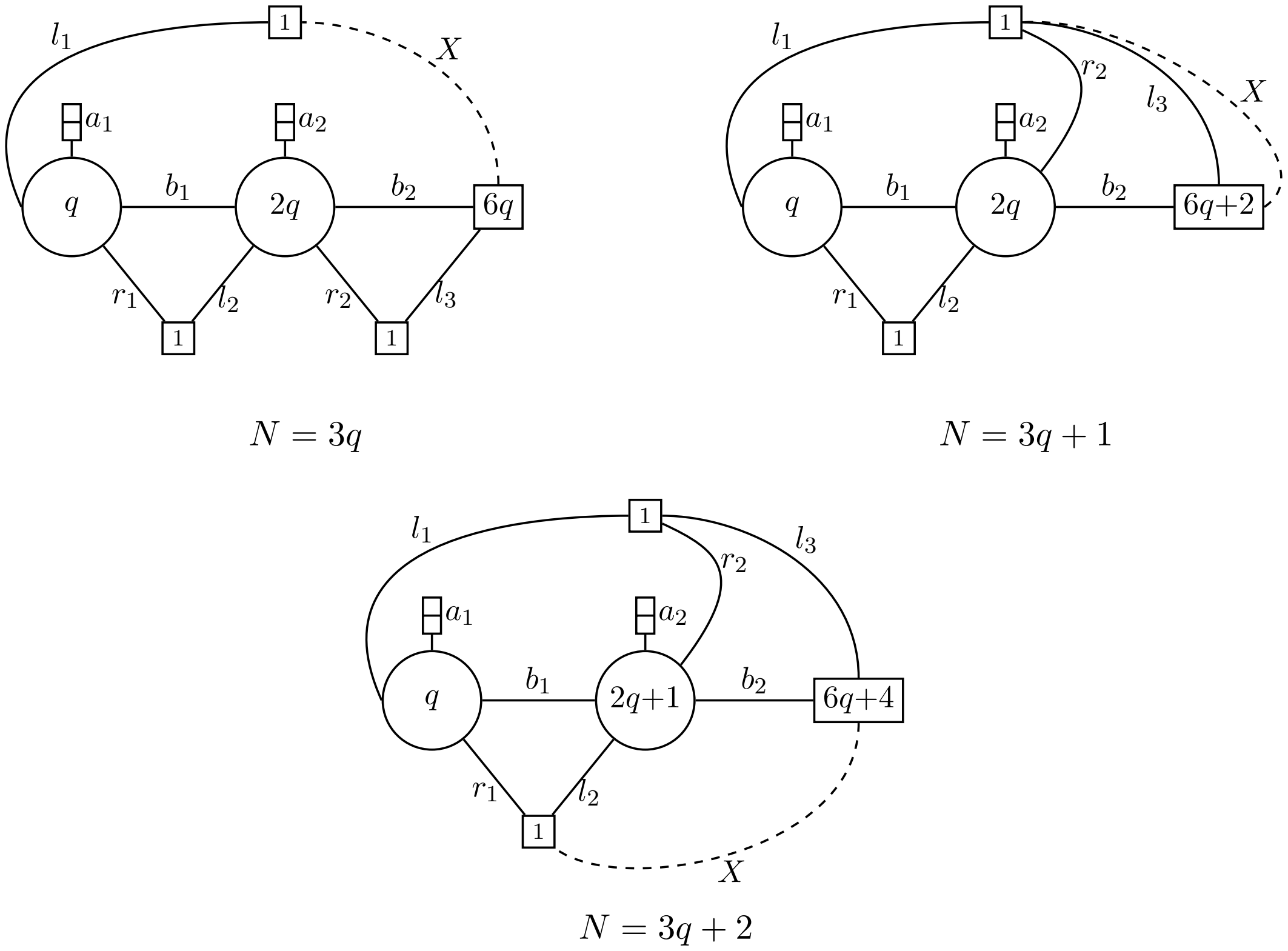

\subsection{Confinement and the meson map}\label{app:BCmap}

The tensor in~\eqref{eq:Dmap} has $R(\widehat A)=2\Delta$. To see why its trace vanishes, vary $a_j$ by a multiple of the identity in~\eqref{eq:DtailW}. For $\ell=0$ the variation of $a_{k-1}$ also gives $l_1^TJ_1b_1\cdots b_{k-2}r_{k-1}$, which vanishes by the equation for $\sigma$. In both cases the trace equations reduce to
\begin{equation}\label{eq:BCtraceless}
 0=\TrBC(b_1b_1^\tau)=\cdots=\TrBC(b_{k-1}b_{k-1}^\tau)=\TrBC\widehat A .
\end{equation}

To remove the flipper we introduce a fundamental $Q_x$ of $\USpBC{2N}$ and couple it to $X$. The terms involving $X$ and the two equations of motion are
\begin{equation}\label{eq:BCunflip}
 W\supset X^TJ_k(\mathcal M_X-Q_x),\qquad X=0,\qquad Q_x=\mathcal M_X .
\end{equation}
Integrating out $X$ and $Q_x$ gives $C_k^F$. The BCPS spectrum contains no fundamental to which $Q_x$ can couple. Thus $Q_x$ is free in the confined theory, as illustrated in Figure~\ref{fig:BCunflip}. We identify it with $S'_1$ when we gauge the flavor group in section~\ref{sec:Dconfine}.

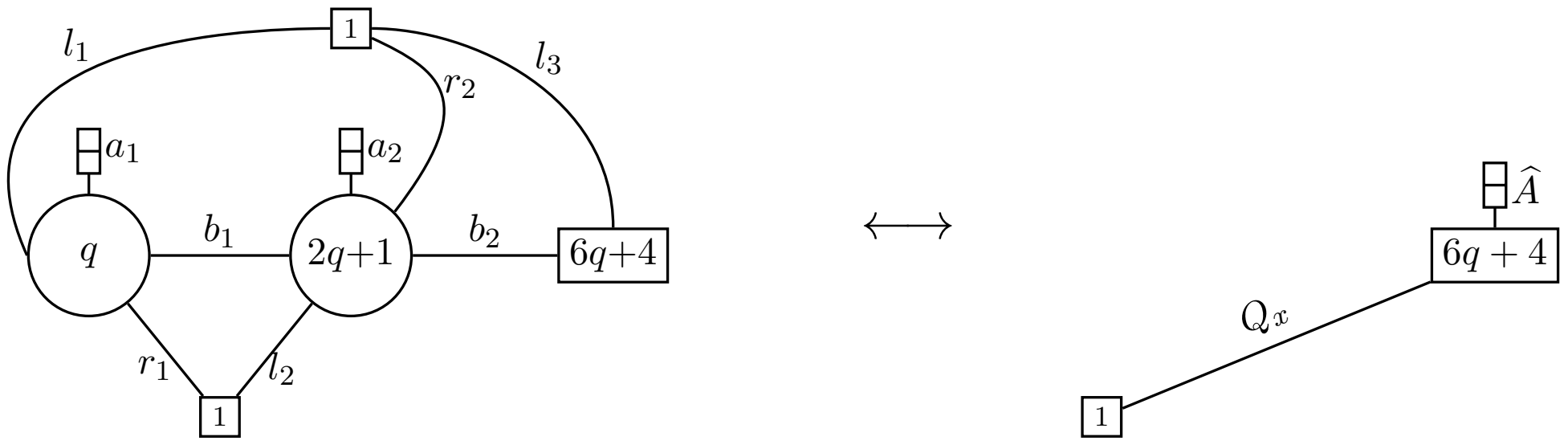
\begin{figure}[!ht]
\centering
\begin{minipage}{.45\linewidth}\centering
\resizebox{.94\linewidth}{!}{%
\begin{tikzpicture}[x=1cm,y=1cm,line width=.75pt,every node/.style={font=\small}]\path[use as bounding box] (-1,-2.16) rectangle (6.7,2.75);
\node[sGauge] (n1) at (0.00,0) {$q$};
\node[sGauge] (n2) at (2.60,0) {$2q{+}1$};
\node[sFlav] (n3) at (5.20,0) {$6q{+}4$};
\draw (n1) -- node[above,inner sep=2pt]{$b_{1}$} (n2);
\BCten{n1}{a_{1}}
\draw (n2) -- node[above,inner sep=2pt]{$b_{2}$} (n3);
\BCten{n2}{a_{2}}
\node[sOne] (t1) at (1.30,-1.6) {$1$};
\draw (n1) -- node[left,pos=.7,inner sep=2pt]{$r_{1}$} (t1);
\draw (n2) -- node[right,pos=.7,inner sep=2pt]{$l_{2}$} (t1);
\node[sOne] (top) at (2.60,2.25) {$1$};
\draw (n1.west) .. controls +(-.95,2.1) and +(-1.2,0) .. node[above left,pos=.48,inner sep=1pt]{$l_1$} (top);
\draw (n2.north east) .. controls +(0.85,1.1) and +(0.91,-0.42) .. node[right,pos=.56,inner sep=1pt]{$r_{2}$} (top);
\draw (n3.north) .. controls +(0,1.3) and +(1.2,0) .. node[above right,pos=.5,inner sep=1pt]{$l_3$} (top);

\end{tikzpicture}%
}
\end{minipage}
\hspace{.03\linewidth}$\longleftrightarrow$\hspace{.03\linewidth}
\begin{minipage}{.35\linewidth}\centering
\resizebox{.929\linewidth}{!}{%
\begin{tikzpicture}[x=1cm,y=1cm,line width=.75pt,every node/.style={font=\small}]\path[use as bounding box] (.78,-2.16) rectangle (6.7,2.75);
\node[sFlav] (n3) at (5.20,0) {$6q+4$};
\BCten{n3}{\widehat A}
\node[sOne] (t1) at (1.30,-1.6) {$1$};
\draw (n3)--node[above,sloped]{$Q_x$}(t1);
\end{tikzpicture}%
}
\end{minipage}
\caption{Confinement of $C_3^F[\USpBC{6q+4}]$. Removing $X$ from the last quiver of Figure~\ref{fig:BCshort} gives the fundamental $Q_x\longleftrightarrow b_2^\tau l_2$. The tensor on the right obeys the map $\widehat A\longleftrightarrow b_2^\tau b_2$.}
\label{fig:BCunflip}
\end{figure}

We can now derive the order of the mesons in~\eqref{eq:Dji}. Joining $l_{k-i}$ to the flavor node with $i$ bifundamentals gives a meson of charge
\begin{equation}\label{eq:BCorder}
 R(l_{k-i})+i\Delta=R(Q_x)+2\Delta j_i,\qquad 0\leq i<k .
\end{equation}
By~\eqref{eq:BCcharges}, increasing $i$ by one lowers the charge by $2\Delta$. At $k-i-1=k-\ell$ we must also add $2(1-\Delta)=2k\Delta$. The charge equals $R(Q_x)$ at $i=\ell-1$ for $\ell\ne0$ and at $i=k-1$ for $\ell=0$. This gives the cyclic order in~\eqref{eq:Dji}. $l_k$ coincides with $Q_x$ only for $\ell=1$.

\subsection{Trace deformations}\label{app:BCtraces}

For $\ell\ne0$ node $k-\ell$ separates two sequences of gauge nodes of lengths $k-\ell-1$ and $\ell-1$. Along either sequence the difference of consecutive ranks is constant. A neutral meson extending over $s$ consecutive nodes of one sequence has charge
\begin{equation}\label{eq:BCneutral}
 R\bigl(l_i^TJ_i b_i\cdots b_{i+s-2}r_{i+s-1}\bigr)
 =2+(s-2)\Delta+R(l_i)-R(l_{i+s})=2-2(s+1)\Delta ,
\end{equation}
where we used~\eqref{eq:BCcharges}. For $s=1$ the meson is $l_i^TJ_i r_i$. The lengths common to both sequences give $2\leq j=s+1\leq\min(\ell,k-\ell)$. For each such $j$ the BCPS duality gives a singlet $\beta_j$ of charge $2-2j\Delta$ coupled to $\TrBC\widehat A^j$~\cite{Benvenuti:2024glr}. For $\ell=0$ there is a single sequence and no $\beta_j$.

For each $2\leq j\leq\min(\ell,k-\ell)$ we choose the meson of length $j-1$ starting at the first gauge node on the left and the one ending at the last gauge node on the right,
\begin{equation}\label{eq:BCpaths}
 l_1^TJ_1b_1\cdots b_{j-2}r_{j-1},\qquad
 l_{k-j+1}^TJ_{k-j+1}b_{k-j+1}\cdots b_{k-2}r_{k-1}.
\end{equation}
The products of bifundamentals are empty for $j=2$. In the sequence~\eqref{eq:Dforward}, the equations for the massive mesons replace the internal links by dual bifundamentals and shift both endpoints by one node towards the flavor group. The dualities in~\eqref{eq:Dsecond} restore the original positions of the endpoints. We thus recover the same two mesons in the second quiver, up to normalization.

The same identification applies to products of these mesons. We can couple each meson to a singlet before integrating out the massive bifundamentals. Any two paths crossing the same massive bifundamental share an endpoint. The terms quadratic in the singlets therefore contain the contraction of the same fundamental with itself and vanish by antisymmetry of the symplectic form.

By the BCPS meson map~\cite{Benvenuti:2024glr}, a generic linear combination of the two mesons in~\eqref{eq:BCpaths} has a nonzero component along $\beta_j$. We can choose the same combination in both quivers by excluding at most two ratios of the coefficients, one for each quiver. We couple this combination to $\tau_j$.

The singlet $\beta_j$ and $\TrBC\widehat A^{k+1-j}$ have the same charges. Allowing for their mixing, the coupling to $\tau_j$ in~\eqref{eq:Dconf} becomes
\begin{equation}\label{eq:BCmix}
 W\supset\beta_j\TrBC\widehat A^j+
 \tau_j\bigl(\beta_j+c\TrBC\widehat A^{k+1-j}\bigr).
\end{equation}
Integrating out $\beta_j,\tau_j$ gives
\begin{equation}\label{eq:BCproduct}
 \delta W=-c\TrBC\widehat A^j\,\TrBC\widehat A^{k+1-j}.
\end{equation}
We include such terms in $W_{\rm multi}$. The charge assignment fixes their total degree but leaves their coefficients undetermined.

For $k=2,3$ the range of $j$ is empty for every $N$. Tracelessness excludes products of traces at degree three. At degree four $(\TrBC\widehat A^2)^2$ is allowed even in the absence of the $\beta_j$. The terms involving $t$ in~\eqref{eq:Dtrace} have a different origin. They restore the trace of the IP meson, which is absent from the BCPS tensor by~\eqref{eq:BCtraceless}.
\endgroup

\bibliographystyle{JHEP}
\bibliography{Loge_Ak_4d}

\end{document}